%% file: main.tex
\newif\ifconfver
\confverfalse      
\confvertrue        

\newif\ifplainver  
\plainvertrue

\newif\ifhide  
\hidetrue

\ifplainver
    \confverfalse   
\fi

\ifconfver
     \documentclass[10pt,twocolumn,twoside]{IEEEtran}
\else
    \ifplainver
        \documentclass[11pt]{article}
        \usepackage{fullpage}
    \else
        \documentclass[12pt,draftcls,onecolumn]{IEEEtran}
    \fi
\fi

\usepackage{etoolbox}%
\usepackage{xpatch}
\usepackage{blindtext}
\usepackage{setspace}

\usepackage{tocloft}%
\newlength{\articlesectionshift}%
\let\LaTeXStandardSection\section
\let\LaTeXStandardTheSection\thesection
\let\LaTeXStandardTheSubSection\thesubsection
\let\LaTeXStandardTheSubSubSection\thesubsubsection
\let\LaTeXStandardTheParagraph\theparagraph

\makeatletter
\newcounter{titlecounter}

\xpretocmd{\maketitle}{\ifnumgreater{\value{titlecounter}}{1}}{\clearpage}{}{} 
\xpatchcmd{\maketitle}{\let\maketitle\relax\let\@maketitle\relax}{\refstepcounter{titlecounter}%
  \addtocontents{toc}{\begingroup\addtolength{\cftsecindent}{-\articlesectionshift}}%
  \addcontentsline{toc}{section}{\protect{\numberline{\thetitlecounter}{\@title~ \@author}}}%
  \addtocontents{toc}{\endgroup}
}{%
  \typeout{Patching was successful}
}{%
  \typeout{patching failed}
}%

\def\@IEEEdestroythesectionargument#1{\LaTeXStandardSection{#1}}%

\xapptocmd{\maketitle}{%
\renewcommand{\thesection}{\LaTeXStandardTheSection}%
\renewcommand{\thesubsection}{\LaTeXStandardTheSubSection}%
\renewcommand{\thesubsubsection}{\LaTeXStandardTheSubSubSection}%
\renewcommand{\theparagraph}{\LaTeXStandardTheParagraph}%
}{}{}%

\@addtoreset{section}{titlecounter}

\usepackage{calc,amsfonts,amssymb,amsmath,bm,url,xcolor,theorem,graphicx,cite}
\usepackage{algorithm}
\usepackage{algorithmic}
\IfFileExists{soul.sty}{\usepackage{soul}}{}
\usepackage{enumerate}
\IfFileExists{bbm.sty}{\usepackage{bbm}}{\let\mathbbm\mathbf}
\usepackage{shortcuts_OPT}
\usepackage{multirow}
\usepackage{subcaption}
\usepackage{array}
\usepackage{booktabs}

\usepackage{makecell}
\usepackage{diagbox}

\usepackage{cancel}
\IfFileExists{accents.sty}{\usepackage{accents}}{\newcommand{\underaccent}[2]{\underline{##2}}}

\usepackage{pifont}%

\usepackage{dblfloatfix}

\ifconfver \else \usepackage{titling} \fi

\usepackage{eqparbox}

\definecolor{orange}{RGB}{255,107,0}

\newtheorem{Lemma}{Lemma}
\newtheorem{Prop}{Proposition}
\newtheorem{Theorem}{Theorem}

\newtheorem{Asm}{Assumption}
\theorembodyfont{\rmfamily}

\input{sym_marco.tex}

\newcolumntype{M}[1]{>{\centering\arraybackslash}m{#1}}

\usepackage{tikz}
\usetikzlibrary{arrows.meta}
\usetikzlibrary{decorations}
\usetikzlibrary{calc}
\usetikzlibrary{shapes.geometric}
\usetikzlibrary{external}

\begin{document}
\makeatletter
\newif\ifHidePart
\AddToHook{shipout/before}[partI]{\ifHidePart\DiscardShipoutBox\fi}
\let\NormalPartWrite\protected@write
\long\def\HiddenPartWrite#1#2#3{%
  \begingroup
    #2%
    \let\protect\@unexpandable@protect
    \edef\reserved@a{\immediate\write#1{#3}}%
    \reserved@a
  \endgroup
  \if@nobreak\ifvmode\nobreak\fi\fi}
\newcommand{\HideCurrentPart}{%
  \HideParttrue\let\protected@write\HiddenPartWrite}
\newcommand{\PrintCurrentPart}{%
  \HidePartfalse\let\protected@write\NormalPartWrite}
\ifdefined\SupplementOnly\HideCurrentPart\fi
\newcommand{\StartSupplement}{%
  \immediate\write\@auxout{\string\providecommand\string\PartISupplementBoundary{}}%
  \ifdefined\SupplementOnly
    \PrintCurrentPart
  \else
    \ifdefined\CombinedProof\else\HideCurrentPart\fi
  \fi}
\makeatother

\bibliographystyle{IEEEtran}

\newcommand{\papertitle}{
First-Order Methods for Multiuser MISO Sum-Rate Maximization: Part~II---Ergodic Rate Maximization, Extrapolation and \\ Utility Maximization
}

\newcommand{\paperabstract}{
    In part one of this paper, we established an analysis framework for a family of WMMSE and gradient-based methods for multiuser MISO sum-rate maximization. In part two, we study three problems. First, the sum-ergodic-rate maximization problem is considered. Ergodic rates generally lack tractable expressions. 
    We derive an ergodic-rate approximation based on a simple ``long-term'' SINR formula. 
    We show that this approximation approximates the ergodic rate to within $0.83$ bits for complex circular Gaussian channels,
    and the corresponding approximate sum-ergodic-rate problem can be directly handled by the framework in part one.
    Second, we explore extrapolation for enhancing convergence performance.
    By seeing the WMMSE-based method family as a quadratically generalized gradient-based scheme, as revealed in part one, we employ extrapolation in the same spirit as extrapolated gradient-based methods.
    Numerical experiments show promising results.
    Third, the rate-utility maximization problem is examined.
    We introduce a line-search-based modification to fix a technical loophole in the original WMMSE, with convergence analysis to support its validity. 
}


\ifplainver


    \title{\papertitle}

 \author{Mingjie Shao$^\dag$, Wing-Kin Ma$^\ddag$, Ya-Feng Liu$^\S$ and Meng Xu$^\dag$ \\[1em]
    $^\dag$State Key Laboratory of Mathematical Sciences,\\ Academy of Mathematics and Systems Science, Chinese Academy of Sciences, Beijing, China\\[0.5em]
     $^\ddag$Department of Electronic Engineering, The Chinese University of Hong Kong, \\
    Hong Kong, China\\[0.5em]
    $^\S$Ministry of Education Key Laboratory of Mathematics and Information Networks, \\
    School of Mathematical Sciences, Beijing University of Posts and Telecommunications,\\
     Beijing, China\\[1em]
     E-mails: mingjieshao@amss.ac.cn, wkma@ee.cuhk.edu.hk,
     yafengliu@bupt.edu.cn,\\
     xumeng22@mails.ucas.ac.cn
    }
    
    \maketitle

    \begin{abstract}
    \paperabstract
   \end{abstract}

\else
    \title{\papertitle}

    \ifconfver \else {\linespread{1.1} \rm \fi

    \author{Mingjie Shao, Wing-Kin Ma, Ya-Feng Liu and Meng Xu}

    \maketitle

    \ifconfver \else
        \begin{center} \vspace*{-2\baselineskip}
        \end{center}
    \fi

    \begin{abstract}
    \paperabstract
    \end{abstract}


    \begin{IEEEkeywords} 
    multiuser MISO, WMMSE, first-order methods, convergence analysis, ergodic rate, extrapolation, utility maximization
    \end{IEEEkeywords}

    \ifconfver \else \IEEEpeerreviewmaketitle} \fi

 \fi

\ifconfver \else
    \ifplainver \else
        \newpage
\fi \fi



%
%


\newpage

\section{Introduction}
\label{sect:introduction}

The WMMSE method has been a popular method of choice for multiuser MIMO precoding optimization.
Designed for rate maximization, it has a benign structure algorithmically and possesses the property of convergence to a stationary point theoretically.
Focusing on MISO sum-rate optimization, part one of this paper constructed an analysis framework for a family of WMMSE and gradient-based methods.
The convergence rate was analyzed, and behaviors suggested by the analysis were examined.
A new efficient method, called relaxed WMMSE (RWMMSE), was derived from the family.
As part two of this paper, we continue by exploring three problems.

\subsection{Ergodic Rate Maximization}
\label{sect:intro_ergodic}

We consider ergodic-rate maximization, which arises in the scenario of block fading channels with channel distribution information at the transmitter~\cite{caire2018ergodic}.
Ergodic-rate optimization was studied in the prior work, as will be reviewed next, and the challenge lies in the lack of tractable or easy-to-handle expressions for the ergodic rate in general.
We are interested in finding an approximation that is simple and is amenable to our analysis framework.
Taking intuitions from the old idea of ``long-term'' SINR (LT-SINR) in the 2000s~\cite{bengtsson2018optimum,schubert2004solution}, we use the LT-SINR to build a closed-form ergodic-rate approximation.
We will show that, for complex circular Gaussian channels, our LT-SINR-based formula approximates the ergodic rate to within $0.8327$ bits.
Also, our framework can be straightforwardly applied.

In the prior literature, ergodic-rate optimization is typically tackled by sample average approximation (SAA) or stochastic approximation (SA) methods~\cite{Razaviyayn2013stoc,sanjabi2014joint,Yang2015,joudeh2016sum}.
They draw samples from the channel distribution and use them to estimate quantities such as the objective, gradient and majorant.
One such representative method is the stochastic WMMSE method~\cite{Razaviyayn2013stoc}, which is a stochastic majorization-minimization (MM) method; see \cite{mairal2013stochastic}.
SAA and SA methods generally require large amounts of samples, or iterations, to provide accurate results.
There are also works that approximate the ergodic rate and related quantities deterministically.
One class of methods uses random matrix theory~\cite{couillet2011deterministic} to pose the approximation problem as a set of equations, and then handles the latter by fixed-point methods \cite{lu2019robust,wang2026stochastic}.
It would be most desirable to have a simple closed-form, and provably accurate, approximation.
In \cite{negro2012sum}, an approximation based on expected MSEs w.r.t. the channels was considered under the WMMSE formulation.
Moreover, the MISO ergodic rate has a simple lower bound formula~\cite{caire2018ergodic} and can be used to approximate the ergodic-rate problem.
However we are unaware of an existing result that provides an approximation accuracy guarantee.

We presented the LT-SINR-based approximation in a conference paper \cite{shao2017simple}.
At that point the result applied only to the zero-mean Gaussian case.
In this work we overcome the nonzero-mean case.
We employ a specialized non-central Chi-square log-moment result~\cite{moser2020expected} and use it carefully to derive the desired result.

\subsection{Extrapolation}
\label{sect:intro_extrapolation}

We explore the potential of extrapolation for the WMMSE-based scheme under our framework.
In first-order convex optimization, it is well-known that applying extrapolation to a gradient-based method, or, specifically, Nesterov's fast gradient method~\cite{nesterov1983method} or FISTA~\cite{Beck2009}, gives rise to better convergence results.
That aroused researchers' interest in employing extrapolation in non-convex optimization.
Numerical results have shown that extrapolated gradient-based methods have faster convergence in a range of non-convex applications~\cite{Yin2013,xu2017globally,shao2019framework,wu2020hybrid,liu2026scalable,tranter2017fast},
and convergence analysis for the non-convex case was also considered~\cite{Yin2013,xu2017globally,shao2019framework,wu2020hybrid,ghadimi2016accelerated}.
As an observation in part one, the WMMSE-based method family can be seen as a quadratically generalized gradient-based scheme.
This motivates us to consider extrapolation of the WMMSE-based scheme, in the same spirit as the extrapolated gradient-based methods.
As will be seen in numerical results, the extrapolated WMMSE-based methods converge faster than their original counterparts and the runtime improvement can be significant.
We also provide a convergence rate analysis for the extrapolated WMMSE-based scheme,
where we incorporate some proof idea of the extrapolated gradient-based methods \cite{xu2017globally,wu2020hybrid} into our analysis framework.
The special MISO rate function properties shown in part one plays a key role in our analysis, as we will detail.

As a related prior work, the study \cite{shen2024accelerating} applied extrapolation under the fractional programming framework.
The resulting method is an extrapolated gradient-based method.

\subsection{Utility Maximization}
\label{sect:intro_utility}

We consider rate-utility maximization.
Specifically we examine the cases of proportionally fair utility and harmonic mean utility.
The WMMSE method for rate-utility maximization, with the above two utility functions as special cases, was described in the original WMMSE work~\cite{shi2011iteratively}.
As will be elaborated upon, there is a loophole with the application of WMMSE to the above two utility cases.
Simply speaking,  from the MM viewpoint, the surrogate function of WMMSE is {\em not} a majorant for the above two cases.
This loophole can be fixed by applying an extra step-size-based update step, leveraging ideas from successive convex approximation~\cite{razaviyayn2013unified,bonettini2016variable,scutari2013decomposition}.
To the best of our knowledge, such a solution has not been explored.
We incorporate an Armijo line-search-based (LSB) update strategy~\cite{razaviyayn2013unified,bonettini2016variable} into our analysis framework, leading to an LSB WMMSE-based scheme.
By extending the rate function properties in part one to the utility case, we prove the convergence rate of the LSB WMMSE-based scheme.
Numerical results will show that the LSB WMMSE-based scheme works properly.
The possible divergence of WMMSE will also be illustrated.

\subsection{Organization}

The notation and basic notions used in this part-two paper follow those in part one, and the reader is referred to Section~II of part one for details.
The organization is as follows.
Section~\ref{sect:pt1_summary} summarizes the results in part one.
Sections~\ref{sect:ergodic_rate}, \ref{sect:extrapolate} and \ref{sect:utility_maximization} 
consider
ergodic-rate maximization, extrapolation, and utility maximization, resp.
Section~\ref{sect:conclusion} concludes the whole work.

\section{Summary of Part One}
\label{sect:pt1_summary}

In part one
we considered the following problem 
    \begin{equation} \label{eq:sum_mlops_prob}
        \min_{\bx \in \setX} \, f(\bx) = \underbrace{ \Bigg[   \sum_{i=1}^K  \overbrace{- \log \left( 1 + \frac{\bx^\her \bA_i \bx}{\bx^\her \bB_i \bx + 1} \right)}^{=\varphi_i(\bx)} \Bigg] }_{=\phi(\bx)} + \rho(\bx), 
    \end{equation}
where $\bA_i, \bB_i \in \Hbb^n_+$; $\setX \subseteq \Cbb^n$ is non-empty convex; $\rho: \Cbb^n \rightarrow \Rbb$ is directionally differentiable;
$\varphi_i$ and $\phi$ are called the MLOPS function and the sum-MLOPS function, resp.
This problem covers the multiuser MISO sum-rate problem
    \begin{equation} \label{eq:sum_rate_prob}
        \min_{\bw \in \setW} \,     \underbrace{\Bigg[ \sum_{i=1}^K  - \overbrace{\log \Bigg( 1 +  \frac{| \bh_i^\her \bw_i |^2}{\sum_{j \neq i} | \bh_i^\her \bw_j |^2 +  \sigma_v^2} \Bigg)}^{= {\sf R}_i(\bw)} \Bigg]}_{=\phi(\bw)}   +   \rho(\bw)
    \end{equation}
as a special case. 
We studied the innate characteristics of $\varphi_i$. In particular, $\phi$ and $\nabla \phi$ were shown to exhibit quadratically generalized Lipschitz continuous properties
\begin{align}
     | \phi(\by) - \phi(\bx) | & \leq 2 \sqrt{K} \| \bC^{1/2} (\by - \bx ) \|_2, 
    \label{eq:gLip_1}
    \\
    | \phi(\by) - \phi(\bx) - \langle \nabla \phi(\bx), \by -\bx \rangle | & \leq \| \bC^{1/2} (\by - \bx ) \|_2^2, 
    \label{eq:gLip_2}
    \\
    \| \nabla \phi(\by) - \nabla \phi(\bx) \|_2 & \leq 2 \| \bC \|_2^{1/2} \| \bC^{1/2} (\by - \bx ) \|_2,
\end{align}
for any $\bx,\by \in \Cbb^n$, where 
\[
    \bC = \bC_1 + \cdots + \bC_K, \qquad \bC_i = \bA_i + \bB_i.
\]
Further, we revealed that the WMMSE method, the XMMSE method and the new RWMMSE method---or collectively the WMMSE-based scheme---fall in   an MM framework
\begin{equation} \label{eq:mlops_mm}
    \bx^{k+1} \in \argmin_{\bx \in \setX} \, g(\bx|\bx^k) = \psi(\bx|\bx^k)+ \rho(\bx),
\end{equation}
where $\psi$ 
is given by
\begin{align}
        \label{eq:mlops_maj}
        \psi(\by|\bx) & =\phi(\bx) +  \langle \nabla \phi(\bx),\by -\bx \rangle + 
        \| \bS(\bx)^{1/2} (\by-\bx) \|_2^2;
\end{align}
the matrix $\bS(\bx) \in \Hbb_+^n$ is any matrix that satisfies\footnote{In part one, we consider a broader scope where $\bS(\bx)$ satisfies either \eqref{eq:mlops_C_bound} or $\bT(\bx) \preceq \bS(\bx) \preceq \| \bC \|_2 \bI$ so that the framework also covers the proximal gradient method. In part two, we want to focus on methods that exhibit WMMSE structures. The results to be shown trivially extend to the proximal gradient method.}
\begin{equation}
    \label{eq:mlops_C_bound}
    \bT(\bx) \preceq \bS(\bx) \preceq \bC, 
    \qquad \text{for all $\bx \in \Cbb^n$,}
\end{equation}
with
\[
    \bT(\bx) = \sum_{i=1}^K ( \alpha_i(\bx) \bA_i + \beta_i(\bx) \bB_i ),
\]
and
$\alpha_i(\bx) \in [0,\beta_i(\bx)]$, $\beta_i(\bx) \in [0,1]$ defined in Proposition 2 in part one.
Specifically,
the XMMSE, WMMSE and RWMMSE methods choose
\begin{align}
    \label{eq:S_xmmse}
    \bS(\bx) & = \bT(\bx), \\
    \label{eq:S_wmmse}
    \bS(\bx) & = \textstyle \sum_{i=1}^K \beta_i(\bx) \bC_i, \\
    \label{eq:S_rwmmse}
    \bS(\bx) & = \beta_{\rm max}(\bx) \bC,
\end{align}
resp., where $\beta_{\rm max}(\bx) = \max_{1 \leq  i \leq K} \beta_i(\bx)$.
As the main conclusion in part one, we showed the following convergence rate result for the WMMSE-based scheme
\begin{align}
    \min_{k=1,\ldots,T} s(\bx^{k}) \leq 
        \sqrt{\frac{8 \| \bC \|_2 (f(\bx^0) - f(\bx^\star))}{T}},
        \label{eq:thm_pt_1main:stat}
\end{align}
where $\bx^\star$ denotes an optimal solution to problem~\eqref{eq:sum_mlops_prob};
\begin{equation}
    \label{eq:stat_s}
    s(\hat{\bx}) = \sup_{\bx \in \setX \setminus \{ \hat{\bx} \}} - \frac{f'(\hat{\bx};\bx-\hat{\bx})}{\| \bx-\hat{\bx} \|_2},
    \quad \text{$\hat{\bx} \in \setX$,}
\end{equation}
is an $\epsilon$-stationarity measure.
We also used this framework to study the convergence rate of the proximal gradient method and the inexact variant of the WMMSE-based scheme.

It is worth noting that the WMMSE-based scheme may be viewed as a quadratically generalized form of the proximal gradient method,
which
considers a successive minimization
\begin{align}
    \label{eq:pg_maj}
    \bx^{k+1} & = \argmin_{\by \in \setX} \,
    \langle \nabla   \phi(\bx^k) ,\by \rangle + \eta_k \| \by - \bx^k \|_2^2 + \rho(\by)
\end{align}
for some $\eta_k > 0$.
As can be seen in \eqref{eq:mlops_mm}--\eqref{eq:mlops_maj}, the WMMSE-based scheme employs a similar minimization where the proximity governing term $\eta_k \| \cdot \|_2^2$ 
is replaced by $\| \bS^{1/2}(\bx^k) (\cdot) \|_2^2$.
This view will serve as the intuition of the extrapolated WMMSE-based scheme in Section~\ref{sect:extrapolate}.

We also take this opportunity to justify an assumption to be made later. 
Specifically the assumption is
\begin{equation}
    \label{eq:bound_on_S}
   \underaccent{\bar}{\beta}_k   \bC \preceq \bS(\bx^k) \preceq \bar{\beta}_k  \bC,
\end{equation}
for some constants $\bar{\beta}_k, \underaccent{\bar}{\beta}_k  > 0$.
We see from \eqref{eq:S_xmmse}--\eqref{eq:S_rwmmse} that 
XMMSE, WMMSE and RWMMSE naturally satisfy \eqref{eq:bound_on_S} for $\bar{\beta}_k \geq \underaccent{\bar}{\beta}_k \geq 0$.
It can be shown that $\underaccent{\bar}{\beta}_k  > 0$ holds if $\bx^\her \bA_i \bx > 0$ for all $i$, which should generally be the case in practice.
We can also enforce $\underaccent{\bar}{\beta}_k  > 0$ by modifying $\alpha_i(\bx)$ (resp. $\beta_i(\bx)$) as $\max\{ \delta, \alpha_i(\bx) \}$ (resp. $\max\{ \delta, \beta_i(\bx) \}$) for some small $\delta > 0$ in \eqref{eq:S_xmmse}--\eqref{eq:S_rwmmse}.

\section{Ergodic Rate Maximization}
\label{sect:ergodic_rate}
\subsection{Background}

Consider the sum-ergodic-rate problem
    \begin{equation} \label{eq:erg_sum_rate_prob}
        \min_{\bw \in \setW} \,  \Bigg[   \sum_{i=1}^K  - \mathop{\Exp}_{\bh_i\sim \setD_i}[ {\sf R}_i(\bw,\bh_i) ] \Bigg]  +   \rho(\bw) , 
    \end{equation}
as an extension of the sum-rate problem \eqref{eq:sum_rate_prob},
where $\setD_i$ denotes the distribution of the channel $\bh_i$;
\begin{equation}
    {\sf R}_i(\bw,\bh_i) = \log\Bigg( 1 +  \underbrace{\frac{| \bh_i^\her \bw_i |^2}{\sum_{j \neq i} | \bh_i^\her \bw_j |^2 +  \sigma_v^2}}_{={\sf SINR}_i(\bw,\bh_i)} \Bigg)
    \nonumber 
\end{equation}
denotes the achievable rate of the $i$-th user when $\bh_i$ is given.
The signal model for this ergodic-rate case can be found in the literature \cite{caire2018ergodic} and is reviewed in part one, Appendix C.
In this context, the base station does not know the channel $\bh_i$ but has information of the channel distribution.
The challenge of the ergodic rate problem is that the ergodic rate $\mathop{\Exp}_{\bh_i\sim \setD_i}[ {\sf R}_i(\bw,\bh_i) ]$ generally lacks a simple expression; see, e.g., \cite[Theorem~1]{Bjornson2010}, for the case of $\setD_i = \mathcal{CN}(\bzero,\bSig_i)$.

As discussed in the Introduction, 
the above challenge can be tackled by sample average or stochastic approximations, such as the stochastic WMMSE method~\cite{Razaviyayn2013stoc},
or by tractable approximations.
Here we name one simple tractable method.
Define 
\begin{align}
    {\sf SINR}_i^{\rm lb}(\bw) & = \frac{|\Exp_{\bh_i} [\bh^\her_i \bw_i ] |^2}{ \sum_{j \neq i} \Exp_{\bh_i}[ |\bh^\her_i  \bw_j|^2 ]  + {\rm var}(\bh^\her_i \bw_i) + \sigma_v^2 }
    \nonumber \\
    & = \frac{ | \bar{\bh}_i^\her \bw_i |^2 }{ \sum_{j \neq i} \bw_j^\her \bR_i \bw_j + \bw_i^\her \bSig_i   \bw_i  + \sigma_v^2  },
    \label{eq:sinr_lb}
\end{align}
where 
$\bar{\bh}_i = \Exp [\bh_i]$, $\bSig_i= {\rm Cov}( \bh_i )$ and $\bR_i = \Exp [\bh_i \bh_i^\her ] = \bar{\bh}_i \bar{\bh}_i^\her + \bSig_i$ denote the mean, covariance and correlation of $\bh_i$, resp.; 
${\rm var}(\cdot)$ and ${\rm Cov}(\cdot)$ denote the variance and covariance, resp.
It is known in information theory that 
\begin{equation}
    \label{eq:rate_sinr_lb}
    \mathop{\Exp}_{\bh_i\sim \setD_i}[ {\sf R}_i(\bw,\bh_i) ] 
    \geq \log( 1 + {\sf SINR}_i^{\rm lb}(\bw) ); 
\end{equation}
see \cite{caire2018ergodic} and the references therein.
We call 
$\log( 1 + {\sf SINR}_i^{\rm lb}(\bw) )$
the SINR lower bound (SINR-LB) approximation of the ergodic rate $\mathop{\Exp}_{\bh_i\sim \setD_i}[ {\sf R}_i(\bw,\bh_i) ]$,
and the expression in \eqref{eq:sinr_lb} the SINR-LB.
The SINR-LB approximation of the sum-ergodic-rate problem~\eqref{eq:erg_sum_rate_prob} can be handled by the WMMSE method (more precisely, an appropriate, but simple, modification of WMMSE).

\subsection{Main Results}

Consider the following performance metric 
\begin{align}
    {\sf SINR}_i^{\rm lt}(\bw) & = \frac{\Exp_{\bh_i} [ |\bh^\her_i \bw_i |^2 ] }{ \sum_{j \neq i} \Exp_{\bh_i}[ |\bh^\her_i \bw_j|^2]  + \sigma_v^2 }
    \nonumber \\
    & = \frac{ \bw_i^\her \bR_i \bw_i }{ \sum_{j \neq i} \bw_j^\her \bR_i \bw_j + \sigma_v^2  }.
\end{align}
The above formula is called the long-term SINR (LT-SINR). 
It is an intuitively reasonable metric, measuring the average signal and interference powers over the channel to determine the signal strength relative to the interference and noise.
The LT-SINR has been used in SINR-constrained beamforming and SINR-fair beamforming~\cite{bengtsson2018optimum,schubert2004solution}.
The LT-SINR seems unrelated to the ergodic rate at first look, and it was rarely seen in rate optimization. 
The following result draws a connection between the two.
\begin{Theorem}
    {\bf (LT-SINR ergodic-rate approximation and its acccuracy)}
    \label{thm:erg}
    Suppose that $\setD_i = \mathcal{CN}(\bar{\bh}_i,\bSig_i)$. Then
    \begin{equation}
        \left| \mathop{\Exp}_{\bh_i\sim \setD_i}[ {\sf R}_i(\bw,\bh_i) ] - \log( 1 + {\sf SINR}_i^{\rm lt}(\bw) ) \right| \leq \gamma,
        \nonumber 
    \end{equation}
    where $\gamma \approx 0.5772$ is the Euler constant.
\end{Theorem}
We call $\log( 1 + {\sf SINR}_i^{\rm lt}(\bw) )$ the LT-SINR approximation of the ergodic rate $\mathop{\Exp}_{\bh_i\sim \setD_i}[ {\sf R}_i(\bw,\bh_i) ]$.
Theorem~\ref{thm:erg} asserts that the LT-SINR approximation achieves an accuracy of within $\gamma / \log(2) \approx 0.8327$ bits for complex circular Gaussian channels.
The proof of Theorem~\ref{thm:erg} is shown in  Appendix~\ref{app:proof_thm_ergodic}.

Let us describe some insights underlying Theorem~\ref{thm:erg}.
The ergodic rate for a possibly nonzero-mean Gaussian channel is intimately related to logarithmic moments of non-central Chi-square distributions, and the latter is a specialized subject.
We employ the following result by Moser~\cite{moser2020expected}.
\begin{Lemma} \label{lem:moser}
{\bf [Theorems 1 and 7 in \cite{moser2020expected}, the case of $2$ degrees of freedom]}
    Let $z \sim \mathcal{CN}(\mu,1)$, where $\mu \in \Cbb$. Then
    \[
        \Exp_z[   \log(|z|^2)  ] \geq \log(1+ |\mu|^2) - \gamma. 
    \]
\end{Lemma}
To see how it is used, consider the following example:
\[
\bar{R}  = \mathop{\Exp}_{h \sim \mathcal{CN}(\bar{h},\sigma_h^2)} [ \log(1+ |h|^2)].
\]
Let $z = h/\sigma_h  \sim \mathcal{CN}(\bar{h}/\sigma_h,1)$,
let $\theta \in (0,1)$, and let $\bar{\theta}= 1- \theta$. Then
\allowdisplaybreaks
\begin{align*}
    \bar{R} 
      & = {\Exp}_{h} \left[ \log\left(  \frac{\bar{\theta}}{\bar{\theta}} + \frac{\theta |h|^2}{\theta}  \right)   \right] \\
    & \geq  {\Exp}_{h} \left[ \bar{\theta} \log\left(  \frac{1}{\bar{\theta}} \right)  + \theta \log\left(  \frac{ |h|^2}{\theta}  \right)   \right] \\
    &  =  {\Exp}_{z} \left[ \bar{\theta} \log\left(  \frac{1}{\bar{\theta}} \right)  + \theta \log\left(  |z|^2  \right) + \theta \log\left(  \frac{ \sigma_h^2}{\theta}  \right)    \right] \\
    & \geq \bar{\theta} \log\left(  \frac{1}{\bar{\theta}} \right) + \theta \log \left(1+\frac{|\bar{h}|^2}{\sigma_h^2} \right) - \theta \gamma + \theta \log\left(  \frac{ \sigma_h^2}{\theta}  \right) \\
    & \geq \bar{\theta} \log\left(  \frac{1}{\bar{\theta}} \right) + \theta \log \left(\frac{\sigma_h^2+ |\bar{h}|^2}{\theta} \right) - \gamma, 
\end{align*}
where the second equation is due to Jensen's inequality; the fourth equation is due to Lemma~\ref{lem:moser}.
By choosing $\theta = (\sigma_h^2+ |\bar{h}|^2)/(1+ \sigma_h^2+ |\bar{h}|^2)$, we get
\begin{equation}
    \bar{R} 
    \geq \log(1+ |\bar{h}|^2 + \sigma_h^2) - \gamma.
    \nonumber
\end{equation}
The above illustrates a key idea of the proof of Theorem~\ref{thm:erg}. 

Consider the LT-SINR approximation
    \begin{equation} \label{eq:lt_erg_sum_rate_prob}
        \min_{\bw \in \setW} \,  \Bigg[   - \sum_{i=1}^K  \log( 1 + {\sf SINR}_i^{\rm lt}(\bw)) \Bigg]  +  \rho(\bw)  
    \end{equation}
of the sum-ergodic-rate problem \eqref{eq:erg_sum_rate_prob}.
The above problem is an instance of the sum-MLOPS problem~\eqref{eq:sum_mlops_prob} with 
$$\bA_i = \frac{1}{\sigma_v^2} [ (\be_i \be_i^\her) \otimes \bR_i ], \quad \bB_i =  \frac{1}{\sigma_v^2} [ (\bI - \be_i \be_i^\her) \otimes  \bR_i ],$$ and our framework in part one readily applies. The WMMSE-based methods can be straightforwardly derived for problem~\eqref{eq:lt_erg_sum_rate_prob},
and they enjoy the convergence result in \eqref{eq:thm_pt_1main:stat} with
\[
    \| \bC \|_2 = \frac{ \left\| \sum_{i=1}^K \bR_i \right\|_2}{\sigma_v^2} \leq \frac{ \sigma_{\rm max}(\bar{\bH})^2 + \sum_{i=1}^K  \sigma_{\rm max}(\bSig_i)}{\sigma_v^2},
\]
where $\bar{\bH} = [~ \bar{\bh}_1, \ldots, \bar{\bh}_K ~]$.
As an example, Algorithm~\ref{Alg:wmmse_lt} shows the pseudo-code of the WMMSE method for problem~\eqref{eq:lt_erg_sum_rate_prob}.
For the sum-power constraint case, 
the MM steps (line 5 of Algorithm~\ref{Alg:wmmse_lt}) can be efficiently solved by the line search algorithm used in the standard WMMSE method; see the review in part one, Appendix D.

\begin{algorithm}[t]
	\caption{WMMSE method for problem~\eqref{eq:lt_erg_sum_rate_prob}}

	\begin{algorithmic}[1]
		 \STATE {\bf given} a starting point $\bw$ 

		\REPEAT

		\STATE  $ \bu_i  \leftarrow \frac{1}{\sum_{j=1}^{K}  \bw_j^\her \bR_i \bw_j + \sigma_v^2 } \bR_i^{1/2} \bw_i, \quad i=1,\ldots, K$


\smallskip

\STATE $\theta_i   \leftarrow \frac{1}{1- \bu_i^\her \bR_i^{1/2} \bw_i}, \quad i=1,\ldots, K$ 

\smallskip

\STATE $\bw \leftarrow \argmin_{\bw \in \setW} \sum_{i=1}^K \theta_i q_i(\bw,\bu_i) + \rho(\bw)$, where
\ifconfver
\begin{align*}
    q_i(\bw,\bu_i) & = 1 - 2 \langle \bR_i^{1/2} \bu_i, \bw_i \rangle \\
    &
     + ( \textstyle \sum_{j=1}^K \bw_j^\her \bR_i \bw_j + \sigma_v^2 ) \| \bu_i \|_2^2
\end{align*}
\else
\begin{align*}
    q_i(\bw,\bu_i) & = 1 - 2 \langle \bR_i^{1/2} \bu_i, \bw_i \rangle  + ( \textstyle \sum_{j=1}^K \bw_j^\her \bR_i \bw_j + \sigma_v^2 ) \| \bu_i \|_2^2
\end{align*}
\fi

		\UNTIL {a stopping rule is met}

        \STATE {\bf output} $\bw$

	\end{algorithmic}\label{Alg:wmmse_lt}

\end{algorithm}

As a remark, our framework also applies to the SINR-LB approximation \eqref{eq:rate_sinr_lb} of the sum-ergodic-rate problem \eqref{eq:erg_sum_rate_prob}, with $\bA_i = [(\be_i \be_i^\her) \otimes (\bar{\bh}_i \bar{\bh}_i^\her) ]/ \sigma_v^2$, $\bB_i = [(\bI - \be_i \be_i^\her) \otimes \bR_i +  (\be_i \be_i^\her) \otimes \bSig_i ]/ \sigma_v^2$.


\subsection{Numerical Results}

The simulation settings are similar to those in part one.
For the channel model, we use a Rician-like multipath model with a uniform linear array configuration at the base station,
specifically,
\[
    \bh_i \sim \setD_i=\mathcal{CN}(\bar{\bh}_i, \bSig_i),
\]
where 
\[
    \bar{\bh}_i = \alpha_i \ba(\theta_i)
\]
represents the specular path component with complex path gain $\alpha_i$ and angle $\theta_i$;
\[
    \ba(\theta) = (1, e^{-\jj \frac{2\pi d}{\lambda}\sin(\theta)},\ldots,  e^{-\jj \frac{2\pi d}{\lambda}(N-1)\sin(\theta)})
\]
is the array response w.r.t. angle $\theta$, with $\lambda$ and $d$ being the wavelength and inter-antenna spacing, resp.;
\[
    \bSig_i = \sum_{j=1}^{L_{\sf path}} \varsigma_{i,j}^2 \ba(\vartheta_{i,j}) \ba(\vartheta_{i,j})^\her
\]
characterizes the scattering path components in terms of the covariance,
with $L_{\sf path}$ being the number of paths, and $\vartheta_{i,j}$ and $\varsigma_{i,j}^2$ being the angle and power of the $j$-th path, resp.
At each simulation trial, the model parameters are randomly generated, where $\alpha_i\sim {\cal CN}(0,\sigma_{\alpha}^2)$,
$\theta_i$ is uniformly distributed on $[-70^{\circ},70^{\circ}]$,
$\varsigma_{i,j}^2$ is uniformly distributed on $[0.5,1.5]/L_{\sf path}$ (so that $\Exp[\sum_{j=1}^{L_{\sf path}}\varsigma_{i,j}^2] =1$), and $\vartheta_{i,j}$ is uniformly distributed on $[\theta_i-10^{\circ},\theta_i+10^{\circ}]$.
We fix $L_{\sf path}=4$ and $\lambda/d = 1/2$.
Moreover, for the initialization, we choose 
\[
    \bw_i = \frac{1}{Z} \sqrt{\lambda_{\rm max}(\bR_i)} \bq_{\rm max}(\bR_i), \qquad i=1,\ldots,K,
\]
where $\lambda_{\rm max}(\bR_i)$ and $\bq_{\rm max}(\bR_i)$ denote the principal eigenvalue and eigenvector of $\bR_i$, resp;
$Z$ is a normalizing constant such that $\| \bw \|_2^2 = P$.
We benchmark our LT-SINR WMMSE method (WMMSE for \eqref{eq:lt_erg_sum_rate_prob}), the SINR-LB WMMSE method (the SINR-LB counterpart of the above) and the  stochastic WMMSE method \cite{Razaviyayn2013stoc}.

\begin{figure*}[!t]
    \centering
    \begin{subfigure}[t]{0.32\linewidth}
      \centering
      \includegraphics[width=\textwidth]{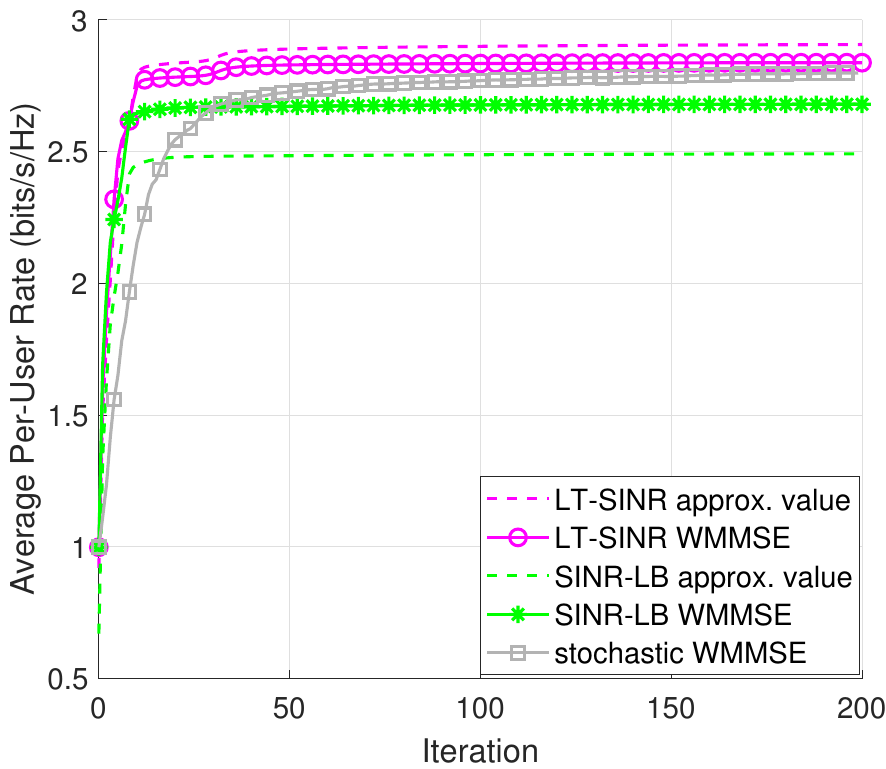}
      \caption{$\sigma_{\alpha}  = 1$}
    \end{subfigure}\hfill
    \begin{subfigure}[t]{0.32\linewidth}
      \centering
      \includegraphics[width=\textwidth]{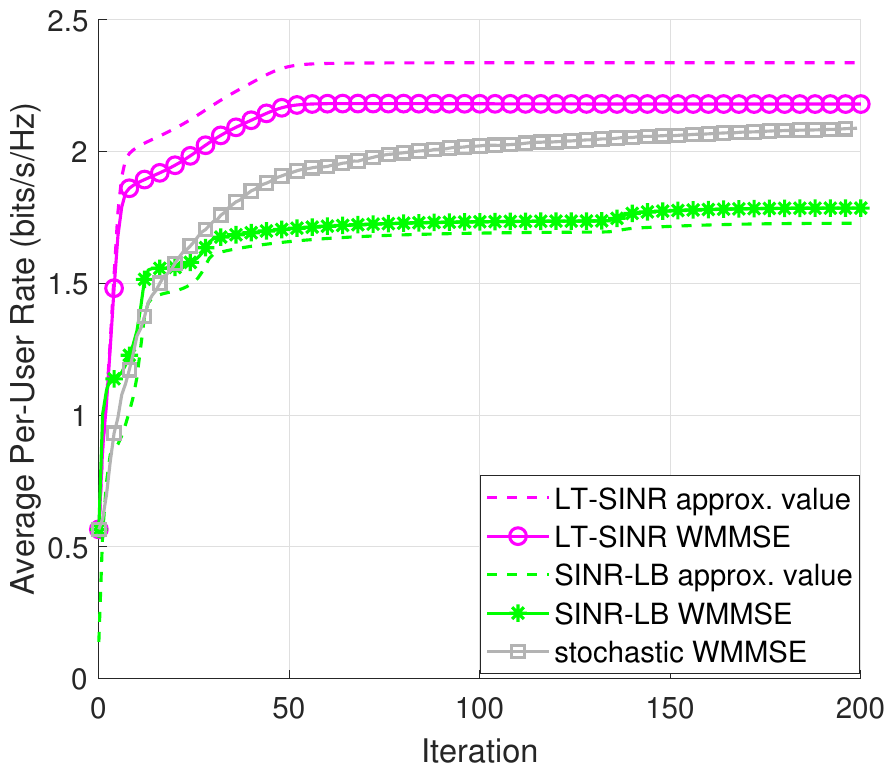}
      \caption{$\sigma_{\alpha}  = 0.5$}
    \end{subfigure}\hfill
    \begin{subfigure}[t]{0.32\linewidth}
      \centering
      \includegraphics[width=\textwidth]{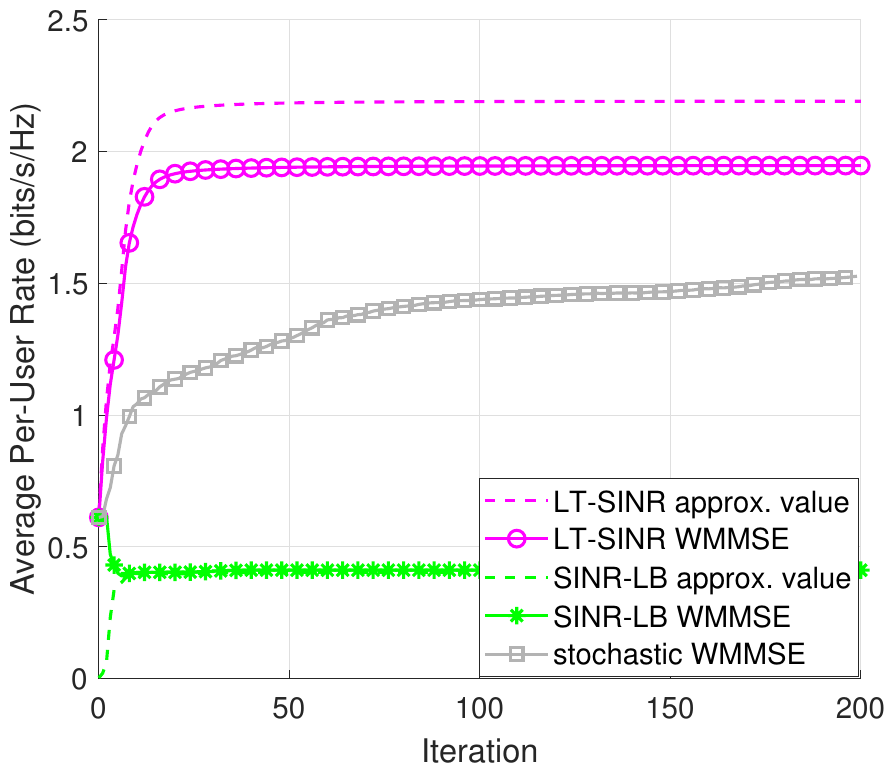}
      \caption{$\sigma_{\alpha}  = 0.1$}
    \end{subfigure}

    \caption{Convergence   of ergodic rate and surrogate, $N=16$, $K=16$.}
    \label{fig:conv_ergodic_N16K16}
\end{figure*}

\begin{figure*}[!t]
    \centering
    \begin{subfigure}[t]{0.32\linewidth}
      \centering
      \includegraphics[width=\textwidth]{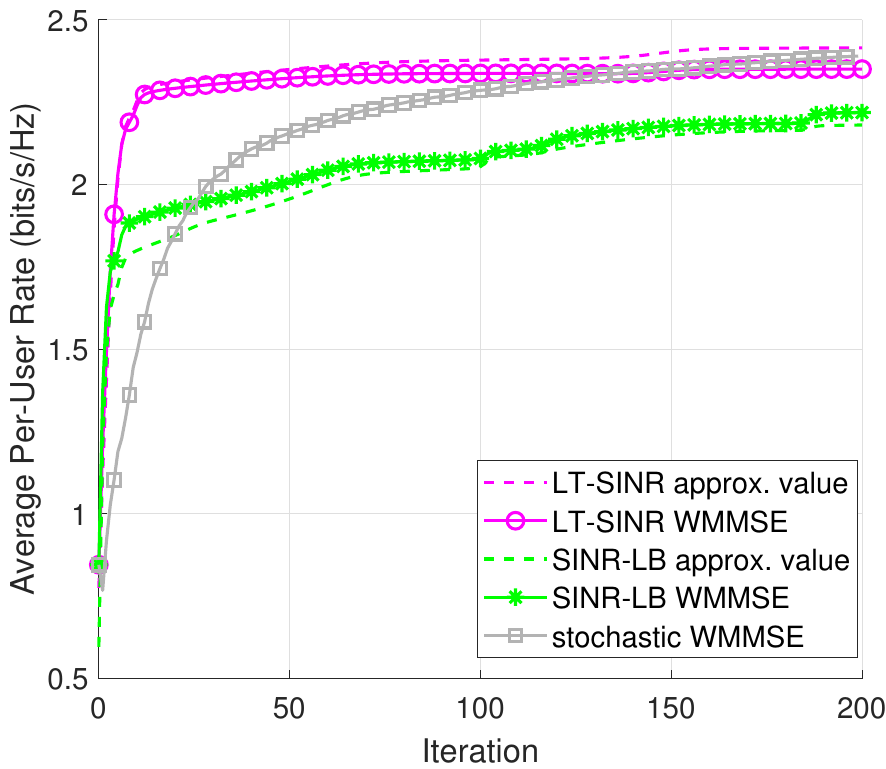}
      \caption{$\sigma_{\alpha}  = 1$}
    \end{subfigure}\hfill
    \begin{subfigure}[t]{0.32\linewidth}
      \centering
      \includegraphics[width=\textwidth]{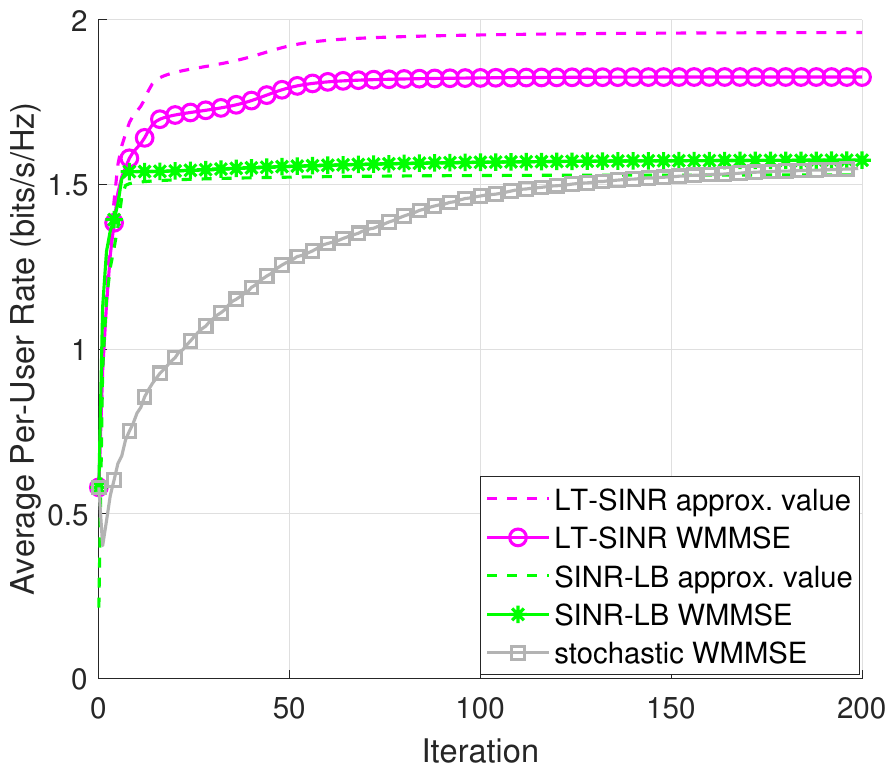}
      \caption{$\sigma_{\alpha}  = 0.5$}
    \end{subfigure}\hfill
    \begin{subfigure}[t]{0.32\linewidth}
      \centering
      \includegraphics[width=\textwidth]{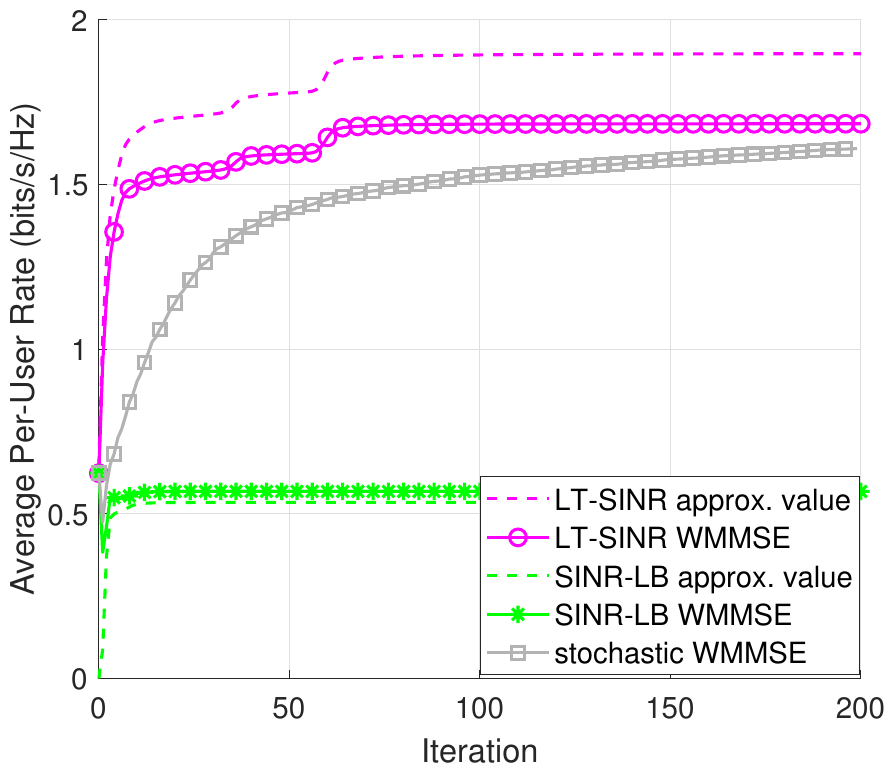}
      \caption{$\sigma_{\alpha}  = 0.1$}
    \end{subfigure}

    \caption{Convergence of ergodic rate and surrogate, $N=32$, $K=32$.}
    \label{fig:conv_ergodic_N32K32}
\end{figure*}

Figs.~\ref{fig:conv_ergodic_N16K16}--\ref{fig:conv_ergodic_N32K32} give one-realization illustrations of $(\sum_{i=1}^K  \mathop{\Exp}_{\bh_i\sim \setD_i}[ {\sf R}_i(\bw,\bh_i) ] )/K$, the per-user average ergodic rate, over the iteration number. 
The figures also show the approximate ergodic-rate value $(\sum_{i=1}^K  \log(1+{\sf SINR}_i^{\rm lt}(\bw)  )/K$ of LT-SINR WMMSE, labeled in the legend as ``LT-SINR approx. value,''
as well as the SINR-LB counterpart.
We observe the following.
First, LT-SINR WMMSE converges faster than stochastic WMMSE.
Second, the ergodic-rate performance of LT-SINR WMMSE is generally satisfactory, comparable to stochastic WMMSE. 
Third, LT-SINR WMMSE achieves better ergodic-rate values than SINR-LB WMMSE.
In fact, SINR-LB WMMSE has performance deterioration for smaller $\sigma_\alpha$, which corresponds to smaller channel means.
Fourth, for LT-SINR WMMSE, the gaps between the ergodic rates and the approximate values are seen to be within $0.8327$ bits, which corroborates the accuracy bound in Theorem~\ref{thm:erg}.

\begin{figure*}[!t]
    \centering
    \begin{subfigure}[t]{0.32\linewidth}
      \centering
      \includegraphics[width=\textwidth]{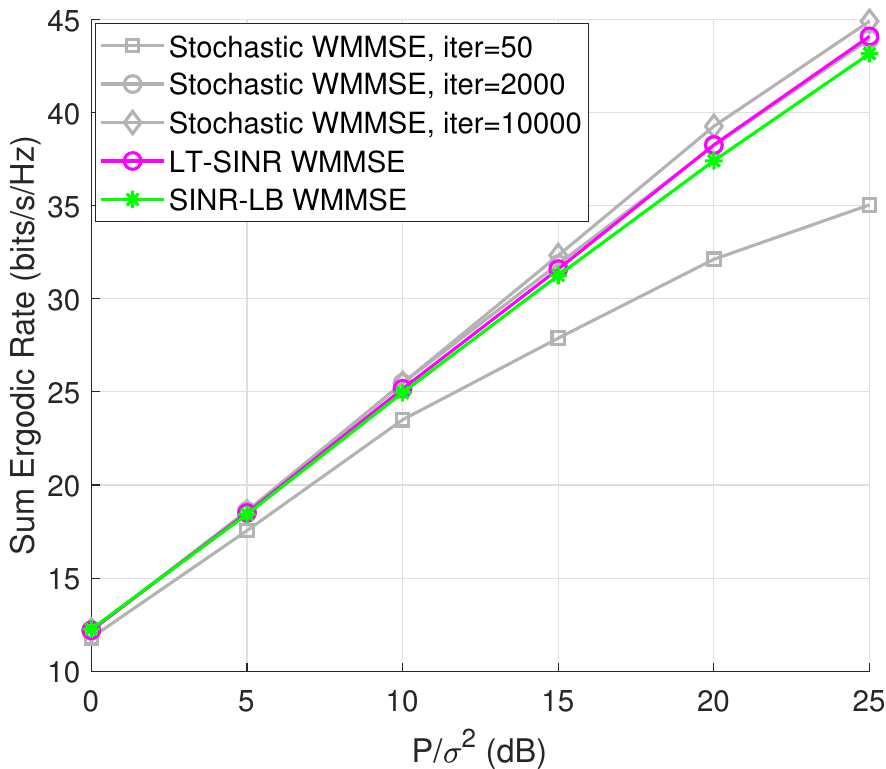}
      \caption{$\sigma_{\alpha}  = 1$}
    \end{subfigure}\hfill
    \begin{subfigure}[t]{0.32\linewidth}
      \centering
      \includegraphics[width=\textwidth]{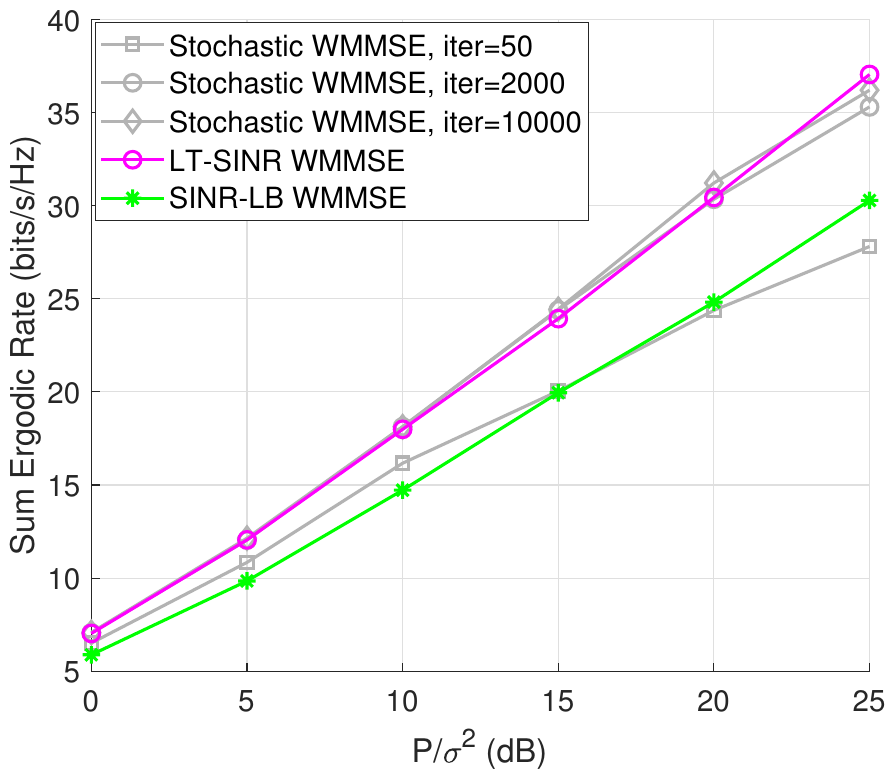}
      \caption{$\sigma_{\alpha}  = 0.5$}
    \end{subfigure}\hfill
    \begin{subfigure}[t]{0.32\linewidth}
      \centering
      \includegraphics[width=\textwidth]{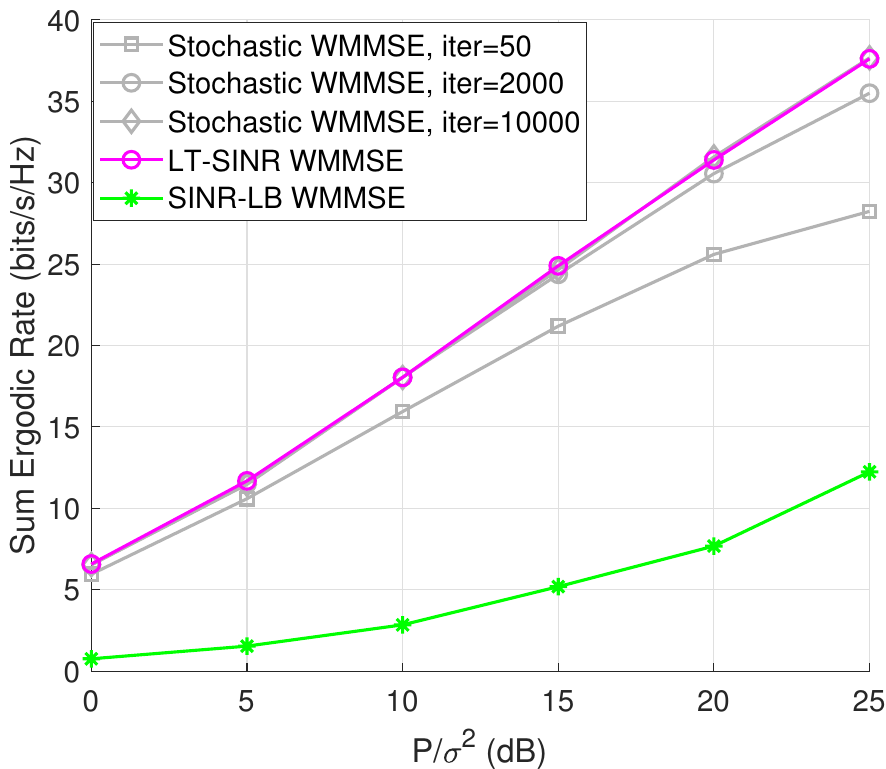}
      \caption{$\sigma_{\alpha}  = 0.1$}
    \end{subfigure}

    \caption{Sum ergodic rate performance, $N=16$, $K=16$.}
    \label{fig:ergodic_rate_N16K16}
\end{figure*}

\begin{figure*}[!t]
    \centering
    \begin{subfigure}[t]{0.32\linewidth}
      \centering
      \includegraphics[width=\textwidth]{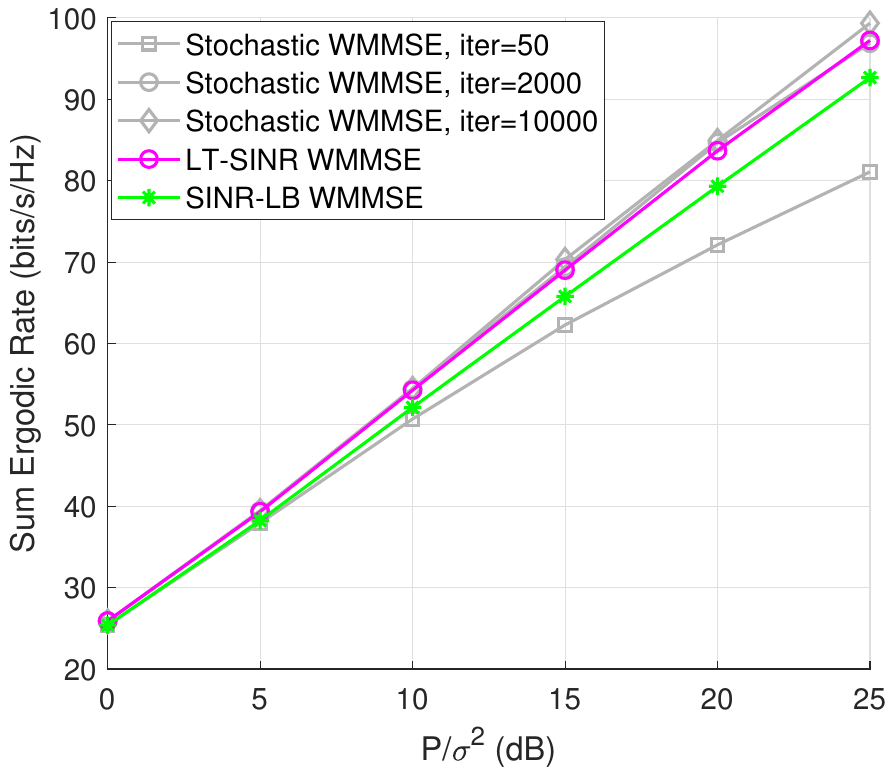}
      \caption{$\sigma_{\alpha}  = 1$}
    \end{subfigure}\hfill
    \begin{subfigure}[t]{0.32\linewidth}
      \centering
      \includegraphics[width=\textwidth]{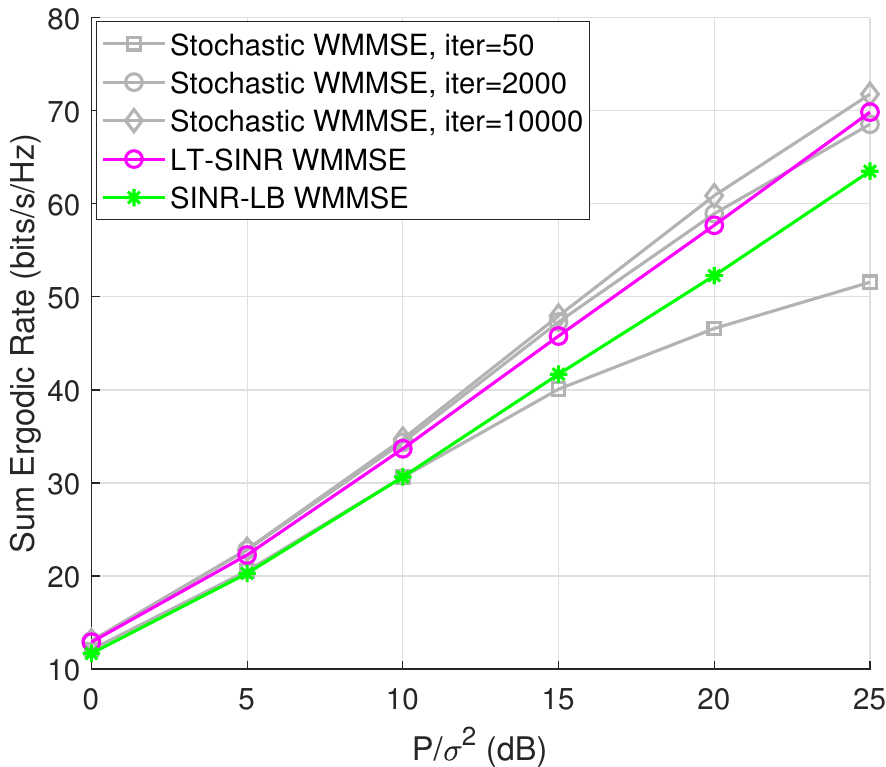}
      \caption{$\sigma_{\alpha}  = 0.5$}
    \end{subfigure}\hfill
    \begin{subfigure}[t]{0.32\linewidth}
      \centering
      \includegraphics[width=\textwidth]{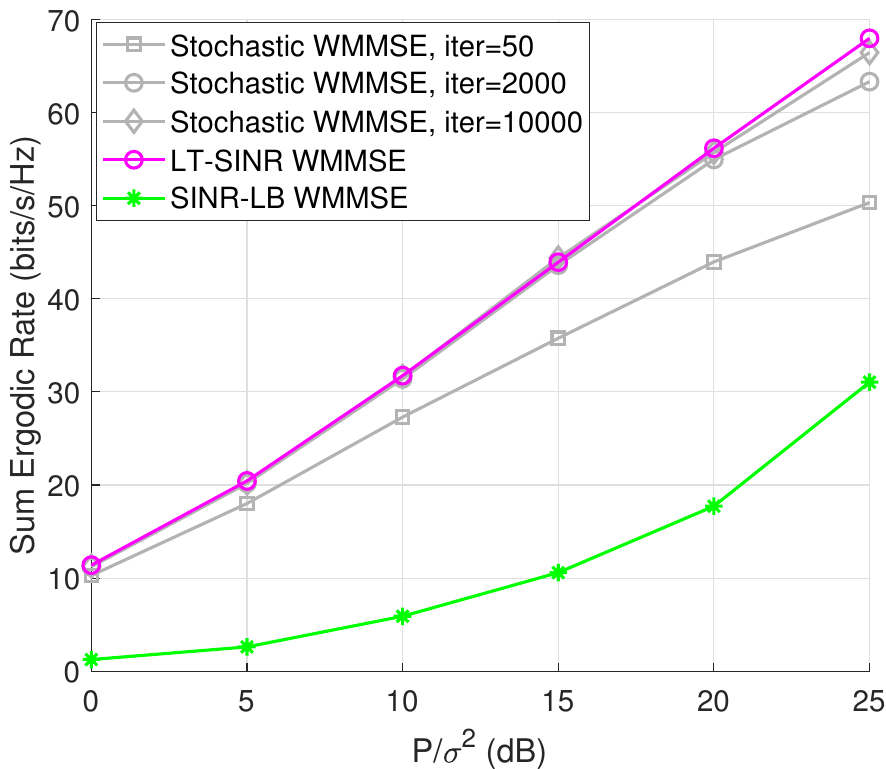}
      \caption{$\sigma_{\alpha}  = 0.1$}
    \end{subfigure}

    \caption{Sum ergodic rate performance, $N=32$, $K=32$.}
    \label{fig:ergodic_rate_N32K32}
\end{figure*}

Figs.~\ref{fig:ergodic_rate_N16K16}--\ref{fig:ergodic_rate_N32K32} show the ergodic-rate performance versus the SNR.
The results shown are averages over $1,000$ simulation trials.
The stopping rule of LT-SINR WMMSE and SINR-LB WMMSE is the same as that in part one, i.e., we terminate either when 
\begin{equation}
    \left\|
    \Pi_{\setW}
    \bigl(\bw^k-\nabla f(\bw^k)\bigr)-\bw^k
    \right\|_2
    \leq 10^{-3},
    \nonumber 
\end{equation}
or when the number of iterations is greater than $20,000$.
For stochastic WMMSE, we terminate when the number of iterations reaches  a pre-fixed threshold; we do this for better illustrating the performance w.r.t. iterations. 
We see that stochastic WMMSE requires large numbers of iterations (or samples) to achieve good ergodic-rate results.
LT-SINR WMMSE has satisfactory performance compared to stochastic WMMSE with large iterations.
SINR-LB WMMSE has reasonably good performance for the strong channel mean case ($\sigma_\alpha = 1$), but suffers from performance degradation otherwise. 

Table~\ref{tab:avg_K16_Nt16_s1} shows the ergodic rates, iteration counts and runtimes of the different algorithms. 
The results are once again averages over $1,000$ simulation trials.
Also, RWMMSE and XMMSE are included in the test.
We see that LT-SINR WMMSE and LT-SINR XMMSE offer the best performance-runtime tradeoffs for low-to-medium SNRs and high SNRs, resp.
They achieve competitive ergodic-rate performance, while having low runtimes compared to the others that have similar ergodic-rate performance.
LT-SINR RWMMSE also gives comparable ergodic-rate performance, but it converges slower in this set of ergodic-rate experiments.
The reason may be due to the higher rank structure of the $\bC_i$'s, and we leave the possibility of improving RWMMSE as future work.

\ifconfver
\begin{table*}[!t]
\centering
\caption{Average performance; $K=16$, $N=16$, $\sigma_\alpha=0.5$.}
\label{tab:avg_K16_Nt16_s1}
\renewcommand{\arraystretch}{1.1}
\resizebox{\linewidth}{!}{%
\begin{tabular}{M{32mm}|M{8mm}M{6.5mm}M{11.5mm}|M{8mm}M{6.5mm}M{11.5mm}|M{8mm}M{6.5mm}M{11.5mm}|M{8mm}M{6.5mm}M{11.5mm}|M{8mm}M{6.5mm}M{11.5mm}|M{8mm}M{6.5mm}M{11.5mm}}
\toprule
\multirow{2}{*}{\textbf{Algorithm}} & \multicolumn{3}{c|}{\textbf{SNR = 0 dB}} & \multicolumn{3}{c|}{\textbf{SNR = 5 dB}} & \multicolumn{3}{c|}{\textbf{SNR = 10 dB}} & \multicolumn{3}{c|}{\textbf{SNR = 15 dB}} & \multicolumn{3}{c|}{\textbf{SNR = 20 dB}} & \multicolumn{3}{c}{\textbf{SNR = 25 dB}} \\
\cmidrule(lr){2-4} \cmidrule(lr){5-7} \cmidrule(lr){8-10} \cmidrule(lr){11-13} \cmidrule(lr){14-16} \cmidrule(lr){17-19}
 & rate & iter & time  (s) & rate & iter & time (s) & rate & iter & time (s) & rate & iter & time (s) & rate & iter & time (s) & rate & iter & time (s) \\
\midrule
Stochastic WMMSE, iter=50 & 
6.50 & 50 &  0.0087 & 
10.84 & 50 & 0.0086 & 
16.17 & 50 &  {\bf 0.0086}  & 
20.05 & 50 &  {\bf 0.0087}  & 
24.38 & {\bf 50} & {\bf 0.0085 }
& 27.82 & {\bf 50} &  {\bf 0.0085}  \\
\midrule
Stochastic WMMSE, iter=2000 &  7.06 & 2000 & 0.2829 & 12.04 & 2000 & 0.2833 &  18.13 & 2000 & 0.2840 & 24.40 & 2000 & 0.2837 & 30.36 & 2000 & 0.2814 & 35.32 & 2000 & 0.2782 \\
\midrule
Stochastic WMMSE, iter=10000 &   
{\bf 7.08}  & 10000 & 2.0966 &  
{\bf 12.14}  & 10000 & 2.1010 &  
{\bf 18.13}  & 10000 & 2.1062 &  
{\bf 24.45}  & 10000 & 2.0998 & 
{\bf 31.23}  & 10000 & 2.0904 & 
36.22 & 10000 & 2.0714 \\
\midrule
  LT-SINR  WMMSE & 
7.02 & 19 & 0.0038 
& 12.05 & 30 & 0.0044 & 
17.99 & 74 & {\bf 0.0101} & 
23.94 & 187 & 0.0275 & 
30.46 & 705 & 0.1336 & 
37.06 & 1880 & 0.3608 \\
\midrule
  LT-SINR  XMMSE & 
7.02 & 17 & 0.0069 & 
12.03 & {\bf 20} & 0.0077 & 
17.97 & {\bf 30} & 0.0112 & 
23.99 & {\bf 35} & 0.0127 & 
30.47 &  52  & 0.0187 & 
36.76 &   73  & 0.0263 \\
\midrule
  LT-SINR   RWMMSE & 
7.03 & 76 & 0.0084 & 
12.05 & 142 & 0.0145 & 
18.06 & 399 & 0.0417 & 
24.34 & 1114 & 0.1191 & 
31.04 & 3660 & 0.4091 & 
{\bf 37.35}  & 11485 & 1.3205 \\
\midrule
  SINR-LB WMMSE & 
5.87 & {\bf 16} & {\bf 0.0033}  & 
9.84 & 22 & {\bf 0.0036}  & 
14.72 & 83 & 0.0133 & 
19.96 & 429 & 0.0760 & 
27.83 & 1371 & 0.2493 & 
30.29 & 4770 & 0.9354 \\
\bottomrule
\end{tabular}}
\end{table*}
\else
\begin{table*}[!t]
\centering
\caption{Average performance; $K=16$, $N=16$, $\sigma_\alpha=0.5$.}
\label{tab:avg_K16_Nt16_s1}
\renewcommand{\arraystretch}{1.1}
\resizebox{\linewidth}{!}{%
\begin{tabular}{M{36mm}|M{8mm}M{6.5mm}M{14mm}|M{8mm}M{6.5mm}M{14mm}|M{8mm}M{6.5mm}M{14mm}|M{8mm}M{6.5mm}M{14mm}|M{8mm}M{6.5mm}M{14mm}|M{8mm}M{6.5mm}M{14mm}}
\toprule
\multirow{2}{*}{\textbf{Algorithm}} & \multicolumn{3}{c|}{\textbf{SNR = 0 dB}} & \multicolumn{3}{c|}{\textbf{SNR = 5 dB}} & \multicolumn{3}{c|}{\textbf{SNR = 10 dB}} & \multicolumn{3}{c|}{\textbf{SNR = 15 dB}} & \multicolumn{3}{c|}{\textbf{SNR = 20 dB}} & \multicolumn{3}{c}{\textbf{SNR = 25 dB}} \\
\cmidrule(lr){2-4} \cmidrule(lr){5-7} \cmidrule(lr){8-10} \cmidrule(lr){11-13} \cmidrule(lr){14-16} \cmidrule(lr){17-19}
 & rate & iter & time  (s) & rate & iter & time (s) & rate & iter & time (s) & rate & iter & time (s) & rate & iter & time (s) & rate & iter & time (s) \\
\midrule
Stochastic WMMSE, iter=50 & 
6.50 & 50 &  0.0087 & 
10.84 & 50 & 0.0086 & 
16.17 & 50 &  {\bf 0.0086}  & 
20.05 & 50 &  {\bf 0.0087}  & 
24.38 & {\bf 50} & {\bf 0.0085 }
& 27.82 & {\bf 50} &  {\bf 0.0085}  \\
\midrule
Stochastic WMMSE, iter=2000 &  7.06 & 2000 & 0.2829 & 12.04 & 2000 & 0.2833 &  18.13 & 2000 & 0.2840 & 24.40 & 2000 & 0.2837 & 30.36 & 2000 & 0.2814 & 35.32 & 2000 & 0.2782 \\
\midrule
Stochastic WMMSE, iter=10000 &   
{\bf 7.08}  & 10000 & 2.0966 &  
{\bf 12.14}  & 10000 & 2.1010 &  
{\bf 18.13}  & 10000 & 2.1062 &  
{\bf 24.45}  & 10000 & 2.0998 & 
{\bf 31.23}  & 10000 & 2.0904 & 
36.22 & 10000 & 2.0714 \\
\midrule
  LT-SINR  WMMSE & 
7.02 & 19 & 0.0038 
& 12.05 & 30 & 0.0044 & 
17.99 & 74 & {\bf 0.0101} & 
23.94 & 187 & 0.0275 & 
30.46 & 705 & 0.1336 & 
37.06 & 1880 & 0.3608 \\
\midrule
  LT-SINR  XMMSE & 
7.02 & 17 & 0.0069 & 
12.03 & {\bf 20} & 0.0077 & 
17.97 & {\bf 30} & 0.0112 & 
23.99 & {\bf 35} & 0.0127 & 
30.47 &  52  & 0.0187 & 
36.76 &   73  & 0.0263 \\
\midrule
  LT-SINR   RWMMSE & 
7.03 & 76 & 0.0084 & 
12.05 & 142 & 0.0145 & 
18.06 & 399 & 0.0417 & 
24.34 & 1114 & 0.1191 & 
31.04 & 3660 & 0.4091 & 
{\bf 37.35}  & 11485 & 1.3205 \\
\midrule
  SINR-LB WMMSE & 
5.87 & {\bf 16} & {\bf 0.0033}  & 
9.84 & 22 & {\bf 0.0036}  & 
14.72 & 83 & 0.0133 & 
19.96 & 429 & 0.0760 & 
27.83 & 1371 & 0.2493 & 
30.29 & 4770 & 0.9354 \\
\bottomrule
\end{tabular}}
\end{table*}
\fi

\section{Extrapolation}
\label{sect:extrapolate}

\subsection{Background}

In first-order optimization, Nesterov's fast gradient method~\cite{nesterov1983method} or FISTA~\cite{Beck2009} is known to provide enhanced convergence performance. 
Consider an optimization problem in the form of \eqref{eq:sum_mlops_prob}, that is,
\[
 \min_{\bx \in \setX} \, f(\bx) = \phi(\bx) + \rho(\bx), 
\]
where $\phi$ is convex differentiable and has Lipschitz continuous gradient;
$\rho$ is convex;
$\setX$ is non-empty convex.
The fast proximal gradient (PG) method is given by
\begin{align}
    \label{eq:extrapolate_1}
    \bx^{k+1} & \in \argmin_{\bx \in \setX} \, g(\bx|\bz^k), \\
    \label{eq:extrapolate_2}
 \bz^k     & = \bx^k + a_k(\bx^k - \bx^{k-1}),
\end{align}
where $\{ a_k \}_{k \geq 0}$ is an extrapolation sequence; $g$ is a PG surrogate of $f$ (see 
\eqref{eq:pg_maj}).
Given an appropriate $\{ a_k \}$, and under some mild assumptions, 
it is shown that the fast PG method converges to an optimal solution at a rate faster than the PG; we refer to theoretically guaranteed rates.
In practice, it was also found that the fast PG method has accelerated convergence compared to the PG.
As discussed in the Introduction, there has been interest in using extrapolation in the non-convex case, specifically, the case of non-convex $\phi$.
While convergence analysis is far more intricate in the non-convex case,
it has been empirically demonstrated that extrapolated gradient-based methods can boost convergence performance~\cite{Yin2013,xu2017globally,shao2019framework,wu2020hybrid,liu2026scalable,tranter2017fast}.
Also, sufficient conditions for convergence to a stationary point have been shown \cite{Yin2013,xu2017globally,shao2019framework,wu2020hybrid,ghadimi2016accelerated}.

\subsection{Main Results}

We consider an extrapolated WMMSE (EX-WMMSE)-based scheme for the sum-MLOPS problem~\eqref{eq:sum_mlops_prob},
given by \eqref{eq:extrapolate_1}--\eqref{eq:extrapolate_2} and with 
$g$ being the WMMSE-based majorant in \eqref{eq:mlops_mm}--\eqref{eq:mlops_C_bound}.
As noted in Section~\ref{sect:pt1_summary}, the WMMSE-based scheme can be viewed as a quadratically generalized PG scheme;
specifically, the WMMSE-based majorant \eqref{eq:mlops_mm}--\eqref{eq:mlops_maj} appears as a quadratic generalization of the PG surrogate in \eqref{eq:pg_maj}.
Drawing insight from this observation, we apply extrapolation to the WMMSE-based scheme in the same spirit as the extrapolated PG. 
Numerical results in the next subsection will show that the EX-WMMSE-based methods yield better convergence performance than their no-extrapolation counterparts.
We also analyze the convergence of the EX-WMMSE-based scheme.
\begin{Theorem} \label{thm:extra_mm}
    {\bf (Convergence of the EX-WMMSE-based scheme)}
    Consider the EX-WMMSE-based scheme \eqref{eq:extrapolate_1}--\eqref{eq:extrapolate_2} for problem \eqref{eq:sum_mlops_prob}, 
    where 
    $g(\by|\bx) = \psi(\by|\bx) +  \rho(\by) $   and $\psi$
    belongs to the WMMSE-based majorant family (see \eqref{eq:mlops_maj}--\eqref{eq:mlops_C_bound}).
    Assume that $\rho$ is convex.
    Let $\bS_k = \bS(\bz^k)$. Let $\underaccent{\bar}{\beta}_k, \bar{\beta}_k \geq 0$ be such that 
    \[
        \underaccent{\bar}{\beta}_k \bC \preceq \bS_k \preceq \bar{\beta}_k \bC.
    \]
    If $a_k^2 \leq \underaccent{\bar}{\beta}_{k-1}/(1+ \bar{\beta}_k)$ for $k=1,\ldots,T$,           
     then
    \[
    \min_{k=1,\ldots,T} s(\bx^{k}) \leq 
        \sqrt{\frac{8 \| \bC \|_2 (f(\bx^0) - f(\bx^\star))}{T}},
    \]
\end{Theorem}
The proof of Theorem~\ref{thm:extra_mm} is shown in Appendix~\ref{sect:proof:thm:extra_mm}.

We briefly discuss the idea underlying Theorem~\ref{thm:extra_mm}. The proof is built on the analysis framework in part one. 
We incorporate some proof idea in extrapolated PG \cite{xu2017globally,wu2020hybrid} into the framework, and we leverage the quadratically generalized Lipschitz continuity properties of the MLOPS function in part one.
The latter is important.
If we adopt the extrapolated PG proof idea without the MLOPS function properties, then, in our experience, we will need to assume that $\bC$ is positive definite. 
Also, the result will be hampered by the poor conditioning of $\bC$.
The result in Theorem~\ref{thm:extra_mm} does not require the assumption of positive definite $\bC$ and depends on $\bC$ only through $\| \bC \|_2$, and the MLOPS function properties play a subtle but essential role in proving the result.

\subsection{Numerical Results}

\begin{figure}[H]
    \centering
    \begin{subfigure}[t]{0.32\linewidth}
      \centering
      \includegraphics[width=\textwidth]{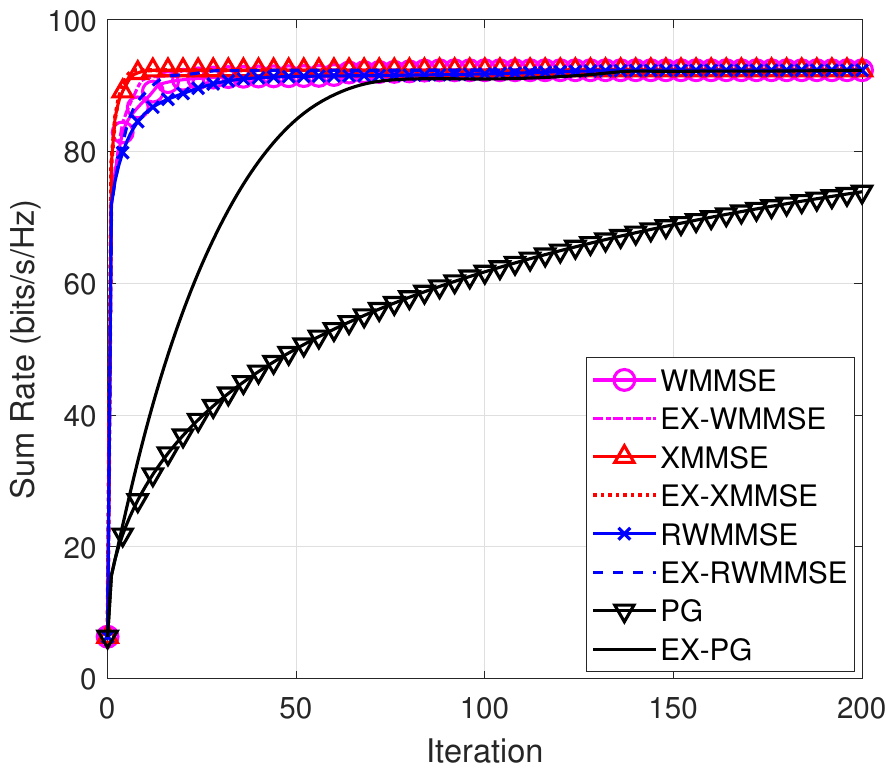}
      \caption{SNR = 10 dB}
    \end{subfigure}\hfill
    \begin{subfigure}[t]{0.32\linewidth}
      \centering
      \includegraphics[width=\textwidth]{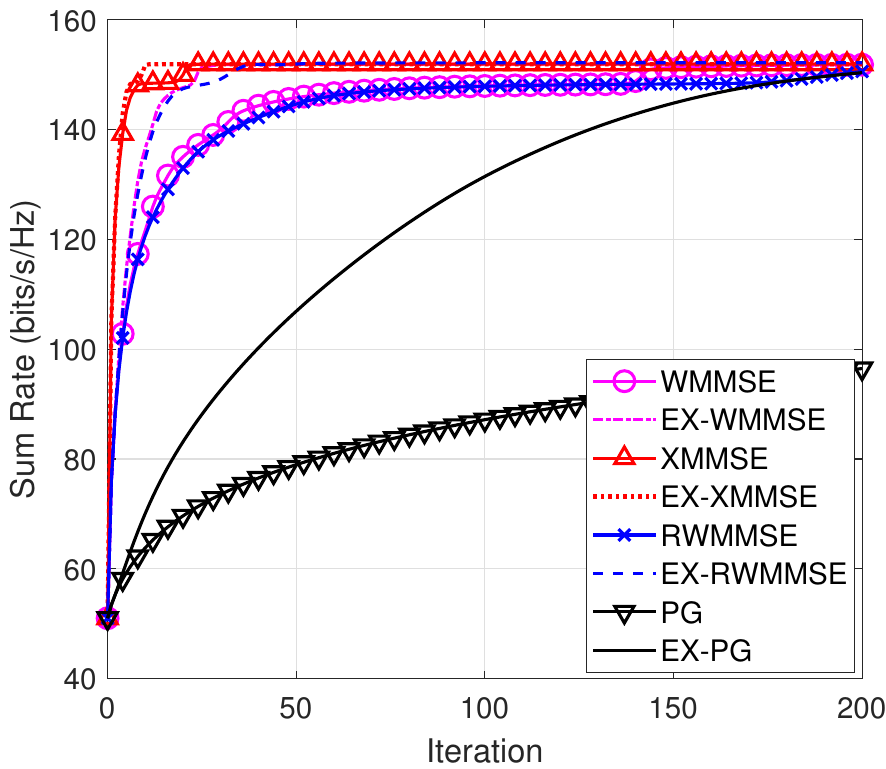}
      \caption{SNR = 20 dB} 
    \end{subfigure}\hfill
    \begin{subfigure}[t]{0.32\linewidth}
      \centering
      \includegraphics[width=\textwidth]{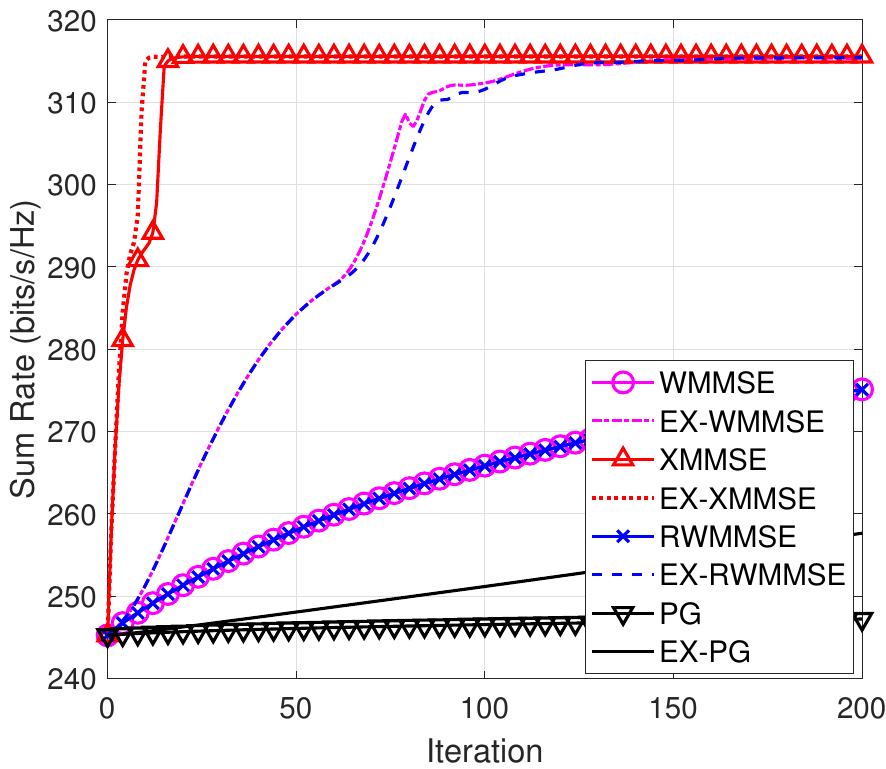}
      \caption{SNR = 40 dB} 
    \end{subfigure}

    \caption{Sum-rate convergence of the algorithms and their extrapolated variants, $K= N=32$.}\label{fig:conv32_TP_A}
\end{figure}

\begin{figure}[H]
    \centering
    \begin{subfigure}[t]{0.32\linewidth}
      \centering
      \includegraphics[width=\textwidth]{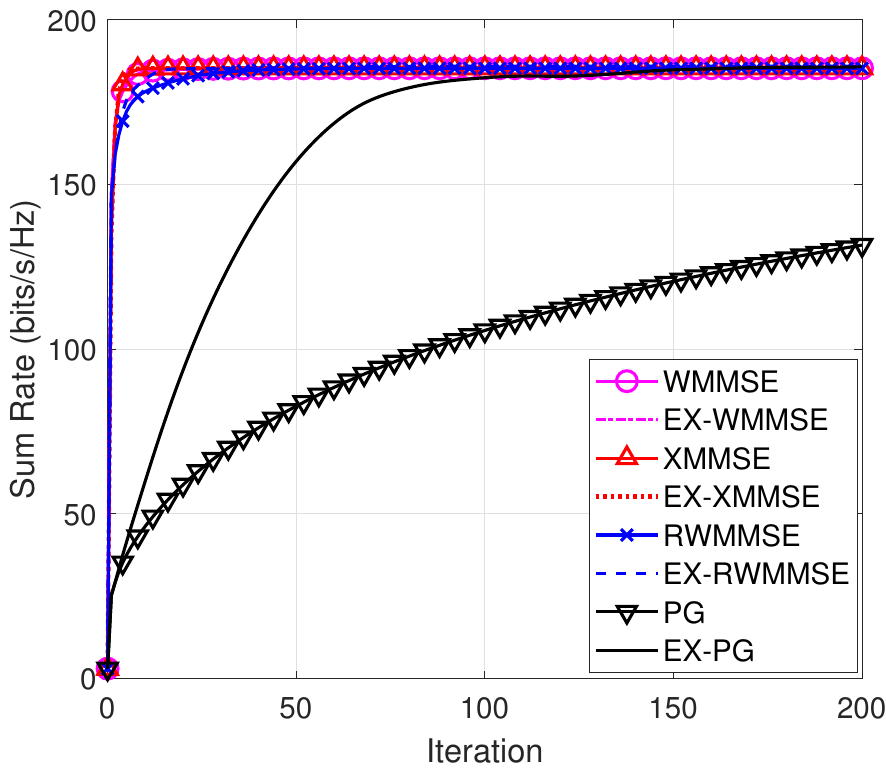}
      \caption{SNR = 10 dB}
    \end{subfigure}\hfill
    \begin{subfigure}[t]{0.32\linewidth}
      \centering
      \includegraphics[width=\textwidth]{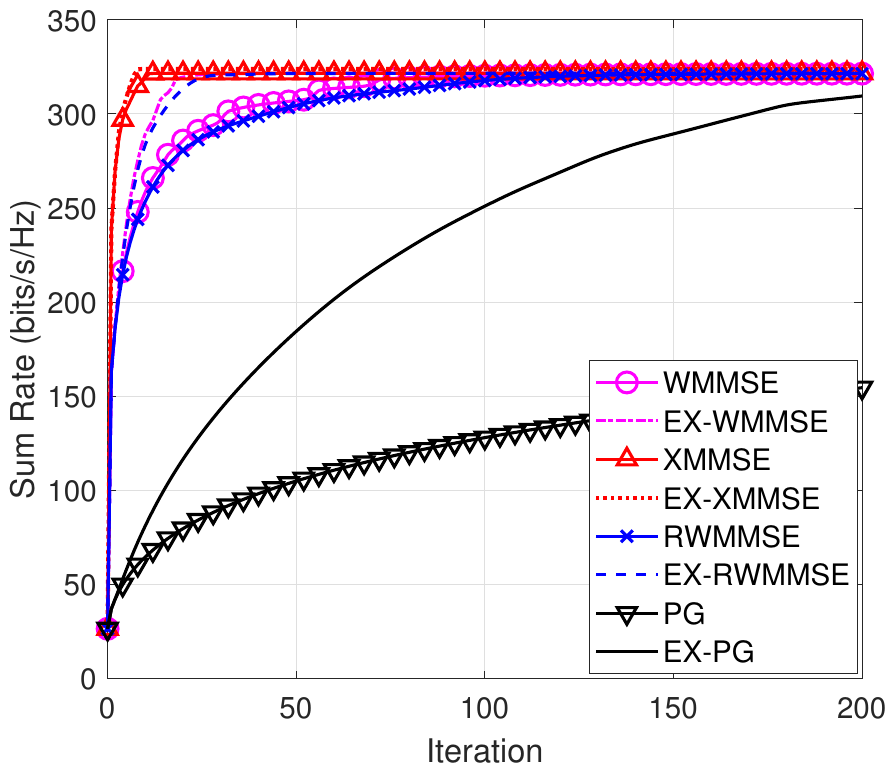}
      \caption{SNR = 20 dB} 
    \end{subfigure}\hfill
    \begin{subfigure}[t]{0.32\linewidth}
      \centering
      \includegraphics[width=\textwidth]{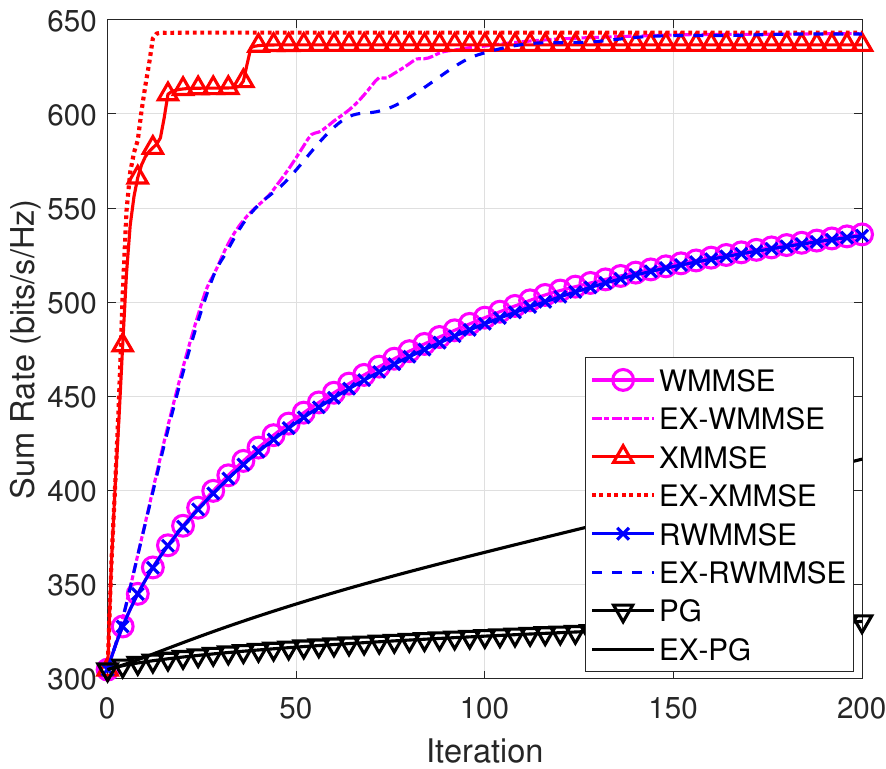}
      \caption{SNR = 40 dB} 
    \end{subfigure}

    \caption{Sum-rate convergence of the algorithms and their extrapolated variants, $K= N=64$.}\label{fig:conv64_TP_A}
\end{figure}

The simulation settings are identical to those in part one.
The extrapolation sequence employed is the FISTA sequence~\cite{beck2017first}.
Figs.~\ref{fig:conv32_TP_A}--\ref{fig:conv64_TP_A} illustrate one-realization convergence results of the various algorithms.
In the legend, ``EX-WMMSE'' stands for the extrapolated WMMSE method, and the same applies to the other methods.
We see that applying extrapolation leads to faster convergence: 
for WMMSE and RWMMSE,
the gap before and after extrapolation is significant for high SNRs;
for PG,
the gap is large for all SNRs;
for XMMSE, 
the gap is small due possibly to the already fast convergence of XMMSE.
Tables~\ref{table:all_algorithms_K32-A}--\ref{table:all_algorithms_K64-A} show the average performance.
The iteration performance behaviors are similar to those observed in Figs.~\ref{fig:conv32_TP_A}--\ref{fig:conv64_TP_A}.
The sum-rate performance of all the algorithms are similar, with EX-PG being slightly better for SNR= $30$dB and SNR=$40$dB.
For
runtime performance, EX-RWMMSE outperforms all the other methods for all the SNRs and problem sizes we tested;
the low per-iteration computational cost of RWMMSE and the accelerated convergence by extrapolation contribute to its fast runtime.

\begin{table}[H]
\centering
\caption{Average performance of the algorithms; $N=K=32$.}
\label{table:all_algorithms_K32-A}
\resizebox{\linewidth}{!}{%
\scriptsize
\setlength{\tabcolsep}{2.5pt}

\begin{tabular}{
M{20mm}|
*{3}{M{10mm}M{8mm}M{12mm}|}
M{10mm}M{8mm}M{12mm}
}
\toprule
\multirow{2}{*}{\textbf{Algorithm}}
& \multicolumn{3}{c|}{\textbf{SNR = 10 dB}}
& \multicolumn{3}{c|}{\textbf{SNR = 20 dB}}
& \multicolumn{3}{c|}{\textbf{SNR = 30 dB}}
& \multicolumn{3}{c}{\textbf{SNR = 40 dB}} \\
\cmidrule(lr){2-4}
\cmidrule(lr){5-7}
\cmidrule(lr){8-10}
\cmidrule(lr){11-13}
& SR & iter & time (s)
& SR & iter & time (s)
& SR & iter & time (s)
& SR & iter & time (s) \\
\midrule

WMMSE
& 58.83 & 180   & 0.047
& 104.91 & 893  & 0.279
& 157.39 & 4762 & 1.342
& 212.74 & 19091 & 5.502 \\

EX-WMMSE
& 58.84 & 80   & 0.020
& 105.04 & 294  & 0.075
& 158.16 & 993  & 0.285
& 214.41 & 3558 & 0.961 \\

XMMSE
& 58.92 & 29 & 0.144
& 105.04 & 27 & 0.133
& 157.52 & 34 & 0.167
& 212.74 & 42 & 0.208 \\

EX-XMMSE
& 58.92 & {\bf 20} & 0.098
& 105.12 & \bf 22 & 0.105
& 158.12 & \bf 30 & 0.147
& 213.44 & \bf 39 & 0.192 \\

RWMMSE
& 58.85 & 223  & 0.011
& 104.91 & 933 & 0.043
& 157.45 & 4849 & 0.232
& 212.74 & 19112 & 1.162 \\

EX-RWMMSE
& 58.87 & 105  & \textbf{0.006}
& 105.19 & 309 & \textbf{0.016}
& 158.15 & 1018 & \textbf{0.050}
& 214.33 & 3530 & \textbf{0.174} \\

PG
& 58.94 & 3952 & 0.119
& {\bf 105.86} & 16490 & 0.495
&  156.87 & 20000 & 0.621
& 187.92& 20000 & 0.621 \\

EX-PG
& {\bf 58.99} & 677 & 0.022
& 105.82 & 2467 & 0.082 
& {\bf 162.17} & 7755 & 0.256
& {\bf 221.61} & 18083 & 0.596\\

\bottomrule
\end{tabular}
}
\end{table}

\begin{table}[H]
\centering
\caption{Average performance of the algorithms; $N=K=64$.}
\label{table:all_algorithms_K64-A}
\resizebox{\linewidth}{!}{%
\scriptsize
\setlength{\tabcolsep}{2.5pt}

\begin{tabular}{
M{20mm}|
*{3}{M{10mm}M{8mm}M{12mm}|}
M{10mm}M{8mm}M{12mm}
}
\toprule
\multirow{2}{*}{\textbf{Algorithm}}
& \multicolumn{3}{c|}{\textbf{SNR = 10 dB}}
& \multicolumn{3}{c|}{\textbf{SNR = 20 dB}}
& \multicolumn{3}{c|}{\textbf{SNR = 30 dB}}
& \multicolumn{3}{c}{\textbf{SNR = 40 dB}} \\
\cmidrule(lr){2-4}
\cmidrule(lr){5-7}
\cmidrule(lr){8-10}
\cmidrule(lr){11-13}
& SR & iter & time (s)
& SR & iter & time (s)
& SR & iter & time (s)
& SR & iter & time (s) \\
\midrule

WMMSE
& 116.11 & 193 & 0.293
& 206.59 & 938 & 1.702
& 310.10 & 4896 & 7.724
& 418.70 & 19464 & 30.964 \\

EX-WMMSE
& 116.13 & 82 & 0.122
& 206.84 & 317 & 0.471
& 312.41 & 1090 & 1.848
& 426.28 & 3863 & 6.045 \\

XMMSE
& 116.19 & 31 & 2.021
& 207.01 & 31 & 2.036
& 310.78 & 40 & 2.617
& 418.71 & 45 & 2.912 \\

EX-XMMSE
& 116.17 & \bf 22 & 1.381
& 207.34 & \bf 22 & 1.429
& 312.50 & \bf 31 & 1.999
& 421.90 & \bf 41 & 2.630 \\

RWMMSE
& 116.15 & 243 & 0.064
& 206.64 & 978 & 0.249
& 310.42 & 4960 & 1.240
& 418.78 & 19467 & 5.199 \\

EX-RWMMSE
& 116.15 & 108 & \textbf{0.030}
& 207.04 & 325 & \textbf{0.086}
& 312.24 & 1086 & \textbf{0.283}
& 421.87 & 3711 & \textbf{0.958} \\

PG
& 116.17 & 4980 & 0.774
& 207.67  & 19388 & 2.877
& 309.41 & 20000 & 3.198
& 359.96 & 20000 & 3.198 \\

EX-PG
& {\bf 116.31} & 778 & 0.121
& {\bf 207.71} & 2871 & 0.445
& {\bf 318.19} & 9188 & 1.421
& {\bf 441.71} & 19162 & 2.963 \\

\bottomrule
\end{tabular}
}
\end{table}

\section{Utility Maximization}
\label{sect:utility_maximization}

\subsection{Background}

In multiuser MIMO,
utility maximization refers  to a class of problems where we maximize a certain utility function
of the users' rates ${\sf R}_1,\ldots,{\sf R}_K$.
Examples include the sum utility $\sum_{i=1}^K {\sf R}_i$, the proportionally fair utility $\sum_{i=1}^K \log({\sf R}_i)$, the harmonic mean utility $1/(\sum_{i=1}^K 1/{\sf R}_i)$, and the min-fair utility $\min_{i=1,\ldots,K} {\sf R}_i$.
Consider the following modified formulation of the sum-rate problem
\eqref{eq:sum_rate_prob}:
    \begin{equation} \label{eq:util_prob}
        \min_{\bw \in \setW} 
        \,    
        \underbrace{\Bigg[  \sum_{i=1}^K \nu(-{\sf R}_i(\bw)) \Bigg]}_{= \phi_\nu(\bw)} + \rho(\bw),
    \end{equation}
where $\nu: \setV \rightarrow \Rbb$ is a utility-related function with domain $\setV$.
Problem~\eqref{eq:util_prob} covers the previous sum-rate problem, the proportionally fair (PF) problem where 
\begin{equation}
    \label{eq:util_pf}
    \nu(x) = - \log(-x), 
\end{equation}
and the harmonic mean (HM) problem where 
\begin{equation}
    \label{eq:util_hm}
    \nu(x) = - 1/x.
\end{equation}
The WMMSE method for the utility problem \eqref{eq:util_prob} is described as follows.
Let 
\begin{equation}
    \label{eq:util_c}
    c(x) = \nu(\log(x)).
\end{equation}
Assume that $c$ is differentiable, non-decreasing, and strictly concave on ${\rm dom}(c)$.
Following the WMMSE derivations in part one, Section III.B, Eq.~(5),
we have a majorization bound
\begin{align}
    \phi_\nu(\bw) 
    &
    = \sum_{i=1}^K c( {\sf MMSE}_i(\bw) ) 
    \leq \sum_{i=1}^K c( {\sf MSE}_i(\bw,\bar{u}_i) )
    \nonumber \\
    & \leq \sum_{i=1}^K [ c(\overline{\sf MMSE}_i) + c'(\overline{\sf MMSE}_i) 
    ( {\sf MSE}_i(\bw,\bar{u}_i) - \overline{\sf MMSE}_i ) ]
    \nonumber 
    \\
     & := 
    \hat{\psi}_{\nu}^{\rm wmmse}(\bw|\bar{\bw}),
    \label{eq:util_wmmse_mm_step}
\end{align}
where the second inequality is due to the concave assumption with $c$
(an inverse function argument is used to describe that in the WMMSE work \cite{shi2011iteratively}).
The WMMSE method for the utility problem \eqref{eq:util_prob} is given by the one that replaces $\psi_{\rm wmmse}$ with the above $\hat{\psi}_{\nu}^{\rm wmmse}$.
Successful numerical results were reported for the PF case~\cite{hong2013joint,razaviyayn2013joint}.


Let us take a closer look at the concavity of $c$.
Fig.~\ref{fig:c_um} plots $c$ for the PF and HM cases.
It
indicates
that $c$ is not concave.
The
following can be shown (the proof is omitted for brevity).
\begin{Lemma}
    Consider the function $c$ in \eqref{eq:util_c}.
    \begin{enumerate}[(a)]
        \item For the PF case in \eqref{eq:util_pf}, $c$ is strictly concave on $(0,e^{-1})$ and is strictly convex on $(e^{-1},1)$.
        \item For the HM case in \eqref{eq:util_hm}, $c$ is strictly concave on $(0,e^{-2})$ and is strictly convex on $(e^{-2},1)$.
    \end{enumerate}
\end{Lemma}
Our observation with the numerical results (to be presented) are as follows.
For the PF case, the objective values of the WMMSE iterates are {\em non-monotonic} in general. 
However, we also found that WMMSE converges in all the tested instances.
We leave this as an open question, a mystery to be solved in future study.
For the HM case, we found that WMMSE can diverge and generally gives unsatisfactory performance.


\ifconfver
\begin{figure}[htb!]
    \centering
    \begin{subfigure}[t]{\linewidth}
      \centering
      \includegraphics[width=\textwidth]{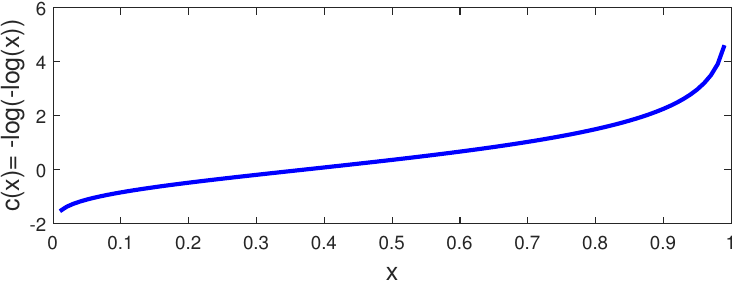}
      \caption{The proportionally fair utility case.}
    \end{subfigure}
        \medskip

    \centering
    \begin{subfigure}[t]{\linewidth}
      \centering
      \includegraphics[width=\textwidth]{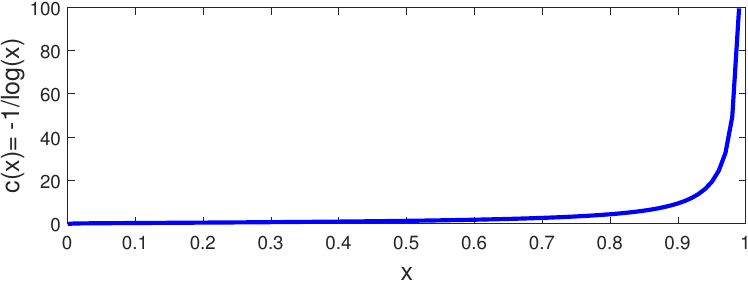}
      \caption{The harmonic mean utility case.}
    \end{subfigure}
    
    \caption{Illustration of $c(x) = \nu(\log(x))$.}\label{fig:c_um}
\end{figure}
\else
\begin{figure}[htb!]
    \centering
    \begin{subfigure}[t]{0.5\linewidth}
      \centering
      \includegraphics[width=\textwidth]{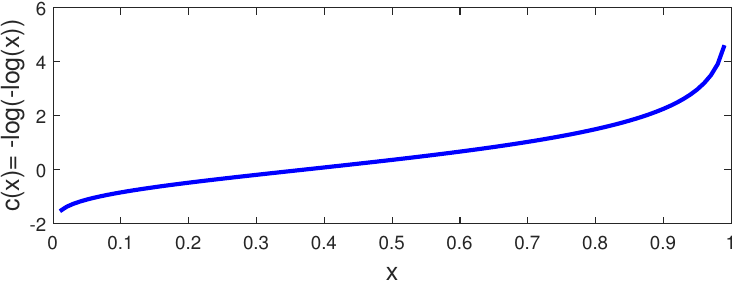}
      \caption{The proportionally fair utility case.}
    \end{subfigure}
        \medskip

    \centering
    \begin{subfigure}[t]{0.5\linewidth}
      \centering
      \includegraphics[width=\textwidth]{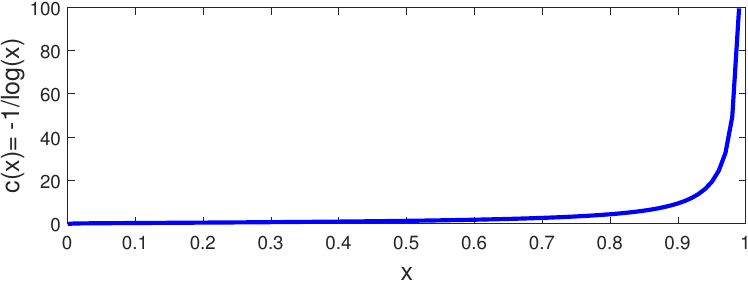}
      \caption{The harmonic mean utility case.}
    \end{subfigure}
    
    \caption{Illustration of $c(x) = \nu(\log(x))$.}\label{fig:c_um}
\end{figure}
\fi

\subsection{Main Results}

The aforementioned loophole can be fixed by adding a line-search-based (LSB) update step. 
The fix is illustrated in a pseudocode form in Algorithm~\ref{Alg:lsb_wmmse}.
In particular, line 3--6 is the original WMMSE, and line 7--13 is the added update step.

\begin{algorithm}[htp]
	\caption{LSB-WMMSE for the rate-utility problem \eqref{eq:util_prob}}

	\begin{algorithmic}[1]
		 \STATE {\bf given} a starting point $\bw$ and constants $\tau, \kappa \in (0,1)$
         \smallskip

		\REPEAT
        \smallskip

		\STATE  $ u_i  \leftarrow \frac{1}{\sum_{j=1}^{K}  |\bh_i^{\her}\bw_j|^2 + \sigma_v^2 } \bh_i^{\her} \bw_i, \quad i=1,\ldots, K$


\smallskip


\STATE  $\overline{\sf MMSE}_i \leftarrow 1- u_i^{*}\bh_i^{\her} \bw_i, \quad i=1,\ldots, K$
\smallskip

\STATE 
$\vartheta_i   \leftarrow  \nu'(\log(\overline{\sf MMSE}_i))/\overline{\sf MMSE}_i, \quad i=1,\ldots, K$

\smallskip

\STATE $\hat{\bw} \leftarrow \argmin_{\bw \in \setW} \sum_{i=1}^K \vartheta_i {\sf MSE}_i(\bw,{u}_i) + \rho(\bw)$
\smallskip

\STATE $\bd  \leftarrow \hat{\bw} - \bw$
\smallskip

\STATE $\Delta  \leftarrow \langle \nabla \phi_\nu(\bw), \bd \rangle + \rho(\hat{\bw}) - \rho(\bw)$
\smallskip

\STATE $\theta \leftarrow 1$
\smallskip

\WHILE{$f(\bw + \theta \bd) > f(\bw) + \tau \theta \Delta$ }
\smallskip
    \STATE  $\theta \leftarrow \kappa \theta$
    \smallskip 
\ENDWHILE
\smallskip

\STATE $\bw \leftarrow \bw + \theta \bd$
\smallskip

		\UNTIL {a stopping rule is met}
        \smallskip

        \STATE {\bf output} $\bw$

	\end{algorithmic}\label{Alg:lsb_wmmse}

\end{algorithm}

To describe the idea of this LSB-WMMSE method,
consider the utility extension of the sum-MLOPS problem   \eqref{eq:sum_mlops_prob}:  
\begin{equation} \label{eq:util_mlops_prob}
        \min_{\bx \in \setX} \, f(\bx) = \underbrace{\Bigg[ \sum_{i=1}^K \nu(\varphi_i(\bx)) \Bigg]}_{=\phi_\nu(\bx)} + \rho(\bx),
\end{equation}
where $\nu: \setV \rightarrow \Rbb$ is non-decreasing differentiable;
$\rho: \Cbb^n \rightarrow \Rbb$ is convex.
The function $\nu$ is convex in the PF case \eqref{eq:util_pf} and in the HM case \eqref{eq:util_hm}.
Consider the approximation
\ifconfver
\begin{align}
    & \phi_\nu(\by) 
     \approx
    \sum_{i=1}^K [ \nu(\varphi_i(\bx)) + \nu'(\varphi_i(\bx)) ( \varphi_i(\by) - \varphi_i(\bx))   ]
    \nonumber
    \\
    & ~ \leq \phi_\nu(\bx) 
    \nonumber
    \\
    & 
    + \sum_{i=1}^K \nu'(\varphi_i(\bx)) [ \langle \nabla \varphi_i(\bx), \by - \bx \rangle 
    + \| \bS_i^{1/2}(\bx) (\by - \bx) \|_2^2  ]
    \nonumber 
    \\
    & ~ = \phi_\nu(\bx)  + \langle \nabla \phi_{\nu}(\bx), \by - \bx \rangle + \| \bS^{1/2}_\nu (\bx) (\by - \bx) \|_2^2
    \label{eq:psi_nu}
    \\
    & ~ := \hat{\psi}_\nu(\by|\bx),
    \nonumber 
\end{align}
\else
\begin{align}
     \phi_\nu(\by) 
    & \approx
    \sum_{i=1}^K [ \nu(\varphi_i(\bx)) + \nu'(\varphi_i(\bx)) ( \varphi_i(\by) - \varphi_i(\bx))   ]
    \nonumber \\
    &  \leq \phi_\nu(\bx)  
    + \sum_{i=1}^K \nu'(\varphi_i(\bx)) [ \langle \nabla \varphi_i(\bx), \by - \bx \rangle 
    + \| \bS_i^{1/2}(\bx) (\by - \bx) \|_2^2  ]
    \nonumber 
    \\
    & = \phi_\nu(\bx)  + \langle \nabla \phi_{\nu}(\bx), \by - \bx \rangle + \| \bS^{1/2}_\nu (\bx) (\by - \bx) \|_2^2
    \label{eq:psi_nu}
    \\
    &  := \hat{\psi}_\nu(\by|\bx),
    \nonumber 
\end{align}
\fi
where $\bS_i(\bx) \in \Hbb^n$ is any matrix such that 
\begin{equation}
    \label{eq:nu_ext_Si}
    \alpha_i(\bx) \bA_i + \beta_i(\bx) \bB_i: = \bT_i(\bx) \preceq \bS_i(\bx); 
\end{equation}
the matrix $\bS_\nu (\bx) \in \Hbb^n$ is defined as 
\begin{equation}
    \label{eq:nu_ext_S}
    \bS_\nu (\bx) = \sum_{i=1}^K \nu'(\varphi_i(\bx)) \bS_i(\bx).
\end{equation}
Here, 
the
inequality in \eqref{eq:psi_nu} is due to $\nu'(x) \geq 0$ and the MLOPS majorization result (see Proposition 2 in part one).
In particular, XMMSE, WMMSE and RWMMSE choose
\begin{align}
    \bS_\nu(\bx) & = \sum_{i=1}^K \nu'(\varphi_i(\bx)) \bT_i(\bx)
  := \bT_\nu(\bx),
    \\
    \bS_\nu(\bx) & = \sum_{i=1}^K \nu'(\varphi_i(\bx)) \beta_i(\bx) \bC_i, 
    \label{eq:S_nu_WMMSE} \\
    \bS_\nu(\bx) & = \left[ \max_{1 \leq i \leq K} \nu'(\varphi_i(\bx)) \beta_i(\bx) \right] \bC,
\end{align}
resp.
It can be verified that for the rate-utility special case in \eqref{eq:util_prob}, the function $\hat{\psi}_\nu$ in \eqref{eq:psi_nu} under \eqref{eq:S_nu_WMMSE} is the same as the WMMSE approximate function \eqref{eq:util_wmmse_mm_step}.
The class of functions $\hat{\psi}_\nu$ taking the form \eqref{eq:psi_nu}  and satisfying
\begin{equation}
    \label{eq:util_wmmse_family}
    \bT_\nu(\bx) \preceq \bS_\nu(\bx) \preceq \left( \max_{1 \leq i \leq K} \nu'(\varphi_i(\bx)) \right) \bC
\end{equation}
will be called the {\em $\nu$-WMMSE-based surrogate family}.

We name $\hat{\psi}_\nu$ a surrogate because it may not be a majorant 
when $\nu$ is non-concave.
Consider the following LSB scheme:
\begin{subequations}
    \label{eq:lsb_wmmse}
    \begin{align}
    \by^k & \in \argmin_{\by \in \setX} \, \hat{\psi}_\nu(\by|\bx^k) + \rho(\by), \\
    \bx^{k+1} & = \bx^k + \theta_k \underbrace{(\by^k - \bx^k)}_{=\bd^k},
    \end{align}
\end{subequations}
where $\theta_k \in [0,1]$ is a step size obtained by the Armijo rule.
Specifically, given $\kappa,\tau \in (0,1)$, $\theta_k$ is the largest point in $\{ 1, \kappa, \kappa^2, \ldots \}$ such that 
\begin{equation}
    \label{eq:lsb_wmmse_2}
    f(\bx^k + \theta_k \bd^k ) \leq f(\bx^k) + \tau \theta_k \Delta_k, 
\end{equation}
where 
\begin{equation}
    \Delta_k = \langle \nabla \phi_\nu(\bx^k), \bd^k \rangle + \rho(\by^k) - \rho(\bx^k).
    \nonumber 
\end{equation}
In the context of successive convex approximation,
step-size-based schemes such as the above have been introduced~\cite{razaviyayn2013unified,bonettini2016variable,scutari2013decomposition}.
In particular, the LSB scheme \eqref{eq:lsb_wmmse} is guaranteed to converge to a stationary point of problem \eqref{eq:util_mlops_prob} under some assumptions, notably, that
every $\bS_\nu(\bx^k)$ is positive definite~\cite{razaviyayn2013unified,bonettini2016variable}.

We are interested in 
the convergence rate of the LSB-WMMSE-based scheme.
To this end, we analyze
the inherent
properties of $\phi_\nu$ as in part one.
Assume the following.
\begin{Asm}
    \label{asm:nu}
    Let
    $\nu: \setV \rightarrow \Rbb$ 
    satisfy
    the following axioms:
\begin{enumerate}[(a)]
    \item $\Rbb_- \subseteq \setV$; 
    \item $\nu$ is twice differentiable on $\Rbb_-$;
    \item $\nu$ is non-decreasing on $\Rbb_-$;
    \item $\nu$ is convex on $\Rbb_-$;
    \item $\nu$ is $M_\nu$-Lipschitz continuous on $\Rbb_-$;
    \item $\nu$ has $L_\nu$-Lipschitz continuous gradient on $\Rbb_-$.
\end{enumerate}
\end{Asm}
Note that 
the constants $M_\nu$ and $L_\nu$ can be characterized as\footnote{We use the following basic results. A differentiable function $\nu$ is $M_\nu$-Lipschitz on $\setV$ if and only if $|\nu'(x)| \leq M_\nu$ for all $x \in \setV$. A twice differentiable function $\nu$ has $L_\nu$-Lipschitz continuous gradient on $\setV$ if and only if $|\nu''(x)| \leq L_\nu$ for all $x \in \setV$. Also, since $\nu$ is non-decreasing   and convex, it has $\nu'(x) \geq 0$ and $\nu''(x) \geq 0$.}
\[
    M_\nu = \sup_{x \leq 0} \nu'(x), \quad L_\nu = \sup_{x \leq 0} \nu''(x).
\]
In the strict sense, the PF $\nu$ \eqref{eq:util_pf} and the HM $\nu$ \eqref{eq:util_hm} do not satisfy Assumption~\ref{asm:nu} because $\nu(x) \rightarrow \infty$ as $x \rightarrow 0$.
However, if we make a slight modification, such as
\begin{align}
    \nu(x) & = - \log( - x + \delta), 
    \nonumber \\
    \nu(x) & = 1/( - x + \delta),
    \nonumber 
\end{align}
for the PF and HM cases, resp., where $\delta > 0$ is a small constant, 
then Assumption~\ref{asm:nu} holds.
Our first main result shows bounds 
in the same spirit as Propositions~1 and 2 in part one.
\begin{Prop}
\label{prop:lip_util_mlops}
Under Assumption~\ref{asm:nu},
the MLOPS-utility function $\phi_\nu$ in \eqref{eq:util_mlops_prob} has the following properties.
\begin{enumerate}[(a)]
    \item For any $\bx, \by \in \Cbb^n$,
        $$| \phi_\nu(\by) - \phi_\nu(\bx) | \leq 2 \sqrt{K} M_\nu \| \bC^{1/2}(\by-\bx) \|_2.$$
    \item Let $\hat{\psi}_\nu$ belong to the $\nu$-WMMSE-based surrogate family (see \eqref{eq:psi_nu} and \eqref{eq:util_wmmse_family}). Then
    $$\psi_\nu(\by|\bx) = \hat{\psi}_\nu(\by|\bx) + 2 L_\nu \| \bC^{1/2}(\by-\bx) \|_2^2$$
    is a majorant of $\phi_\nu$.
    \item For any $\bx, \by \in \Cbb^n$,
        $$ \phi_\nu(\by) - \phi_\nu(\bx) - \langle \nabla \phi_\nu(\bx), \by - \bx \rangle \leq D_\nu \| \bC^{1/2}(\by-\bx) \|_2^2,$$
    where $D_\nu = M_\nu + 2 L_\nu$.
    \item For any $\bx, \by \in \Cbb^n$,
        $$ \phi_\nu(\by) - \phi_\nu(\bx) - \langle \nabla \phi_\nu(\bx), \by - \bx \rangle \geq  - M_\nu \| \bC^{1/2}(\by-\bx) \|_2^2.$$
         
    \item For any $\bx, \by \in \Cbb^n$,
        $$ \| \nabla \phi_\nu(\by) - \nabla \phi_\nu(\bx) \|_2 \leq 2 D_\nu \| \bC \|_2^{1/2} \| \bC^{1/2}(\by-\bx) \|_2.$$
\end{enumerate}
\end{Prop}
The proof of Proposition~\ref{prop:lip_util_mlops} is shown in  Appendix~\ref{sect:proof:prop:lip_util_mlops}.

Our second main result is to use Proposition~\ref{prop:lip_util_mlops} to establish a convergence rate result for the LSB-WMMSE-based scheme.
\begin{Theorem}
    {\bf (Convergence rate of the LSB-WMMSE-based scheme)}
    \label{thm:lsb_thm}
    Consider the LSB-WMMSE-based scheme \eqref{eq:lsb_wmmse}--\eqref{eq:lsb_wmmse_2} for the MLOPS-utility problem \eqref{eq:util_mlops_prob}.
    Assume that $\rho$ is convex; Assumption~\ref{asm:nu} holds; problem \eqref{eq:util_mlops_prob} has an optimal solution denoted by $\bx^\star$; the function $\hat{\psi}_\nu$ in \eqref{eq:lsb_wmmse} belongs to the $\nu$-WMMSE-based surrogate family (see \eqref{eq:psi_nu} and \eqref{eq:util_wmmse_family}); there exists a constant $\underaccent{\bar}{\beta} > 0$ such that
    \begin{equation}
        \bS_\nu(\bx^k) \succeq \underaccent{\bar}{\beta} \bC, \quad \text{for all $k \in \{1,\ldots,T\}$.}
        \nonumber
    \end{equation}
    Then 
    \begin{equation}
        \label{eq:lsb_stat_bnd}
        \min_{k=1,\ldots,T} s(\by^k) \leq G_1 \sqrt{\frac{\| \bC \|_2 (f(\bx^0) - f(\bx^\star))}{T}},
    \end{equation}
    where 
    \begin{equation}
        G_1 = \left(   \frac{M_\nu + 2 L_\nu}  {\sqrt{\underaccent{\bar}{\beta}} }  + \sqrt{M_\nu} \right) \sqrt{\frac{1+ \max\{1,2L_\nu/\underaccent{\bar}{\beta} \} }{\kappa \tau (1-\tau)}}.
        \nonumber
    \end{equation}
    In addition, if $\rho(\bx) = 0$ then \eqref{eq:lsb_stat_bnd} has a further upper bound
    \begin{equation}
        \label{eq:lsb_stat_bnd2}
        \min_{k=1,\ldots,T} s(\by^k) \leq G_2 \sqrt{\frac{\| \bC \|_2^{3/2} \| \bx^0 - \bx^\star \|_2 }{T}},
    \end{equation}
    where $G_2 = G_1 \sqrt{ 2 \sqrt{K} M_\nu }$.
\end{Theorem}
The proof of Theorem~\ref{thm:lsb_thm} is shown in Appendix~\ref{app:proof_LSB_thm}.

We close this subsection with a discussion of Theorem~\ref{thm:lsb_thm}.
The result in Theorem~\ref{thm:lsb_thm} is consistent with the convergence result
in part one:
an $\epsilon$-stationary point can be found in $ \mathcal{O}(1/\epsilon^2)$ iterations;  
the convergence bound scales with $\| \bC \|_2$, which equals $\| \bC \|_2 = \sigma_{\rm max}(\bH)^2/\sigma_v^2$ in the rate-utility case and suggests the possibility of slow convergence for high SNRs.
Theorem~\ref{thm:lsb_thm} does not require the assumption of positive definite $\bC$, or the typical assumption of strongly convex surrogate functions in successive convex approximation~\cite{razaviyayn2013unified,bonettini2016variable,scutari2013decomposition}.
The quadratically generalized Lipschitz continuity properties of the MLOPS-utility function in Proposition~\ref{prop:lip_util_mlops} play a key role in making this possible.


\subsection{Numerical Results}

\begin{figure}[p]
    \centering
    \begin{subfigure}[t]{0.32\linewidth}
      \centering
      \includegraphics[width=\textwidth]{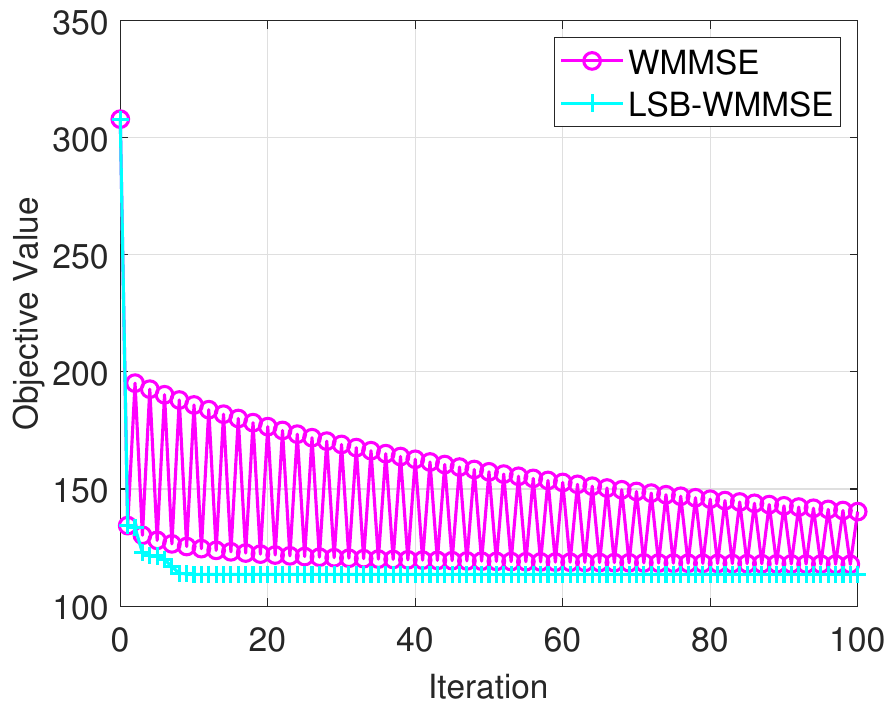}
      \caption{SNR = $-15$ dB}
    \end{subfigure}\hfill
    \begin{subfigure}[t]{0.32\linewidth}
      \centering
      \includegraphics[width=\textwidth]{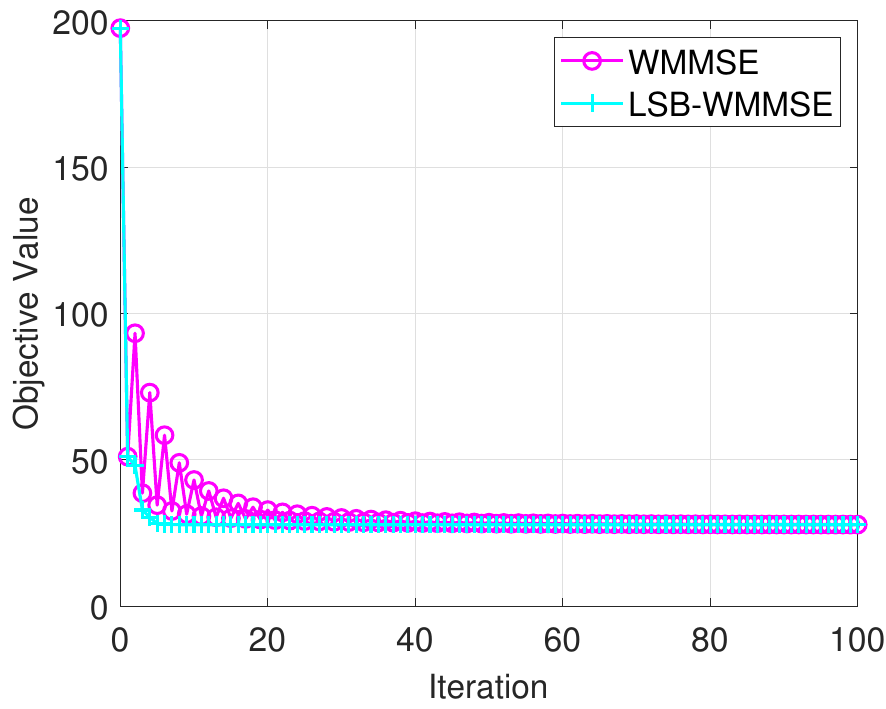}
      \caption{SNR = 0 dB}
    \end{subfigure}\hfill
    \begin{subfigure}[t]{0.32\linewidth}
      \centering
      \includegraphics[width=\textwidth]{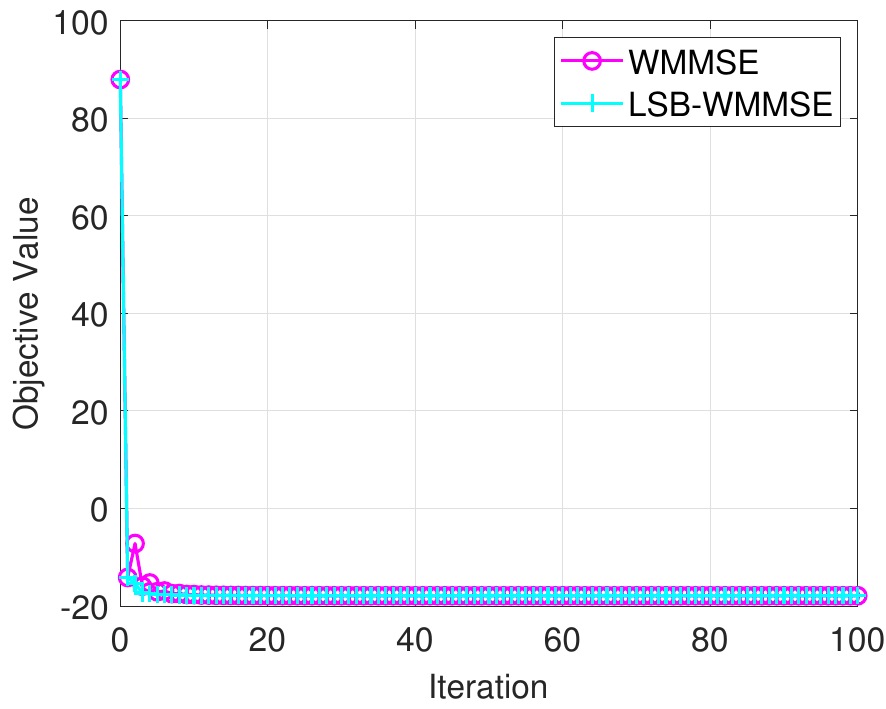}
      \caption{SNR = 15 dB}
    \end{subfigure}

    \caption{PF convergence, $K=N=32$.}
    \label{fig:pf_convergence}
\end{figure}

\begin{figure}[p]
    \centering
    \begin{subfigure}[t]{0.32\linewidth}
      \centering
      \includegraphics[width=\textwidth]{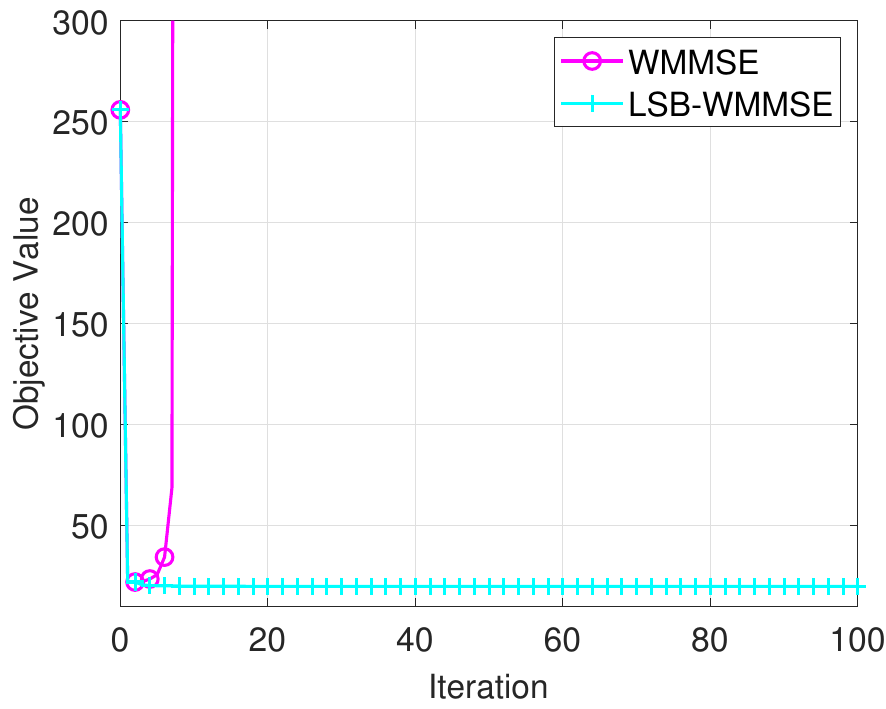}
      \caption{SNR = 15 dB}
    \end{subfigure}\hfill
    \begin{subfigure}[t]{0.32\linewidth}
      \centering
      \includegraphics[width=\textwidth]{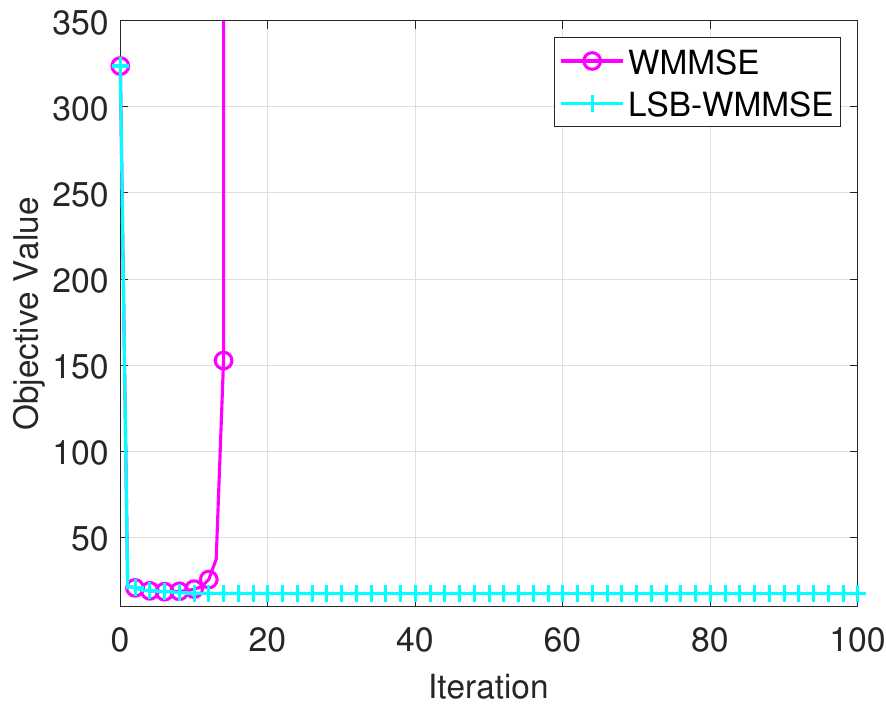}
      \caption{SNR = 20 dB}
    \end{subfigure}\hfill
    \begin{subfigure}[t]{0.32\linewidth}
      \centering
      \includegraphics[width=\textwidth]{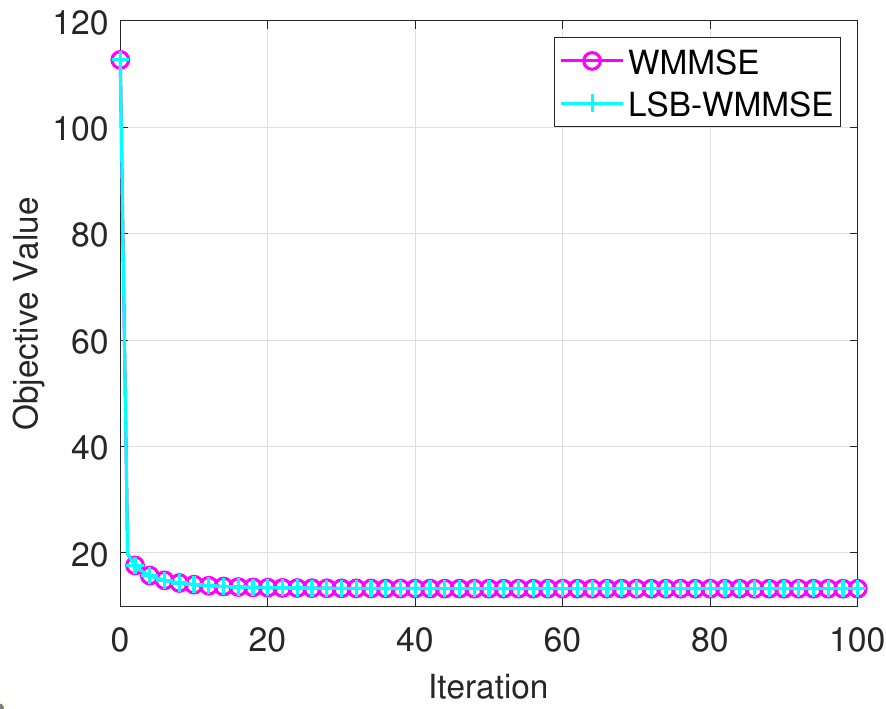}
      \caption{SNR = 25 dB}
    \end{subfigure}

    \caption{HM convergence, $K=N=32$.}
    \label{fig:hm_convergence}
\end{figure}

The simulation settings are once again identical to those in part one.
The parameters of the LSB scheme are $\tau=10^{-3}$, $\kappa=0.6$.
Fig.~\ref{fig:pf_convergence} considers the PF case and shows a one-realization convergence result of WMMSE and LSB-WMMSE.
We see that the objective-value curve of WMMSE exhibits oscillatory behaviors, particularly, for SNR = $-15$dB and SNR = $0$dB.
Curiously, 
the objective values of WMMSE gradually converge
despite the oscillatory effects.
Fig.~\ref{fig:hm_convergence} shows the counterpart of the HM case.
WMMSE diverges for SNR= $15$dB and SNR= $20$dB.
Moreover, and in comparison, LSB-WMMSE consistently shows non-increasing objective values for both the PF and HM cases.

\begin{table}[p]
\centering
\caption{Average performance for PF; $K=N=32$.}
\label{tab:pf_k32_nt32}
\resizebox{\linewidth}{!}{
\scriptsize
\setlength{\tabcolsep}{1.1pt}
\begin{tabular}{
M{24mm}|
*{2}{M{13mm}M{9mm}M{12mm}M{13mm}|}
M{13mm}M{9mm}M{12mm}M{13mm}
}
\toprule
\multirow{2}{*}{\textbf{Algorithm}}
& \multicolumn{4}{c|}{\textbf{SNR = $-15$ dB}}
& \multicolumn{4}{c|}{\textbf{SNR = $0$ dB}}
& \multicolumn{4}{c}{\textbf{SNR = $15$ dB}} \\
\cmidrule(lr){2-5}
\cmidrule(lr){6-9}
\cmidrule(lr){10-13}
& obj. & iter & no. ALS & time (s)
& obj.  & iter & no. ALS & time (s)
& obj.  & iter & no. ALS & time (s) \\
\midrule
WMMSE
& 97.691 & 3418.7 & --     & 1.9064
& 12.892 & 139.0  & --     & 0.0784
& -31.367 & 115.4 & --     & {\bf 0.0661} \\

LSB-WMMSE
& 97.691 & 91.9  & 0.2757 & 0.0533
& 12.892 & 75.4  & 0.0283 & 0.0437
& -31.367 & 115.4 & 0.0018 & 0.0676 \\

LSB-RWMMSE
& 97.691 & 141.6 & {\bf 0.0383} & {\bf  0.0475}
& 12.892 & 31.6  & {\bf 0.0037} & {\bf 0.0109 }
& -31.367 & 285.4 & {\bf 0.0000} & 0.0947 \\

LSB-XMMSE
& 97.691 & {\bf 13.0} & 0.5449 & 0.0718
& 12.892 & {\bf 15.0} & 0.4880 & 0.0824
& -31.367 & {\bf 53.8} & 0.1978 & 0.2935 \\
\bottomrule
\end{tabular}
}
\end{table}

\begin{table}[p]
\centering
\caption{Average performance for PF; $K=N=64$.}
\label{tab:pf_k64_nt64}
\resizebox{\linewidth}{!}{
\scriptsize
\setlength{\tabcolsep}{1.2pt}
\begin{tabular}{
M{24mm}|
*{2}{M{13mm}M{9mm}M{12mm}M{13mm}|}
M{13mm}M{9mm}M{12mm}M{13mm}
}
\toprule
\multirow{2}{*}{\textbf{Algorithm}}
& \multicolumn{4}{c|}{\textbf{SNR = $-15$ dB}}
& \multicolumn{4}{c|}{\textbf{SNR = $0$ dB}}
& \multicolumn{4}{c}{\textbf{SNR = $15$ dB}} \\
\cmidrule(lr){2-5}
\cmidrule(lr){6-9}
\cmidrule(lr){10-13}
& obj.  & iter & no. ALS & time (s)
& obj.  & iter & no. ALS & time (s)
& obj.  & iter & no. ALS & time (s) \\
\midrule
WMMSE
& 195.800 & 5685.1 & --     & 22.9420
& 26.109  & 266.9  & --     & 1.0817
& -62.392 & 116.5  & --     & {\bf 0.4754} \\

LSB-WMMSE 
& 195.795 & 33.1  & 0.4537 & {\bf 0.1398}
& 26.109  & 96.8  & 0.0426 & 0.4028
& -62.392 & 116.3 & 0.0027 & 0.4844 \\

LSB-RWMMSE 
& 195.795 & 108.5 & {\bf 0.0882} & 0.2923
& 26.109  & 36.9  & {\bf 0.0042} & {\bf 0.1008}
& -62.392 & 333.4 & {\bf 0.0001} & 0.8870 \\

LSB-XMMSE 
& 195.795 & {\bf 13.2} & 0.5717 & 0.9191
& 26.109  & {\bf 15.3} & 0.5046 & 1.0629
& -62.392 & {\bf 36.4} & 0.2584 & 2.5178 \\
\bottomrule
\end{tabular}
}
\end{table}

Tables~\ref{tab:pf_k32_nt32} and \ref{tab:pf_k64_nt64}  show the average performance 
for the PF case.
In the tables, ``obj.'' refers to the objective value achieved upon convergence; ``no. ALS'' is the average number of Armijo line-search reductions per iteration of an LSB method (or the number of times the loop in line  10--12 in Algorithm~\ref{Alg:lsb_wmmse} is repeated).
LSB-RWMMSE and LSB-XMMSE are also included in the experiment.
We observe that all the algorithms, including WMMSE, perform reasonably.
They all achieve similar objective-value performance.
WMMSE runs faster than the other algorithms at the high SNR point of $15$dB.
Coincidentally, LSB-WMMSE, which is slightly slower than WMMSE at SNR= $15$dB, uses little Armijo line-search reductions; note that if no reduction is applied, the LSB-WMMSE iteration is the same as the WMMSE.
On the other hand, at the lower SNR points of $0$dB and $-15$dB, we see that line-search reductions are used more often and LSB-WMMSE runs faster than WMMSE.

Tables~\ref{tab:hm_k32_nt32} and \ref{tab:hm_k64_nt64} show the average performance for the HM case.
WMMSE has larger objective values than LSB-WMMSE particularly for lower SNRs.
This is because WMMSE diverges sometimes.
Table~\ref{tab:hm_failures} reports the number of failed trials among the 100 independent channel realizations in the results in Tables~\ref{tab:hm_k32_nt32} and \ref{tab:hm_k64_nt64};
a trial is seen as failed if the solution $\bw$ has ``NaN'' values.
WMMSE fails in all or most of the trials for SNR $\leq 10$dB;
and there are less failed trials as the SNR increases. 
On the other hand, the LSB methods perform properly.

\begin{table}[h]
\centering
\caption{Average performance for HM; $K= N =32$.}
\label{tab:hm_k32_nt32}
\resizebox{\linewidth}{!}{
\scriptsize
\setlength{\tabcolsep}{1.1pt}
\begin{tabular}{
M{24mm}|
*{2}{M{13mm}M{9mm}M{12mm}M{13mm}|}
M{13mm}M{9mm}M{12mm}M{13mm}
}
\toprule
\multirow{2}{*}{\textbf{Algorithm}}
& \multicolumn{4}{c|}{\textbf{SNR = $5$ dB}}
& \multicolumn{4}{c|}{\textbf{SNR = $15$ dB}}
& \multicolumn{4}{c}{\textbf{SNR = $25$ dB}} \\
\cmidrule(lr){2-5}
\cmidrule(lr){6-9}
\cmidrule(lr){10-13}
& obj.  & iter & no. ALS & time (s)
& obj.  & iter & no. ALS & time (s)
& obj.  & iter & no. ALS & time (s) \\
\midrule
WMMSE
& 7183.638 & {\bf 1.4}   & --     & {\bf 0.0013}
& 203.507  & {\bf 39.2}  & --     & {\bf 0.0235}
& 13.320   & 278.6 & --     & {\bf 0.1656} \\

LSB-WMMSE 
& 33.038 & 42.8  & 0.9142 & 0.0263
& 13.615 & 65.0  & 0.2458 & 0.0392
& 7.857  & 307.3 & 0.0168 & 0.1838 \\

LSB-RWMMSE
& 33.038 & 315.3  & {\bf 0.0500} & 0.1099
& 13.615 & 883.7  & {\bf 0.0000} & 0.3062
& 7.857  & 2182.9 & {\bf 0.0000} & 0.7552 \\

LSB-XMMSE 
& 33.038 & 55.6  & 1.3593 & 0.3030
& 13.615 & 94.2  & 0.8943 & 0.5101
& 7.857  & {\bf 248.1} & 0.2071 & 1.3384 \\
\bottomrule
\end{tabular}
}
\end{table}

\begin{table}[h]
\centering
\caption{Average performance for HM; $K= N =64$.}
\label{tab:hm_k64_nt64}
\resizebox{\linewidth}{!}{
\scriptsize
\setlength{\tabcolsep}{1.1pt}
\begin{tabular}{
M{24mm}|
*{2}{M{13mm}M{9mm}M{12mm}M{13mm}|}
M{13mm}M{9mm}M{12mm}M{13mm}
}
\toprule
\multirow{2}{*}{\textbf{Algorithm}}
& \multicolumn{4}{c|}{\textbf{SNR = $5$ dB}}
& \multicolumn{4}{c|}{\textbf{SNR = $15$ dB}}
& \multicolumn{4}{c}{\textbf{SNR = $25$ dB}} \\
\cmidrule(lr){2-5}
\cmidrule(lr){6-9}
\cmidrule(lr){10-13}
& obj.  & iter & no. ALS & time (s)
& obj.  & iter & no. ALS & time (s)
& obj.  & iter & no. ALS & time (s) \\
\midrule
WMMSE
& 113267.673 & {\bf 1.0}   & --     & {\bf 0.0066}
& 3202.957   & 229.3 & --     & 0.9405
& 38.977     & 357.1 & --     & 1.4602 \\

LSB-WMMSE 
& 69.517 & 48.7  & 1.0050 & 0.2051
& 28.128 &  {\bf 69.4}  & 0.4389 & {\bf 0.2893}
& 15.992 & 307.3 & 0.0561 & {\bf 1.2649} \\

LSB-RWMMSE 
& 69.517 & 606.2  & {\bf 0.0272} & 1.6392
& 28.128 & 1577.9 & {\bf 0.0000} & 4.2763
& 15.992 & 3480.0 & {\bf 0.0000} & 9.4150 \\

LSB-XMMSE 
& 69.517 & 53.9  & 1.3615 & 3.6402
& 28.128 & 104.0 & 1.0503 & 7.0029
& 15.992 & {\bf 267.8} & 0.4245 & 17.9873 \\
\bottomrule
\end{tabular}
}
\end{table}

\begin{table}[h]
\centering
\caption{Number of failed trials out of 100 trials for HM.}
\label{tab:hm_failures}
\resizebox{0.8\linewidth}{!}{
\scriptsize
\setlength{\tabcolsep}{1.1pt}
\begin{tabular}{M{20mm}M{30mm}|*{7}{M{12mm}}}
\toprule
\textbf{Setting} & \textbf{Algorithm}
& \textbf{0 dB} & \textbf{5 dB} & \textbf{10 dB}
& \textbf{15 dB} & \textbf{20 dB} & \textbf{25 dB}
& \textbf{30 dB} \\
\midrule
\multirow{4}{*}{$K=N=32$}
 & WMMSE     & 100 & 100 & 96 & 55 & 23 & 10 & 4 \\
 & LSB-WMMSE   & 0   & 0   & 0  & 0  & 0  & 0  & 0 \\
 & LSB-RWMMSE & 0   & 0   & 0  & 0  & 0  & 0  & 0 \\
 & LSB-XMMSE   & 0   & 0   & 0  & 0  & 0  & 0  & 0 \\
\midrule
\multirow{4}{*}{$K=N=64$}
 & WMMSE     & 100 & 100 & 99 & 85 & 41 & 21 & 8 \\
 & LSB-WMMSE  & 0   & 0   & 0  & 0  & 0  & 0  & 0 \\
 & LSB-RWMMSE  & 0   & 0   & 0  & 0  & 0  & 0  & 0 \\
 & LSB-XMMSE   & 0   & 0   & 0  & 0  & 0  & 0  & 0 \\
\bottomrule
\end{tabular}
}
\end{table}

\newpage

\section{Conclusion}
\label{sect:conclusion}

In this two-part paper, we studied the underpinning of the WMMSE and related methods for multiuser MISO sum-rate maximization.
We took a majorization-minimization and first-order optimization perspective, treating a family of WMMSE and gradient-based methods as a quadratically generalized gradient-based scheme.
To better understand this WMMSE-based scheme, we analyzed the intrinsic properties of the MISO rate function in its quadratically generalized form.
Our study led to the following results.
\begin{enumerate}[1.]
    \item Any method under our analysis framework, or simply the WMMSE-based scheme, is guaranteed to find an $\epsilon$-stationary point in $\mathcal{O}(1/\epsilon^2)$ iterations.
    Also, the theoretical bound of our near-stationarity analysis suggested that the convergence may be slower for higher SNRs.
    Numerical results showed that such a phenomenon generally occurs.

    \item The WMMSE-based scheme of our analysis framework includes the classic WMMSE method, the recently proposed XMMSE method, and the proximal gradient method.
    It also covers the inexact update versions of the above methods.
    In addition, a new efficient method, RWMMSE, was derived from the framework.

    \item Building on a generalization of the MISO sum-rate problem, the WMMSE-based scheme can accommodate a range of problem formulations such as the non-convex penalty case and the ergodic-rate case under an appropriate approximation.

    \item As an outgrowth of this work, we derived a simple easy-to-use approximation of the ergodic rate.
    It was shown to have a  theoretical guarantee of within-one-bit accuracy for complex circular Gaussian channels.

    \item We explored the application of Nesterov- or FISTA-type extrapolation of the WMMSE-based scheme. 
    Numerical results showed promising results with runtime speedup.

    \item We extended the WMMSE-based scheme to rate-utility maximization, with a focus on the proportionally fair utility and the harmonic mean utility.
    The WMMSE-based scheme may not be directly applied, as we found out.
    We introduced an Armijo line-search-based (LSB) WMMSE-based scheme to tackle the problem.

    \item  For points 5 and 6, we performed convergence rate analysis under the setting of a convex penalty function and the exact WMMSE-based scheme.
    The results suggest behaviors similar to those described in point 1.

\end{enumerate}

At the heart of our study lies the effort to understand the basic nature of the MISO rate function, particularly, the quadratically generalized Lipschitz continuity properties of the function and its gradient.
Our whole study focused on the MISO rate function, and the MIMO case is left as future work.

\newpage

\appendix

\section*{Appendix}

\section{Proof of Theorem~\ref{thm:erg}}

\label{app:proof_thm_ergodic}

For notational convenience, denote
\[
    R_{\bPhi}(\bh) = \log( 1 + \bh^\her \bPhi \bh ),
\]
where $\bPhi \in \Hbb_+^N$.
The rate function ${\sf R}_i$ can be expressed as
\ifconfver
\begin{align}
    {\sf R}_i(\bw,\bh_i) & = \log\Bigg(  1 + \bh_i^\her \Bigg(  \underbrace{\frac{1}{\sigma_v^2} \sum_{j=1}^K \bw_j \bw_j^\her}_{=\bW} \Bigg) \bh_i \Bigg) 
    \nonumber \\
    & \quad - \log\Bigg(  1 + \bh_i^\her \Bigg(  \underbrace{\frac{1}{\sigma_v^2} \sum_{j=1, j \neq i }^K \bw_j \bw_j^\her}_{=\bW_{-i}} \Bigg) \bh_i \Bigg) \nonumber \\
    & = R_{\bW}(\bh_i) - R_{\bW_{-i}}(\bh_i). 
    \nonumber 
\end{align}
\else
\begin{align}
    {\sf R}_i(\bw,\bh_i) & = \log\Bigg(  1 + \bh_i^\her \Bigg(  \underbrace{\frac{1}{\sigma_v^2} \sum_{j=1}^K \bw_j \bw_j^\her}_{=\bW} \Bigg) \bh_i \Bigg) 
  - \log\Bigg(  1 + \bh_i^\her \Bigg(  \underbrace{\frac{1}{\sigma_v^2} \sum_{j=1, j \neq i }^K \bw_j \bw_j^\her}_{=\bW_{-i}} \Bigg) \bh_i \Bigg) \nonumber \\
    & = R_{\bW}(\bh_i) - R_{\bW_{-i}}(\bh_i). 
    \nonumber 
\end{align}
\fi
Let $\bR_i = \Exp[ \bh_i \bh_i^\her ]$. By Jensen's inequality,
\begin{align*}
    \mathop{\Exp}_{\bh_i \sim \setD_i} [ R_{\bPhi}(\bh_i) ] & \leq 
    \log( 1 + {\Exp}_{\bh_i \sim \setD_i} [ \bh^\her_i \bPhi \bh_i ] ) \\
    & = \log( 1+ {\rm tr}(\bPhi \bR_i) ).
    \nonumber
\end{align*}
{\em Suppose} that 
\begin{align}
    \label{eq:thm:erg:proof_t1}
    \mathop{\Exp}_{\bh_i \sim \setD_i} [ R_{\bPhi}(\bh_i) ] & \geq 
     \log( 1+ {\rm tr}(\bPhi \bR_i) ) - C
\end{align}
for some constant $C \geq 0$.
Then
\ifconfver
\begin{align*}
     \mathop{\Exp}_{\bh_i \sim \setD_i} [ {\sf R}_i(\bw,\bh_i) ] & \leq \log( 1+ {\rm tr}(\bW \bR_i) ) \\
     & \qquad - \log( 1+ {\rm tr}(\bW_{-i} \bR_i) ) + C \\
     & = \log( 1 + {\sf SINR}_i^{\rm lt}(\bw) ) + C,
    \nonumber
\end{align*}
\else
\begin{align*}
     \mathop{\Exp}_{\bh_i \sim \setD_i} [ {\sf R}_i(\bw,\bh_i) ] & \leq \log( 1+ {\rm tr}(\bW \bR_i) )   - \log( 1+ {\rm tr}(\bW_{-i} \bR_i) ) + C \\
     & = \log( 1 + {\sf SINR}_i^{\rm lt}(\bw) ) + C,
    \nonumber
\end{align*}
\fi
and similarly
\begin{align*}
     \mathop{\Exp}_{\bh_i \sim \setD_i} [ {\sf R}_i(\bw,\bh_i) ] & \geq 
      \log( 1 + {\sf SINR}_i^{\rm lt}(\bw) ) - C.
    \nonumber
\end{align*}
Hence, the whole problem boils down to showing a bound in the form of \eqref{eq:thm:erg:proof_t1}.
We have the following result.
\begin{Prop}
    \label{prop:for_erg_thm}
    Let $\setD = \mathcal{CN}(\bar{\bh},\bSig)$. It holds that 
    \[
        \mathop{\Exp}_{\bh \sim \setD} [ R_{\bPhi}(\bh) ] \geq \log( 1+ {\rm tr}(\bPhi \bR) ) - \gamma,
    \]
    where $\bR =   \Exp[ \bh \bh^\her ]  = \bar{\bh} \bar{\bh}^\her + \bSig$;
    $\gamma$ is the Euler constant.
\end{Prop}

The proof of the above proposition is as follows.
Let $$\by = \bPhi^{1/2} \bh \sim \mathcal{CN}( \bPhi^{1/2} \bar{\bh}, \bPhi^{1/2} \bSig \bPhi^{1/2}).$$
We can write 
$$ R_\bPhi(\bh) = \log(1+ \| \by \|_2^2 ).$$
Let 
\[
    \bPhi^{1/2} \bSig \bPhi^{1/2} =
        \begin{bmatrix}
            \bQ_1 & \bQ_2 
        \end{bmatrix}
        \begin{bmatrix}
            \bLam_1 & \bzero \\ \bzero & \bzero 
        \end{bmatrix}
        \begin{bmatrix}
            \bQ_1^\her  \\ \bQ_2^\her  
        \end{bmatrix}
\]
be the eigendecomposition of $\bPhi^{1/2} \bSig \bPhi^{1/2}$,
where $\bQ = [~ \bQ_1 ~ \bQ_2 ~] \in \Cbb^{N \times N}$ is unitary;
$\bLam_1 \in \Rbb^{r \times r}$ is a diagonal matrix whose diagonal components $\lambda_1,\ldots,\lambda_r$ are the positive eigenvalues of $\bPhi^{1/2} \bSig \bPhi^{1/2}$.
Let 
\[
    \bz = \bQ^\her \by = \begin{bmatrix}
        \bQ_1^\her \by \\ \bQ_2^\her \by
    \end{bmatrix} :=
    \begin{bmatrix}
        \bz_1 \\ \bz_2
    \end{bmatrix}.
\]
Since $\| \by \|_2 = \| \bQ^\her \by \|_2 = \| \bz \|_2$,
\[
    R_\bPhi(\bh) = \log( 1 + \| \bz_2 \|_2^2 + \| \bz_1 \|_2^2 ).
\]
Observe that 
\[
    \bz_1 \sim \mathcal{CN}( \underbrace{\bQ_1^\her \bPhi^{1/2} \bar{\bh}}_{=\bm \mu}, \bLam_1),
\]
and $\bz_2 = \bQ_2^\her \bPhi^{1/2} \bar{\bh}$ with probability $1$.
Let $\bm \zeta = \bz_1$ and 
$c= 1 + \| \bQ_2^\her \bPhi^{1/2} \bar{\bh} \|_2^2$
for convenience.
By noting that 
\[
    R_\bPhi(\bh) = \log( (1+\| \bz_2 \|_2^2) + |\zeta_1|^2 + \cdots + |\zeta_r|^2 ),
\]
we have, for $\btheta = (\theta_0,\ldots,\theta_r) \in \Rbb_{++}^{r+1}$, $\bone^\top \btheta = 1$,
\begin{align*}
    {\Exp}_{\bh} [ R_{\bPhi}(\bh) ] 
    & \geq {\Exp}_{\bz} \left[ \theta_0 \log\left( \frac{1+\| \bz_2 \|_2^2}{\theta_0} \right)  + \sum_{i=1}^r \theta_i \log\left( \frac{|\zeta_i|^2}{\theta_i} \right) \right] \\
    & \geq \theta_0 \log\left( \frac{c}{\theta_0} \right) + \sum_{i=1}^r \theta_i \left[ \log\left( \frac{\lambda_i + |\mu_i|^2}{\theta_i} \right) - \gamma \right]
    \\
    & \geq \left[ \theta_0 \log\left( \frac{c}{\theta_0} \right) + \sum_{i=1}^r \theta_i  \log\left( \frac{\lambda_i + |\mu_i|^2}{\theta_i} \right) \right] - \gamma,
\end{align*}
where the first inequality is due to Jensen's inequality; the second is due to Lemma~\ref{lem:moser}.
Choosing $\btheta = \tilde{\btheta}/( \bone^\top \tilde{\btheta} )$, $\tilde{\btheta} = (c,\lambda_1 + |\mu_1|^2,\ldots,\lambda_r + |\mu_r|^2)$ yields
\begin{align*}
     {\Exp}_{\bh} [ R_{\bPhi}(\bh) ] 
    & \geq \log( c +  \lambda_1 + |\mu_1|^2 + \cdots +\lambda_r + |\mu_r|^2) - \gamma \\
    &  = \log( 1 + \| \bQ_2^\her \bPhi^{1/2} \bar{\bh} \|_2^2 + {\rm tr}(\bLam_1) + \| \bQ_1^\her \bPhi^{1/2} \bar{\bh} \|_2^2 ) - \gamma \\
    &  = \log( 1 + \| \bQ^\her \bPhi^{1/2} \bar{\bh} \|_2^2 + {\rm tr}( \bPhi^{1/2} \bSig \bPhi^{1/2} ) ) - \gamma \\
    &  = \log(1 + \bar{\bh}^\her \bPhi \bar{\bh} + {\rm tr}( \bPhi \bSig  ) ) - \gamma \\
    &  = \log(1 +  {\rm tr}( \bPhi ( \bar{\bh} \bar{\bh}^\her + \bSig  ) ) ) - \gamma.
\end{align*}
The proof of Proposition~\ref{prop:for_erg_thm} is complete.

Finally, by using Proposition~\ref{prop:for_erg_thm} to obtain \eqref{eq:thm:erg:proof_t1}, we have the desired result of Theorem~\ref{thm:erg}.

\section{Proof of Theorem~\ref{thm:extra_mm}}
\label{sect:proof:thm:extra_mm}

Let 
\[
    h_{\bar{\bx}}(\bx) = g(\bx|\bar{\bx}) - f(\bx) = \psi(\bx|\bar{\bx}) - \phi(\bx).
\]
Let $g_k(\bx) = g(\bx|\bz^k)$, $\psi_k(\bx) = \psi(\bx|\bz^k)$, and $h_k(\bx) = h_{\bz^k}(\bx)$.
Following the proof of Proposition 3   in part one of this paper, 
\begin{equation}
    s(\bx^{k+1}) \leq  \sqrt{2 L_h h_k(\bx^{k+1})},
    \nonumber
\end{equation}
where $L_h$ is the Lipschitz constant of $\nabla h_{\bar{\bx}}$, which equals $L_h = 4 \| \bC \|_2$ according to the proof of Theorem 1 in part one.
Observe that 
\[
    h_k(\bx^{k+1}) = g_k(\bx^{k+1}) - f(\bx^{k+1}).
\]
Let $\partial \rho(\bx) = \{ \bv \in \Cbb^n | \rho(\by) \geq \rho(\bx) + \langle \bv, \by - \bx \rangle, \forall \by \}$ be the subdifferential of $\rho$ at $\bx$. 
Since $x^{k+1}$ is an optimal solution to \eqref{eq:extrapolate_1}, it satisfies the optimality condition
\begin{equation}
    \label{eq:proof_extra_t0}
    \langle \nabla \psi_k(\bx^{k+1}) + \bv, \by - \bx^{k+1} \rangle \geq 0, \quad \forall ~ \by \in \setX,
\end{equation}
for some $ \bv \in \partial \rho(\bx^{k+1})$. Also note that
\begin{equation}
    \label{eq:proof_extra_t1}
    \nabla \psi_k(\bx) = \nabla \phi(\bz^k) + 2 \bS_k( \bx - \bz^k ),
\end{equation}
Applying \eqref{eq:proof_extra_t1} to \eqref{eq:proof_extra_t0} gives
\ifconfver
\begin{equation}
    \label{eq:proof_extra_t3}
    \begin{aligned}
        \langle \nabla \phi(\bz^k), \bx^{k+1} - \by  \rangle & \leq
    2 \langle \bS_k( \bx^{k+1} - \bz^k ), \by - \bx^{k+1} \rangle \\
    & \quad + \rho(\by) - \rho(\bx^{k+1})
    \end{aligned}    
\end{equation}
\else
\begin{equation}
    \label{eq:proof_extra_t3}
    \begin{aligned}
        \langle \nabla \phi(\bz^k), \bx^{k+1} - \by  \rangle & \leq
    2 \langle \bS_k( \bx^{k+1} - \bz^k ), \by - \bx^{k+1} \rangle   + \rho(\by) - \rho(\bx^{k+1})
    \end{aligned}    
\end{equation}
\fi
for any $\by \in \setX$.
For convenience, denote $\| \bx \|_{\bS} = \| \bS^{1/2} \bx \|_2$.
We can bound $g_k(\bx^{k+1})$ as 
\ifconfver
\begin{align}
    & g_k(\bx^{k+1}) = \phi(\bz^k) +  \langle \nabla \phi(\bz^k),\bx^{k+1} -\bz^k \rangle  
    \nonumber \\
    & ~~~~~~~~~~~~~~~ +  \| \bx^{k+1} - \bz^k \|_{\bS_k}^2 + \rho(\bx^{k+1}) 
    \nonumber \\
    & ~  = \phi(\bz^k) +  \langle \nabla \phi(\bz^k),\by -\bz^k \rangle +  \langle \nabla \phi(\bz^k),\bx^{k+1} -\by \rangle
    \nonumber \\
    & \quad \quad + \| \bx^{k+1} - \bz^k \|_{\bS_k}^2 + \rho(\bx^{k+1}) 
    \nonumber \\
    & ~ \leq \phi(\bz^k) +  \langle \nabla \phi(\bz^k),\by -\bz^k \rangle \nonumber \\
    & \quad \quad + 2 \langle \bS_k( \bx^{k+1} - \bz^k ), \by - \bx^{k+1} \rangle + \rho(\by) 
    \nonumber \\
    & \quad \quad + \| \bx^{k+1} - \bz^k \|_{\bS_k}^2 
    \nonumber \\
    & ~ = \phi(\bz^k) +  \langle \nabla \phi(\bz^k),\by -\bz^k \rangle + \rho(\by) 
    \nonumber \\
    & \quad \quad +  \| \by - \bz^k \|_{\bS_k}^2 - \| \by - \bx^{k+1} \|_{\bS_k}^2
    \nonumber \\ 
    & ~ \leq f(\by) + \| \by - \bz^k \|_{\bC}^2 
    +  \| \by - \bz^k \|_{\bS_k}^2 - \| \by - \bx^{k+1} \|_{\bS_k}^2
    \nonumber  \\
    & ~ = f(\by) 
    +  \| \by - \bz^k \|_{\bC + \bS_k}^2 - \| \by - \bx^{k+1} \|_{\bS_k}^2, 
    \nonumber  \\
    &  ~ \leq f(\by) 
    +  (1 + \bar{\beta}_k
) \| \by - \bz^k \|_{\bC}^2 - \underaccent{\bar}{\beta}_k \| \by - \bx^{k+1} \|_{\bC}^2, 
    \label{eq:proof_extra_t4}
\end{align}
\else
\begin{align}
     g_k(\bx^{k+1}) & = \phi(\bz^k) +  \langle \nabla \phi(\bz^k),\bx^{k+1} -\bz^k \rangle  
   +  \| \bx^{k+1} - \bz^k \|_{\bS_k}^2 + \rho(\bx^{k+1}) 
    \nonumber \\
    &   = \phi(\bz^k) +  \langle \nabla \phi(\bz^k),\by -\bz^k \rangle +  \langle \nabla \phi(\bz^k),\bx^{k+1} -\by \rangle + \| \bx^{k+1} - \bz^k \|_{\bS_k}^2 + \rho(\bx^{k+1}) 
    \nonumber \\
    &  \leq \phi(\bz^k) +  \langle \nabla \phi(\bz^k),\by -\bz^k \rangle  + 2 \langle \bS_k( \bx^{k+1} - \bz^k ), \by - \bx^{k+1} \rangle + \rho(\by)  + \| \bx^{k+1} - \bz^k \|_{\bS_k}^2 
    \nonumber \\
    &  = \phi(\bz^k) +  \langle \nabla \phi(\bz^k),\by -\bz^k \rangle + \rho(\by)  +  \| \by - \bz^k \|_{\bS_k}^2 - \| \by - \bx^{k+1} \|_{\bS_k}^2
    \nonumber \\ 
    &  \leq f(\by) + \| \by - \bz^k \|_{\bC}^2 
    +  \| \by - \bz^k \|_{\bS_k}^2 - \| \by - \bx^{k+1} \|_{\bS_k}^2
    \nonumber  \\
    &  = f(\by) 
    +  \| \by - \bz^k \|_{\bC + \bS_k}^2 - \| \by - \bx^{k+1} \|_{\bS_k}^2, 
    \nonumber  \\
    &   \leq f(\by) 
    +  (1 + \bar{\beta}_k
) \| \by - \bz^k \|_{\bC}^2 - \underaccent{\bar}{\beta}_k \| \by - \bx^{k+1} \|_{\bC}^2, 
    \label{eq:proof_extra_t4}
\end{align}
\fi
for any $\by \in \setX$,
where the first inequality is due to \eqref{eq:proof_extra_t3}; the second inequality is due to
\[
    \phi(\by) \geq \phi(\bx) + \langle \nabla   \phi(\bx) ,\by -\bx \rangle - \| \by - \bx \|_{\bC}^2, 
    \quad \forall ~ \bx, \by \in \Cbb^n,
\]
which is a result in Proposition 1.(b) in part one.
Let $\bd^k = \bx^{k} - \bx^{k-1}$, and note $\bz^k = \bx^k + a_k \bd^k$.
Setting $\by = \bx^k$ in \eqref{eq:proof_extra_t4} yields
\begin{equation}
    g_k(\bx^{k+1}) \leq f(\bx^k) 
    +  (1 + \bar{\beta}_k
) a_k^2 \| \bd^k \|_{\bC}^2 - \underaccent{\bar}{\beta}_k \| \bd^{k+1} \|_{\bC}^2.
    \nonumber 
\end{equation}
It follows that 
\ifconfver
\begin{align}
    \sum_{k=0}^{T-1} h_k(\bx^{k+1}) & \leq \sum_{k=1}^{T-1} [ (1 + \bar{\beta}_k
) a_k^2 - \underaccent{\bar}{\beta}_{k-1} ] \| \bd^k \|_\bC^2 
    \nonumber  \\
& - \underaccent{\bar}{\beta}_{T-1} \| \bd^T \|_\bC^2 + f(\bx^0) - f(\bx^T)
    \nonumber 
\end{align}
\else
\begin{align}
    \sum_{k=0}^{T-1} h_k(\bx^{k+1}) & \leq \sum_{k=1}^{T-1} [ (1 + \bar{\beta}_k
) a_k^2 - \underaccent{\bar}{\beta}_{k-1} ] \| \bd^k \|_\bC^2 
      - \underaccent{\bar}{\beta}_{T-1} \| \bd^T \|_\bC^2 + f(\bx^0) - f(\bx^T)
    \nonumber 
\end{align}
\fi
(note that $\bd^0  = \bzero$ due to $\bx^0 = \bx^{-1}$); if $a_k^2 \leq \underaccent{\bar}{\beta}_{k-1}/(1+ \bar{\beta}_k)$ hold then
\[
    \sum_{k=0}^{T-1} h_k(\bx^{k+1}) \leq f(\bx^0) - f(\bx^T) \leq f(\bx^0) - f(\bx^\star).
\]
Consequently we have 
\begin{align}
     \min_{k=0,\ldots,T-1} s(\bx^{k+1})  & \leq \frac{1}{T} \sum_{k=0}^{T-1} s(\bx^{k+1}) \nonumber \\
    &  \leq \frac{1}{T} \sum_{k=0}^{T-1} \sqrt{2 L_h h_k(\bx^{k+1})}
    \\
    & 
    \leq \frac{\sqrt{2 L_h}}{\sqrt{T}} \sqrt{ \sum_{k=0}^{T-1} h_k(\bx^{k+1}) }
    \nonumber \\
    &  \leq \frac{\sqrt{8 \| \bC \|_2}}{\sqrt{T}} \sqrt{ f(\bx^0) - f(\bx^\star) }.
    \nonumber
\end{align}
The proof is complete.


\section{Proof of Proposition~\ref{prop:lip_util_mlops}}
\label{sect:proof:prop:lip_util_mlops}

\subsection{Composition of $\nu$ and MLOPS}
We first consider the composition of $\nu$ and a MLOPS function
\begin{equation}
    \label{eq:cmlops}
    \varphi_\nu(\bx) = \nu\Bigg( \underbrace{-\log\left( 1 + \frac{\bx^\her \bA \bx}{\bx^\her \bB \bx + 1} \right)}_{=\varphi(\bx)} \Bigg),
\end{equation}
where ${\rm dom}(\varphi_\nu) = \Cbb^n$; $\bA, \bB \in \Hbb_+^n$; $\nu$ satisfies Assumption~\ref{asm:nu}.

\begin{Lemma}
    \label{lem:cmlops_lip}
    The function $\varphi_\nu$ in \eqref{eq:cmlops} satisfies 
    \[
        | \varphi_\nu(\by) - \varphi_\nu(\bx) | \leq 2 M_\nu \| \bC^{1/2}(\by - \bx ) \|_2 
    \]
    for any $\bx, \by \in \Cbb^n$.
\end{Lemma}

{\em Proof:} \
Recall from Lemma 1 in part one that 
\begin{equation}
    \label{eq:recall_mlops_lip}
    | \varphi(\by) - \varphi(\bx) | \leq 2 \| \bC^{1/2}(\by - \bx ) \|_2.
\end{equation}
Since $\nu$ is $M_\nu$-Lipschitz continuous on $\Rbb_-$,
\begin{align*}
    | \varphi_\nu(\by) - \varphi_\nu(\bx) | & \leq M_\nu | \varphi(\by) - \varphi(\bx) | 
    \\
    & 
    \leq 2 M_\nu  \| \bC^{1/2}(\by - \bx ) \|_2. 
\end{align*}
The proof is complete. \hfill $\blacksquare$

\begin{Lemma}
    \label{lem:cmlops_hess}
    Consider the real-domain case of the function $\varphi_\nu$ in \eqref{eq:cmlops}. It holds that 
    \[
         \nabla^2 \varphi_\nu(\bx) \succeq -2 M_\nu \bC 
         \text{~~for all $\bx \in \Rbb^n$.}
    \]
\end{Lemma}

{\em Proof:} \
Recall from Lemma 2 in part one that 
\[
    \nabla^2 \varphi(\bx) \succeq -2 \bC \text{~~for all $\bx \in \Rbb^n$.}
\]
The Hessian of $\varphi_\nu$ is evaluated as
\begin{align*}
    \nabla^2 \varphi_\nu(\bx) = \nu'(\varphi(\bx)) \nabla^2 \varphi(\bx) +  \nu''(\varphi(\bx))  \nabla \varphi (\bx)  \nabla \varphi (\bx)^\top.
\end{align*}
Since $\nu'(x) \geq 0$ and $\nu''(x) \geq 0$ for all   $x \leq 0$,  we have
\[
    \nabla^2 \varphi_\nu(\bx) \succeq  \nu'(\varphi(\bx)) (-2\bC) \succeq -2 M_\nu \bC,
\]
as desired.
\hfill $\blacksquare$

\begin{Lemma}
	\label{lem:cmlops_lb}
	The function $\varphi_\nu$ in \eqref{eq:cmlops} has a lower bound
	$$ \varphi_\nu(\by) \geq \varphi_\nu(\bx) + \langle \nabla \varphi_\nu(\bx), \by - \bx \rangle -  M_\nu \| \bC^{1/2} (\by - \bx ) \|_2^2$$
	for all $\bx, \by \in \Cbb^n$.
\end{Lemma}
Lemma~\ref{lem:cmlops_lb} is proven by applying Lemma~\ref{lem:cmlops_hess} above and the complex-to-real conversion in Lemma 3 in part one. The proof is considered straightforward, and we omit the details.

\begin{Lemma}
	\label{lem:cmlops_maj}
	The function $\varphi_\nu$ in \eqref{eq:cmlops} has a majorization bound
		\begin{align*}
			\varphi_\nu(\by) & \leq \varphi_\nu(\bx) + \langle \nabla \varphi_\nu(\bx), \by - \bx \rangle +  \| {\bm \Gamma}^{1/2}(\bx) (\by - \bx ) \|_2^2 \\
		\end{align*}
	for any $\bx, \by \in \Cbb^n$, where 
    \begin{align}
        {\bm \Gamma}(\bx) & = \nu'(\varphi(\bx)) \, \bT(\bx) + 2 L_\nu \bC;
        \nonumber \\
        \bT(\bx) & = \alpha(\bx) \bA + \beta(\bx) \bB;
        \nonumber
    \end{align}
    $\alpha(\bx) \in [0,\beta(\bx)]$ and $\beta(\bx) \in [0,1]$ are defined in Proposition 2 in part one.
\end{Lemma}

{\em Proof:} \
Recall from Lemma 6 in part one that 
    \begin{align}
			\varphi(\by) & \leq \varphi(\bx) + \langle \nabla \varphi(\bx), \by - \bx \rangle +  \| \bT^{1/2}(\bx) (\by - \bx ) \|_2^2 
            \label{eq:recall_xmmse_base_maj}
	\end{align}
Since $\nu$ has $L_\nu$-Lipschitz continuous gradient on $\Rbb_-$,
we have 
\[
    \nu(y) \leq \nu(x) + \nu'(x) (y-x) + \tfrac{L_\nu}{2} (y-x)^2,
    ~~ \text{$x, y \leq 0$.}
\]
It follows that 
\ifconfver
\begin{equation}
\label{eq:lem:cmlops_maj:proof_t1}
\begin{aligned}
    & \varphi_\nu(\by)  \leq \varphi_\nu(\bx) \\
    & ~ + 
    \underbrace{\nu'(\varphi(\bx)) ( \varphi(\by) - \varphi(\bx) )}_{=T_1} 
    + \underbrace{\tfrac{L_\nu}{2} ( \varphi(\by) - \varphi(\bx) )^2}_{T_2}, 
\end{aligned}
\end{equation}
\else
\begin{equation}
\label{eq:lem:cmlops_maj:proof_t1}
\begin{aligned}
    & \varphi_\nu(\by)  \leq \varphi_\nu(\bx)   + 
    \underbrace{\nu'(\varphi(\bx)) ( \varphi(\by) - \varphi(\bx) )}_{=T_1} 
    + \underbrace{\tfrac{L_\nu}{2} ( \varphi(\by) - \varphi(\bx) )^2}_{T_2}, 
\end{aligned}
\end{equation}
\fi
By \eqref{eq:recall_xmmse_base_maj} and $\nu'(x) \geq 0$, the term $T_1$ is bounded by
\begin{align}
    T_1 & \leq \nu'(\varphi(\bx)) (  \langle \nabla \varphi(\bx), \by - \bx \rangle +  \| \bT^{1/2}(\bx) (\by - \bx ) \|_2^2 ) 
    \nonumber \\
    & =  \langle \nabla \varphi_\nu(\bx), \by - \bx \rangle +  \nu'(\varphi(\bx))  \| \bT^{1/2}(\bx) (\by - \bx ) \|_2^2.
    \nonumber
\end{align}
By \eqref{eq:recall_mlops_lip}, the term $T_2$ is bounded by
\begin{align}
    T_2 & \leq 2 L_\nu \| \bC^{1/2} (\by - \bx ) \|_2^2.
    \nonumber
\end{align}
Applying the above bounds to \eqref{eq:lem:cmlops_maj:proof_t1} gives the desired result.
\hfill $\blacksquare$
\medskip

\subsection{The MLOPS-Utility Function}

Now we show the results in Proposition~\ref{prop:lip_util_mlops}. Recall
\begin{equation}
    \label{eq:sum_cmlops}
    \phi_\nu(\bx) = \sum_{i=1}^K \nu(\varphi_i(\bx)),
    \nonumber
\end{equation}
where each $\varphi_i$ is a MLOPS function with $\bA = \bA_i, \bB = \bB_i$.
Proposition~\ref{prop:lip_util_mlops}.(a) is 
a direct outcome of Lemma~\ref{lem:cmlops_lip}, specifically,
\begin{align*}
    | \phi_\nu(\by) - \phi_\nu(\bx) | & \leq \sum_{i=1}^K | \nu(\varphi_i(\by)) - \nu(\varphi_i(\bx)) | \\
    & \leq \sum_{i=1}^K ( 2 M_\nu \| \bC_i^{1/2} (\by - \bx) \|_2 ) \\
    & \leq 2 \sqrt{K} M_\nu \| \bC^{1/2}(\by-\bx) \|_2.
\end{align*}
Proposition~\ref{prop:lip_util_mlops}.(b) follows from Lemma~\ref{lem:cmlops_maj}.
Applying Lemma~\ref{lem:cmlops_maj} to each $\varphi_{\nu,i}(\bx) = \nu(\varphi_i(\bx))$ gives
\begin{align*}
            \varphi_{\nu,i}(\by)
            & \leq 
            \varphi_{\nu,i}(\bx)
            + \langle \nabla  \varphi_{\nu,i}(\bx), \by - \bx \rangle 
            +  \| {\bm \Gamma}^{1/2}_i (\bx) (\by - \bx ) \|_2^2,  
\end{align*}
where 
${\bm \Gamma}_i(\bx)  = \nu'(\varphi_i(\bx))(\alpha_i(\bx) \bA_i + \beta_i(\bx) \bB_i) + 2 L_\nu \bC_i$.
Summing the above equations for all $i$ gives
\begin{align}
			\phi_\nu(\by) & \leq \phi_\nu(\bx) + \langle \nabla  \phi_\nu(\bx), \by - \bx \rangle  +  \| {\bm \Gamma}^{1/2} (\bx) (\by - \bx ) \|_2^2,  
            \nonumber \\
            & := \bar{\psi}_\nu(\by|\bx),
            \label{eq:proof:util_lip:t1}
\end{align}
where we redefine ${\bm \Gamma}(\bx)$ as
\begin{align*}
    {\bm \Gamma}(\bx) 
    & = \sum_{i=1}^K \bm \Gamma_i(\bx) \\
    & = \Bigg[ \underbrace{\sum_{i=1}^K [\nu'(\varphi_i(\bx)) ( \alpha_i(\bx) \bA_i + \beta_i(\bx) \bB_i )]}_{=\bT_\nu(\bx)} \Bigg] + 2 L_\nu \bC. 
\end{align*}
Let 
\[
    \hat{\psi}_\nu(\by|\bx) = \phi_\nu(\bx) + \langle \nabla \phi_\nu(\bx), \by - \bx \rangle  +  \| \bS^{1/2}_\nu (\bx) (\by - \bx ) \|_2^2,
\]
where $\bS_\nu(\bx) \in \Hbb^n_+$ is any matrix such that $\bT_\nu(\bx) \preceq \bS_\nu(\bx)$.
We have
\[
    \bar{\psi}_\nu(\by|\bx) \leq \hat{\psi}_\nu(\by|\bx) + 2 L_\nu \| \bC^{1/2}(\by-\bx) \|_2^2 := \psi_\nu(\by|\bx).
\]
One can readily see that $\psi_\nu$ is a majorant of $\phi_\nu$.

Proposition~\ref{prop:lip_util_mlops}.(c) is an outcome of Proposition~\ref{prop:lip_util_mlops}.(b).
Putting $\nu'(x) \leq M_\nu$, $\alpha_i(\bx) \leq 1$ and $\beta_i(\bx) \leq 1$ into $\bm \Gamma(\bx)$ leads to
\[
    \bm \Gamma(\bx) \preceq \underbrace{(M_\nu + 2 L_\nu )}_{=D_\nu} \bC,
\]
and applying this to \eqref{eq:proof:util_lip:t1} gives
\begin{equation}
    \phi_\nu(\by) \leq \phi_\nu(\bx) + \langle \nabla  \phi_\nu(\bx), \by - \bx \rangle  +  D_\nu \| \bC^{1/2} (\by - \bx ) \|_2^2.
    \label{eq:lem:cmlops_lcg:proof_t0}
\end{equation}
Proposition~\ref{prop:lip_util_mlops}.(d) is obtained from Lemma~\ref{lem:cmlops_lb}.
By Lemma~\ref{lem:cmlops_lb},
$$\varphi_{\nu,i}(\by)
 \geq 
            \varphi_{\nu,i}(\bx)
            + \langle \nabla \phi_{\nu,i}(\bx), \by - \bx \rangle 
          - M_\nu   \| \bC^{1/2}_i  (\by - \bx ) \|_2^2.$$
Summing the above equations yield
\begin{equation}
    \phi_\nu(\by) \geq \phi_\nu(\bx) + \langle \nabla \phi_\nu(\bx), \by - \bx \rangle     - M_\nu  \| \bC^{1/2} (\by - \bx ) \|_2^2.
    \label{eq:lem:cmlops_lcg:proof_t1}
\end{equation}
Proposition~\ref{prop:lip_util_mlops}.(e) is a consequence of Propositions~\ref{prop:lip_util_mlops}.(c)--(d).
From \eqref{eq:lem:cmlops_lcg:proof_t0}--\eqref{eq:lem:cmlops_lcg:proof_t1} we have, for $\bx, \by \in \Cbb^n$,
$$| \phi_\nu(\by) - \phi_\nu(\bx) - \langle \nabla \phi_\nu(\bx), \by - \bx \rangle | \leq D_\nu \| \bC^{1/2} (\by - \bx ) \|_2^2.$$
By Lemma 7 in part one, the above equation implies that $$\| \nabla \phi_\nu(\by) - \nabla \phi_\nu(\bx) \|_2 \leq 2 D_\nu \| \bC \|_2^{1/2} \| \bC^{1/2}(\by-\bx) \|_2$$
for all $\bx, \by \in \Cbb^n$.
All the results have been proven.


\section{Proof of Theorem~\ref{thm:lsb_thm}}
\label{app:proof_LSB_thm}

Denote $\| \bx \|_\bS = \sqrt{\bx^\her \bS \bx}$ for convenience. Recall the LSB-WMMSE-based scheme
\begin{align}
    \by^k & \in \argmin_{\by \in \setX} \, \langle \nabla \phi_\nu(\bx^k),\by \rangle + \| \by - \bx^k \|_{\bS_k}^2 + \rho(\by), 
    \label{eq:proof_lsb_thm_eq1}
    \\
    \bd^k & = \by^k - \bx^k, 
    \nonumber \\
    \bx^{k+1} & = \bx^k + \theta_k \bd^k,
    \nonumber 
\end{align}
where $\bS_k = \bS_\nu(\bx^k)$; $\theta_k$ is the largest point in $\{ 1, \kappa, \kappa^2, \ldots \}$ such that, given $\tau \in (0,1)$,
\begin{gather}
    f(\bx^k + \theta_k \bd^k ) 
    \leq f(\bx^k) + \tau \theta_k \Delta_k, 
    \label{eq:proof_lsb_thm_eq2}
    \\
    \Delta_k  = \langle \nabla \phi_\nu(\bx^k), \bd^k \rangle + \rho(\by^k) - \rho(\bx^k).
    \nonumber
\end{gather}
First we show a bound relating to \eqref{eq:proof_lsb_thm_eq2}.
Let $\partial \rho(\bx)$ be the subdifferential of $\rho$ at $\bx$.
By the optimality condition of the problem in \eqref{eq:proof_lsb_thm_eq1}, there exists a $\bv^k \in \partial \rho(\by^k)$ such that 
\begin{align}
    \label{eq:proof_lsb_thm_eq2_5}
    \langle \nabla \phi_\nu(\bx^k) + 2 \bS_k (\by^k - \bx^k) + \bv^k, \by - \by^k \rangle \geq 0,
\end{align}
for all $\by \in \setX$.
By setting $\by = \bx^k$ and using 
\begin{align}
    \rho(\by) \geq \rho(\by^k) + \langle \bv^k, \by - \by^k \rangle, 
    ~~ \forall ~ \by \in \setX,
    \nonumber
\end{align}
we obtain
\begin{equation}
    - \langle \nabla \phi_\nu(\bx^k), \bd^k \rangle - 2 \| \bd^k \|_{\bS_k}^2 +  \rho(\bx^k) - \rho(\by^k) \geq 0,
    \nonumber 
\end{equation}
which can be rewritten as 
\begin{equation}
    - \Delta_k \geq 2 \| \bd^k \|_{\bS_k}^2.
    \label{eq:proof_lsb_thm_eq3}
\end{equation}
Let $\theta \in [0,1]$ be arbitrary. By Proposition~\ref{prop:lip_util_mlops}.(b),
\ifconfver
\begin{align}
    \phi_\nu(\bx^k + \theta \bd^k ) 
    & \leq \phi_\nu(\bx^k) + \theta \langle \nabla \phi_\nu(\bx^k), \bd^k \rangle
    + \theta^2 \| \bd^k \|_{\bS_k}^2 
    \nonumber \\
    & \quad + 2 L_\nu \theta^2 \| \bd^k \|_\bC^2.
    \nonumber
\end{align}
\else
\begin{align}
    \phi_\nu(\bx^k + \theta \bd^k ) 
    & \leq \phi_\nu(\bx^k) + \theta \langle \nabla \phi_\nu(\bx^k), \bd^k \rangle
    + \theta^2 \| \bd^k \|_{\bS_k}^2   + 2 L_\nu \theta^2 \| \bd^k \|_\bC^2.
    \nonumber
\end{align}
\fi
Also, since $\rho$ is convex,
\begin{align}
    \rho(\bx^k + \theta \bd^k ) & \leq (1-\theta) \rho(\bx^k) + \theta \rho(\by^k).
    \nonumber
\end{align}
Summing the above two equations yields
\begin{align}
    \label{eq:proof_lsb_thm_eq4}
    f(\bx^k + \theta \bd^k ) & \leq f(\bx^k) + \theta \Delta_k + \theta^2 (  \| \bd^k \|_{\bS_k}^2 + 2 L_\nu  \| \bd^k \|_\bC^2).
\end{align}
In addition, since $\bS_k \succeq \underaccent{\bar}{\beta} \bC$, we have 
\begin{align}
    \label{eq:proof_lsb_thm_eq5}
    \| \bd^k \|_{\bS_k}^2 \geq \underaccent{\bar}{\beta} \| \bd^k \|_{\bC}^2.
\end{align}
Applying \eqref{eq:proof_lsb_thm_eq5} and \eqref{eq:proof_lsb_thm_eq3} to \eqref{eq:proof_lsb_thm_eq4} leads to
\begin{align}
    f(\bx^k + \theta \bd^k ) & \leq f(\bx^k) + \theta \Delta_k - \theta^2 \underbrace{\left( \frac{1}{2} + \frac{L_\nu}{\underaccent{\bar}{\beta}} \right)}_{=c_1} \Delta_k.
    \nonumber 
\end{align}
We conclude that, for any $\theta \in [0,1]$,
\begin{align}
    \label{eq:proof_lsb_thm_eq6}
    f(\bx^k + \theta \bd^k ) & \leq f(\bx^k) + \theta ( 1 - c_1 \theta) \Delta_k.
\end{align}

Second we use \eqref{eq:proof_lsb_thm_eq6} to bound the Armijo stepsize $\theta_k$ in \eqref{eq:proof_lsb_thm_eq2}.
Note from \eqref{eq:proof_lsb_thm_eq3} that $\Delta_k \leq 0$.
If $\theta$ satisfies
\begin{align}
    \label{eq:proof_lsb_thm_eq7}
    \tau \leq 1 - c_1 \theta,
\end{align}
then we see from \eqref{eq:proof_lsb_thm_eq6} that 
\begin{align}
    \label{eq:proof_lsb_thm_eq8}
    f(\bx^k + \theta \bd^k ) & \leq f(\bx^k) + \theta \tau \Delta_k.
\end{align}
Eq.~\eqref{eq:proof_lsb_thm_eq7} is equivalent to 
\begin{align}
    \theta \leq \frac{1-\tau}{c_1} := \bar{\theta}.
    \nonumber
\end{align}
Consider the case $\bar{\theta} \geq 1$. Eq.~\eqref{eq:proof_lsb_thm_eq8} holds for any $\theta \in [0,1]$, and by the Armijo rule we have $\theta_k= 1$.
On the other hand, consider the case $\bar{\theta} < 1$.
Let $j$ be a non-negative integer such that
\[
    \kappa^j > \bar{\theta} \geq \kappa^{j+1}.
\]
Then \eqref{eq:proof_lsb_thm_eq8} holds for $\theta \in \{ \kappa^{j+1}, \kappa^{j+2},\ldots \}$.
By the Armijo rule, $\theta_k$ must {\em not} lie in $\{ \kappa^{j+2}, \kappa^{j+3},\ldots \}$. Hence,
\[
    \theta_k \geq \kappa^{j+1} > \kappa \bar{\theta}.
\]
Combining the two cases together, we have
\begin{align}
    \theta_k & \geq \kappa \min\{ 1, \bar{\theta} \} \nonumber \\
    & \geq \kappa \min\{ 1- \tau, \bar{\theta} \} \nonumber \\
    & =  \frac{2 \kappa (1-\tau)}{1 + \max\{ 1, 2L_\nu/\underaccent{\bar}{\beta} \} } := c_2.
    \label{eq:proof_lsb_thm_eq85}
\end{align}

Third, we use \eqref{eq:proof_lsb_thm_eq85} and the other previously shown results to analyze the $\epsilon$-stationarity of $\by^k$.
We have
\begin{align}
    f'(\by^k;\by-\by^k) & = \langle \nabla \phi_\nu(\by^k), \by-\by^k \rangle + \rho'(\by^k;\by - \by^k).
    \nonumber 
\end{align}
Since $\rho$ is convex, it holds that $\rho'(\bx;\bd) = \max_{\bv \in \partial \rho(\bx)} \langle \bv, \bd \rangle$.
Thus,
\begin{align}
    \label{eq:proof_lsb_thm_eq9}
    f'(\by^k;\by-\by^k) & \geq  \langle \nabla \phi_\nu(\by^k) + \bv^k, \by-\by^k \rangle, 
\end{align}
where $\bv^k$ is given by the one in \eqref{eq:proof_lsb_thm_eq2_5}.
Applying \eqref{eq:proof_lsb_thm_eq2_5} to \eqref{eq:proof_lsb_thm_eq9} gives 
\ifconfver
\begin{align}
    & f'(\by^k;\by-\by^k)  \geq  \langle \nabla \phi_\nu(\by^k) - \nabla \phi_\nu(\bx^k) - 2 \bS_k \bd^k, \by-\by^k \rangle
    \nonumber \\
    & ~ \geq -( \| \nabla \phi_\nu(\by^k) - \nabla \phi_\nu(\bx^k) \|_2 + 2 \| \bS_k \bd^k \|_2 ) \| \by - \by^k \|_2,
    \nonumber
\end{align}
\else
\begin{align}
   f'(\by^k;\by-\by^k)  \geq &~ \langle \nabla \phi_\nu(\by^k) - \nabla \phi_\nu(\bx^k) - 2 \bS_k \bd^k, \by-\by^k \rangle \\
    \geq &~ -( \| \nabla \phi_\nu(\by^k) - \nabla \phi_\nu(\bx^k) \|_2 + 2 \| \bS_k \bd^k \|_2 ) \| \by - \by^k \|_2,
    \nonumber
\end{align}
\fi
for any $\by \in \setX$, which leads to
\begin{align}
    s(\by^k) & = \sup_{\by \in \setX \setminus \{ \by^k \}} - \frac{f'(\by^k;\by-\by^k)}{\| \by-\by^k \|_2}
    \nonumber \\
    & \leq \| \nabla \phi_\nu(\by^k) - \nabla \phi_\nu(\bx^k) \|_2 + 2 \| \bS_k \bd^k \|_2.
    \label{eq:proof_lsb_thm_eq10}
\end{align}
By Proposition~\ref{prop:lip_util_mlops}.(e), we have
\begin{align}
    \| \nabla \phi_\nu(\by^k) - \nabla \phi_\nu(\bx^k) \|_2
    & \leq 2 D_\nu \| \bC \|_2^{1/2} \| \bd^k \|_{\bC}
    \nonumber \\
    & \leq \frac{2 D_\nu}{ \sqrt{\underaccent{\bar}{\beta}}}  \| \bC \|_2^{1/2} \| \bd^k \|_{\bS_k},
    \nonumber
\end{align}
where \eqref{eq:proof_lsb_thm_eq5} has also been used.
Also,
\begin{align}
    \| \bS_k \bd^k \|_2 & = \| \bS_k^{1/2} \bS_k^{1/2} \bd^k \|_2 \leq \| \bS_k \|_2^{1/2} \| \bd^k \|_{\bS_k}
    \nonumber \\
    & \leq \sqrt{M_\nu} \| \bC \|_2^{1/2} \| \bd^k \|_{\bS_k},
    \nonumber
\end{align}
where we have used $\bS_\nu(\bx) \preceq \left( \max_{1 \leq i \leq K} \nu'(\varphi_i(\bx)) \right) \bC$ in \eqref{eq:util_wmmse_family} and the result $\nu'(x) \leq M_\nu$ for any  $x \leq 0$.
Putting these two equations into \eqref{eq:proof_lsb_thm_eq10} gives
\begin{align}
    s(\by^k) &  \leq \underbrace{\left( \frac{2 D_\nu}{  \sqrt{\underaccent{\bar}{\beta}} } + 2 \sqrt{M_\nu} \right)}_{:=c_3}  \| \bC \|_2^{1/2} \| \bd^k \|_{\bS_k}.
    \label{eq:proof_lsb_thm_eq11}
\end{align}
Recall \eqref{eq:proof_lsb_thm_eq3}. Since $-\Delta_k \geq 0$, it follows from \eqref{eq:proof_lsb_thm_eq3}, \eqref{eq:proof_lsb_thm_eq2} and \eqref{eq:proof_lsb_thm_eq85}   that 
\begin{align}
    \| \bd^k \|_{\bS_k}^2 & \leq - \frac{\Delta_k}{2} \nonumber \\
    & \leq \frac{f(\bx^k) - f(\bx^{k+1})}{2 \tau \theta_k} \nonumber \\
    & \leq \frac{f(\bx^k) - f(\bx^{k+1})}{2 \tau c_2}. \nonumber
\end{align}
Applying the above equation to \eqref{eq:proof_lsb_thm_eq11} yields
\begin{align}
    s(\by^k) &  \leq \underbrace{\frac{c_3}{\sqrt{2\tau c_2}}}_{:=c_4}  \| \bC \|_2^{1/2} \sqrt{f(\bx^k) - f(\bx^{k+1})},
    \nonumber
\end{align}
and then
\begin{align}
    \min_{k=1,\ldots,T} s(\by^k) & \leq \frac{1}{T} \sum_{k=1}^T s(\by^k) \nonumber \\
    & \leq c_4 \| \bC \|_2^{1/2} \frac{1}{T} \sum_{k=1}^T \sqrt{f(\bx^k) - f(\bx^{k+1})} 
    \nonumber \\
    & \leq c_4 \| \bC \|_2^{1/2} \frac{1}{\sqrt{T}} \sqrt{ \sum_{k=1}^T f(\bx^k) - f(\bx^{k+1})} \nonumber \\
    & \leq     c_4 \| \bC \|_2^{1/2} \frac{1}{\sqrt{T}} \sqrt{f(\bx^0) - f(\bx^\star)}.
    \nonumber
\end{align}
It can be verified that 
\[
    c_4 = \left( \frac{D_\nu}{  \sqrt{\underaccent{\bar}{\beta}}} + \sqrt{M_\nu} \right) \sqrt{\frac{1+ \max\{1,2L_\nu/\underaccent{\bar}{\beta} \} }{\kappa \tau (1-\tau)}}.
\]
In addition, if $\rho(\bx) = 0$, by Proposition~\ref{prop:lip_util_mlops}.(a) we have 
\begin{align}
    f(\bx^0) - f(\bx^\star) & \leq 2 \sqrt{K} M_\nu \| \bC^{1/2} (\bx^0 - \bx^\star) \|_2
    \nonumber \\
    & \leq 2 \sqrt{K} M_\nu \| \bC \|_2^{1/2} \| \bx^0 - \bx^\star \|_2.
    \nonumber 
\end{align}
The proof is complete.

\bibliography{refs}


\end{document}

%% file: sym_marco.tex
\newcommand\bw{\ensuremath{{\bm w}}}
\newcommand\bW{\ensuremath{{\bm W}}}

\newcommand\bq{\ensuremath{{\bm q}}}
\newcommand\bx{\ensuremath{{\bm x}}}
\newcommand\by{\ensuremath{{\bm y}}}

\newcommand\bh{\ensuremath{{\bm h}}}
\newcommand\bH{\ensuremath{{\bm H}}}

\newcommand\be{\ensuremath{{\bm e}}}
\newcommand\bz{\ensuremath{{\bm z}}}

\newcommand\bR{\ensuremath{{\bm R}}}
\newcommand\bT{\ensuremath{{\bm T}}}

\newcommand\bC{\ensuremath{{\bm C}}}

\newcommand\ba{\ensuremath{{\bm a}}}

\newcommand\bA{\ensuremath{{\bm A}}}

\newcommand\bB{\ensuremath{{\bm B}}}

\newcommand\bd{\ensuremath{{\bm d}}}

\newcommand\bu{\ensuremath{{\bm u}}}
\newcommand\bv{\ensuremath{{\bm v}}}
\newcommand\bSig{\ensuremath{{\bm \Sigma}}}

\newcommand\bPhi{\ensuremath{{\bm \Phi}}}

\newcommand\btheta{\ensuremath{{\bm \theta}}}

\newcommand\bS{\ensuremath{{\bm S}}}

\newcommand{\Rbb}{\mathbb{R}}
\newcommand{\Cbb}{\mathbb{C}}
\newcommand{\Hbb}{\mathbb{H}}

\newcommand{\setD}{\mathcal{D}}

\newcommand{\setX}{\mathcal{X}}

\newcommand{\setV}{\mathcal{V}}
\newcommand{\setW}{\mathcal{W}}

\newcommand{\Exp}{\mathbb{E}}
\newcommand{\jj}{\mathfrak{j}}

\newcommand\bQ{\ensuremath{{\bm Q}}}
\newcommand\bLam{\ensuremath{{\bm \Lambda}}}

\newcommand{\bzero}{{\bm 0}}
\newcommand{\bone}{{\bm 1}}
\newcommand{\bI}{{\bm I}}

\newcommand\her{\ensuremath{{\sf H}}}

%% file: refs.bib
@article{shi2011iteratively,
  title={An iteratively weighted {MMSE} approach to distributed sum-utility maximization for a {MIMO} interfering broadcast channel},
  author={Shi, Qingjiang and Razaviyayn, Meisam and Luo, Zhi-Quan and He, Chen},
  journal={IEEE Trans. Signal Process.},
  volume={59},
  number={9},
  pages={4331--4340},
  year={2011},
  publisher={IEEE}  
}

@article{shen2024accelerating,
  title={Accelerating quadratic transform and {WMMSE} },
  author={Shen, Kaiming and Zhao, Ziping and Chen, Yannan and Zhang, Zepeng and Cheng, Hei Victor},
  journal={IEEE J. Sel. Areas in Commun.},
  volume={42},
  number={11},
  pages={3110--3124},
  year={2024},
  publisher={IEEE}
}

@inproceedings{shao2017simple,
  title={A simple way to approximate average robust multiuser {MISO} transmit optimization under covariance-based {CSIT}},
  author={Shao, Mingjie and Ma, Wing-Kin},
  booktitle={IEEE Int. Conf. Acoustics, Speech, Signal Process. (ICASSP)},
  pages={3504--3508},
  year={2017},
  organization={IEEE}
}

@article{moser2020expected,
  title={Expected logarithm and negative integer moments of a noncentral $\chi^2$-distributed random variable},
  author={Moser, Stefan M},
  journal={Entropy},
  volume={22},
  number={9},
  pages={1048},
  year={2020},
  publisher={MDPI}
}

@article{razaviyayn2013joint,
  title={Joint user grouping and transceiver design in a {MIMO} interfering broadcast channel},
  author={Razaviyayn, Meisam and Baligh, Mohammadhadi and Callard, Aaron and Luo, Zhi-Quan},
  journal={IEEE Trans. Signal Process.},
  volume={62},
  number={1},
  pages={85--94},
  year={2013},
  publisher={IEEE}
}

@inproceedings{negro2012sum,
  title={Sum rate maximization in the noisy {MIMO} interfering broadcast channel with partial {CSIT} via the expected weighted {MSE}},
  author={Negro, Francesco and Ghauri, Irfan and Slock, Dirk TM},
  booktitle={2012 Int. Symposium  Wireless Commun. Syst. (ISWCS)},
  pages={576--580},
  year={2012},
  organization={IEEE}
}

@article{couillet2011deterministic,
  title={A deterministic equivalent for the analysis of correlated {MIMO} multiple access channels},
  author={Couillet, Romain and Debbah, M{\'e}rouane and Silverstein, Jack W},
  journal={IEEE Trans. Inf. Theory},
  volume={57},
  number={6},
  pages={3493--3514},
  year={2011},
  publisher={IEEE}
}

@article{lu2019robust,
	title={Robust transmission for massive {MIMO} downlink with imperfect {CSI}},
	author={Lu, An-An and Gao, Xiqi and Zhong, Wen and Xiao, Chengshan and Meng, Xin},
	journal={IEEE Trans. Commun.},
	volume={67},
	number={8},
	pages={5362--5376},
	year={2019},
	publisher={IEEE}
}

@article{wang2026stochastic,
	title={On Stochastic Beamforming for Ergodic Sum-Rate Maximization in Cooperative Transmission Systems},
	author={Wang, Xi and Liu, Yang and Zhao, Xiaotong and Shi, Qingjiang and Yang, Ye},
	journal={IEEE Trans. Signal Process.},
	year={2026},
    volume={74},
    pages={781--797},
	publisher={IEEE}
}

@article{joudeh2016sum,
  title={Sum-rate maximization for linearly precoded downlink multiuser {MISO} systems with partial {CSIT}: A rate-splitting approach},
  author={Joudeh, Hamdi and Clerckx, Bruno},
  journal={IEEE Trans. Commun.},
  volume={64},
  number={11},
  pages={4847--4861},
  year={2016},
  publisher={IEEE}
}

@article{razaviyayn2013unified,
  title={A unified convergence analysis of block successive minimization methods for nonsmooth optimization},
  author={Razaviyayn, Meisam and Hong, Mingyi and Luo, Zhi-Quan},
  journal={SIAM J. Optim.},
  volume={23},
  number={2},
  pages={1126--1153},
  year={2013},
  publisher={SIAM}
}

@article{bonettini2016variable,
  title={Variable metric inexact line-search-based methods for nonsmooth optimization},
  author={Bonettini, Silvia and Loris, Ignace and Porta, Federica and Prato, Marco},
  journal={SIAM J. Optim.},
  volume={26},
  number={2},
  pages={891--921},
  year={2016},
  publisher={SIAM}
}

@Article{Beck2009,
  author    = {Beck, Amir and Teboulle, Marc},
  title     = {A fast iterative shrinkage-thresholding algorithm for linear inverse problems},
  journal   = {SIAM J. Imag. Sci.},
  year      = {2009},
  volume    = {2},
  number    = {1},
  pages     = {183--202},
  publisher = {SIAM},
}

@article{Yin2013,
author = {Xu, Y. and Yin, W.},
title = {A Block Coordinate Descent Method for Regularized Multiconvex Optimization with Applications to Nonnegative Tensor Factorization and Completion},
journal = {SIAM J. Imag. Sci.},
volume = {6},
number = {3},
pages = {1758-1789},
year = {2013},
doi = {10.1137/120887795},
}

@article{xu2017globally,
  title={A globally convergent algorithm for nonconvex optimization based on block coordinate update},
  author={Xu, Yangyang and Yin, Wotao},
  journal={J. Sci. Comput.},
  volume={72},
  number={2},
  pages={700--734},
  year={2017},
  publisher={Springer}
}

@article{nesterov1983method,
  title={A method for solving the convex programming problem with convergence rate $O(1/k^2)$},
  author={Nesterov, Yurii E.},
  journal={Soviet Mathematics Doklady},
  volume={27},
  number={2},
  pages={372--376},
  year={1983}
}

@article{shao2019framework,
  title={A framework for one-bit and constant-envelope precoding over multiuser massive {MISO} channels},
  author={Shao, Mingjie and Li, Qiang and Ma, Wing-Kin and So, Anthony Man-Cho},
  journal={IEEE Trans. Signal Process.},
  volume={67},
  number={20},
  pages={5309--5324},
  year={2019},
  publisher={IEEE}
}

@article{tranter2017fast,
  title={Fast unit-modulus least squares with applications in beamforming},
  author={Tranter, John and Sidiropoulos, Nicholas D and Fu, Xiao and Swami, Ananthram},
  journal={IEEE Trans. Signal Process.},
  volume={65},
  number={11},
  pages={2875--2887},
  year={2017},
  publisher={IEEE}
}

@inproceedings{liu2026scalable,
  title={A scalable and exact relaxation for densest $k$-subgraph via error bounds},
  author={Liu, Ya and Liu, Junbin and Ma, Wing-Kin and Konar, Aritra},
  booktitle={Proc. AAAI Conf. Artificial Intell.},
  volume={40},
  number={18},
  pages={15360--15368},
  year={2026}
}

@article{caire2018ergodic,
  title={On the ergodic rate lower bounds with applications to massive {MIMO}},
  author={Caire, Giuseppe},
  journal={IEEE Trans. Wireless Commun.},
  volume={17},
  number={5},
  pages={3258--3268},
  year={2018},
  publisher={IEEE}
}

@Article{Bjornson2010,
  author    = {Bjornson, Emil and Zakhour, Randa and Gesbert, David and Ottersten, Bj{\"o}rn},
  title     = {Cooperative multicell precoding: Rate region characterization and distributed strategies with instantaneous and statistical {CSI}},
  journal   = {IEEE Trans. Signal Process.},
  year      = {2010},
  volume    = {58},
  number    = {8},
  pages     = {4298--4310},
  publisher = {IEEE},
}

@article{Razaviyayn2013stoc,
  author    = {M. Razaviyayn and M. Sanjabi and Z.-Q. Luo},
  title     = {A stochastic successive minimization method for nonsmooth nonconvex optimization with applications to transceiver design
  in wireless communication networks},
  journal={Math. Program.},
  volume={157},
  number={2},
  pages={515--545},
  year={2016},
  publisher={Springer}
}

@Article{Yang2015,
  author    = {Yang, Yang and Scutari, Gesualdo and Palomar, Daniel P and Pesavento, Marius},
  title     = {A Parallel Decomposition Method for Nonconvex Stochastic Multi-Agent Optimization Problems},
  journal   = {IEEE Trans. Signal Process.},
  year      = {2015},
  volume    = {64},
  number    = {11},
  pages     = {2949--2964},
  publisher = {IEEE},
}

@inproceedings{sanjabi2014joint,
  title={Joint base station clustering and beamformer design for partial coordinated transmission using statistical channel state information},
  author={Sanjabi, Maziar and Hong, Mingyi and Razaviyayn, Meisam and Luo, Zhi-Quan},
  booktitle={2014 IEEE 15th International Workshop on Signal Processing Advances in Wireless Communications (SPAWC)},
  pages={359--363},
  year={2014},
  organization={IEEE}
}

@incollection{bengtsson2018optimum,
  title={Optimum and suboptimum transmit beamforming},
  author={Bengtsson, Mats and Ottersten, Bj{\"o}rn},
  booktitle={Handbook of Antennas in Wireless Communications},
    editor={L. C. Godara},
  year={2002},
  chapter={18}
}

@article{wu2020hybrid,
  title={Hybrid inexact {BCD} for coupled structured matrix factorization in hyperspectral super-resolution},
  author={Wu, Ruiyuan and Wai, Hoi-To and Ma, Wing-Kin},
  journal={IEEE Trans. Signal Process.},
  volume={68},
  pages={1728--1743},
  year={2020},
  publisher={IEEE}
}

@article{ghadimi2016accelerated,
  title={Accelerated gradient methods for nonconvex nonlinear and stochastic programming},
  author={Ghadimi, Saeed and Lan, Guanghui},
  journal={Math. Program.},
  volume={156},
  number={1},
  pages={59--99},
  year={2016},
  publisher={Springer}
}

@article{hong2013joint,
  title={Joint base station clustering and beamformer design for partial coordinated transmission in heterogeneous networks},
  author={Hong, Mingyi and Sun, Ruoyu and Baligh, Hadi and Luo, Zhi-Quan},
  journal={IEEE J. Selected Areas  Commun.},
  volume={31},
  number={2},
  pages={226--240},
  year={2013},
  publisher={IEEE}
}

@book{beck2017first,
	Volume = {25},
	Address = {Philadelphia, PA, USA},
	Author = {Beck, Amir},
	Publisher = {SIAM},
	Title = {First-Order Methods in Optimization},
	Year = {2017}
}

@article{schubert2004solution,
    author={Schubert, M. and Boche, H.},
  title={Solution of the multiuser downlink beamforming problem with individual {SINR} constraints},
  journal={IEEE Trans. Veh. Technol.},
  volume={53},
  number={1},
  pages={18--28},
  year={2004},
  publisher={IEEE}
}

@inproceedings{mairal2013stochastic,
  title={Stochastic majorization-minimization algorithms for large-scale optimization},
  author={Mairal, Julien},
  booktitle={Adv. Neural Inf. Process. Syst.},
  volume={26},
  year={2013}
}

@article{scutari2013decomposition,
  title={Decomposition by partial linearization: Parallel optimization of multi-agent systems},
  author={Scutari, Gesualdo and Facchinei, Francisco and Song, Peiran and Palomar, Daniel P and Pang, Jong-Shi},
  journal={IEEE Trans. Signal Process.},
  volume={62},
  number={3},
  pages={641--656},
  year={2013},
  publisher={IEEE}
}
